\documentclass[10pt]{article} 
\usepackage{tmlr}

\usepackage{graphicx}
\usepackage{float}
\usepackage{caption}

\usepackage{amsmath,amsfonts,bm}

\def\eqref#1{equation~\ref{#1}}

\def\1{\bm{1}}

\DeclareMathAlphabet{\mathsfit}{\encodingdefault}{\sfdefault}{m}{sl}
\SetMathAlphabet{\mathsfit}{bold}{\encodingdefault}{\sfdefault}{bx}{n}

\newcommand{\E}{\mathbb{E}}

\newcommand{\KL}{D_{\mathrm{KL}}}

\usepackage{amsthm}  

\newtheorem{theorem}{Theorem}
\newtheorem{lemma}[theorem]{Lemma}

\newtheorem{corollary}[theorem]{Corollary}
\theoremstyle{definition}
\newtheorem{definition}[theorem]{Definition}
\theoremstyle{remark}
\newtheorem{remark}[theorem]{Remark}

\newcommand{\Pp}{\mathbb{P}}
\renewcommand{\eqref}[1]{(\ref{#1})}
\newcommand{\kl}{\operatorname{kl}}
\newcommand{\tr}{\operatorname{Tr}}

\newcommand{\op}{\mathrm{op}}

\theoremstyle{definition}
\newtheorem{assumption}{Assumption}

\usepackage{algorithm}
\usepackage{algorithmicx}
\usepackage{algpseudocode}
\usepackage{float}

\usepackage{amssymb}
\usepackage{amsmath}

\title{From Best-Arm to Best-Mode Identification}

\author{
      \name Jafar Abbaszadeh Chekan 
      \email jafar2@illinois.edu \\
      \addr Coordinated Science Lab, UIUC\\
}

\begin{document}

\maketitle

\begin{abstract}
We introduce the problem of best-mode identification (BMI) in switched linear-quadratic regulator (LQR) systems with unknown dynamical parameters, where the objective is to identify the mode attaining the smallest optimal average expected cost while maintaining closed-loop stability throughout the learning process. This problem extends the classical best-arm identification (BAI) framework to settings in which arms represent controlled dynamical systems. Unlike classical BAI, information acquisition is governed by the underlying state dynamics and the learner's control decisions, while stability considerations impose minimum dwell-time constraints on mode selection, establishing a connection with bandits under lock-up constraints. Furthermore, the performance of each mode is not directly observable but is characterized by an implicit functional of its unknown dynamical parameters through the discrete algebraic Riccati equation. We first derive information-theoretic lower bounds on the accumulated exploration cost and the expected identification time, recovering the inverse-square gap dependence familiar from classical BAI while revealing additional dependencies on the system-theoretic parameters. We then develop a confidence-bound-based algorithm, Safe Best-Mode Identification (SBMI), that integrates relaxed semidefinite programming formulations of LQR with a UGap-type selection mechanism to jointly address information acquisition, feedback control, and mode selection. We establish a high-probability upper bound on the identification time, explicitly characterizing its dependence on the optimality gaps, confidence level, system dimensions, optimal Riccati solutions, and prescribed contraction margin. A comparison with the lower bound, derived for a restricted class of admissible exploration policies, reveals matching inverse-square gap dependencies and identifies remaining discrepancies in the system-theoretic dependencies. Together, these results characterize the interplay between statistical identification, controlled information acquisition, and dynamical stability.

\end{abstract}

\section{Introduction}\label{Introduction}

Significant progress has been made in recent years in the development of learning-based and data-driven control methods for linear and nonlinear systems with unknown parameters~\cite{boffi2021regret,kakade2020information,chen2021black,dean2020sample,cohen2018online,mania2019certainty,cohen2019learning}. In comparison, learning and decision-making in \emph{switched systems}---systems composed of multiple dynamical modes whose evolution is governed by a discrete switching signal---remain relatively less explored~\cite{zhu2015optimal,zhao2008stability,lin2009stability,liberzon1999stability}.

In many applications, a decision maker may ultimately wish to
identify the most desirable mode among the available alternatives.
In this paper, we study this question in the linear-quadratic
regulator (LQR) setting, where the dynamics of all available
modes are initially unknown, while their corresponding
stage-cost functions are known.
We define the \emph{best mode} as the mode achieving the smallest
optimal long-run expected average cost, characterized through
the corresponding discrete-time algebraic Riccati equation (DARE).
The objective is to identify this mode with a prescribed confidence
level while minimizing the identification time.
A natural approach is to draw upon best-arm identification (BAI)
algorithms from the multi-armed bandit literature
\cite{kalyanakrishnan2012pac,gabillon2012best,garivier2016optimal}
by sequentially activating the available modes, collecting
observations, and estimating their unknown dynamics.
However, unlike classical BAI, where pulling an arm produces an
observation from its associated reward distribution, activating
a mode influences the evolution of the underlying system state.
Since the state is not reset between mode activations, each
exploration decision influences the observations collected
under subsequent mode activations.
Furthermore, once a mode is selected, the learner must operate
and learn the corresponding dynamical system over a nontrivial
interval of time, which we refer to as an \emph{epoch}.
The exploration decision therefore encompasses not only which
mode to activate, but also how long to remain in that mode and
how much excitation to inject while collecting information.

These decisions give rise to a fundamental trade-off between
information acquisition, identification time, and system stability.
While longer exploration epochs may improve estimation accuracy,
unnecessarily prolonged epochs may delay the exploration of other
modes and increase the identification time.
Conversely, switching too frequently between modes based solely
on the exploration criteria of a bandit algorithm may facilitate
information acquisition, but can also induce substantial state
excursions or even destabilize the underlying system.
Indeed, switching sufficiently rapidly among individually stable
subsystems can nevertheless lead to instability
\cite{zhao2008stability,lin2009stability,liberzon1999stability}. Consequently, beyond statistical correctness and efficient
information acquisition, the exploration process must also
provide quantitative guarantees on the evolution and
boundedness of the underlying system state.
A further challenge concerns the construction of confidence
bounds on the performance of individual modes.
Unlike classical bandit problems, where confidence bounds on arm
values are typically constructed directly from observed rewards,
our setting requires constructing confidence sets for the unknown
dynamical parameters and propagating the associated uncertainty
through the Riccati-based characterization of the optimal
average cost.

To capture this additional system-level requirement,
we build upon the notion of $(\alpha,\beta)$-controllability,
originally introduced in~\cite{chekan2026regret},
which provides a user-specified condition regulating
the evolution of the expected squared state norm
across successive learning epochs.
We then develop a best-mode identification algorithm
that adaptively allocates exploration time across modes,
aiming to minimize the identification time while
simultaneously enforcing the prescribed state-control
requirement.
The resulting framework thus couples two aspects of
sequential decision-making that are largely separated
in classical BAI: efficient statistical discrimination
among competing alternatives and control of the underlying
dynamical state during information acquisition.

As a motivating application, consider the problem of identifying
an effective treatment strategy for a disease for which multiple
therapies are available; see, e.g.,
\cite{liang2025randomization,joshi2025ai} for related intervention
problems in healthcare.
A patient's physiological state may evolve according to different,
and generally unknown, dynamics under different treatments.
Accordingly, each treatment can be viewed as inducing a distinct
dynamical mode, with its dosage or intensity representing the
corresponding control input.
The objective associated with each mode may capture both the
effectiveness of the treatment in regulating the patient's health
state and the financial costs or treatment burden associated
with its use.
The best treatment is defined as the one that achieves
the lowest long-run expected average cost under its
corresponding optimal treatment administration policy.
Identifying the best treatment with a prescribed confidence level requires learning the unknown treatment-dependent dynamics through sequential interaction.
Crucially, the learner must determine not only which treatment to try next, but also how long to administer it before switching.
Switching too rapidly may provide insufficient information about
the patient's response and, owing to the persistence of treatment
effects, may induce undesirable physiological transients.
Conversely, administering a treatment for longer than necessary
may delay the exploration of alternative treatments and prolong
the identification process.
Best-treatment identification thus naturally involves a trade-off
between information acquisition, identification time, and the
safe evolution of the underlying physiological state.
In our mathematical abstraction, the stage-cost functions are
assumed to be known and prescribed by the decision maker, for
example, through weights penalizing deviations from a desired
physiological state and the intensity of treatment usage.
The uncertainty instead lies in the treatment-dependent dynamics,
which must be learned through sequential interaction.

\subsection{Related Work}

\paragraph{Best-arm identification.}
The literature on pure exploration in multi-armed bandits
has extensively studied best-arm identification (BAI)
under both fixed-budget and fixed-confidence formulations.
Successive Rejects and subsequent approaches characterize
the difficulty of fixed-budget identification through
instance-dependent quantities associated with the
suboptimality gaps
\cite{audibert2010best,carpentier2016tight,barrier2023best}.
For the fixed-confidence setting, information-theoretic
lower bounds and asymptotically optimal sampling strategies
have been developed in
\cite{kaufmann2016complexity,garivier2016optimal}.
Of particular relevance to our algorithmic development is
Unified Gap-based Exploration (UGapE)
\cite{gabillon2012best}, which provides a confidence-based
sampling framework encompassing both identification
settings. Our mode-selection strategy builds upon this
gap-based exploration principle.

Extensions of classical bandit models have also addressed
temporal dependence and restrictions on arm switching.
In particular, fixed-confidence BAI has been studied
for Markovian and restless bandits
\cite{moulos2019optimal,karthik2024optimal}, where
individual arms are associated with underlying Markov
processes.
A related line of work on equilibrium bandits considers
action-dependent dynamical systems and characterizes
regret in terms of their convergence toward equilibria
\cite{chandak2023equilibrium}.
Furthermore, \cite{komiyama2013multi} studied bandits
with lock-up periods during which switching between
arms is prohibited.

Our work differs from these studies in that each mode
is associated with distinct controlled dynamics, and
the terminal state of each mode actuation serves as
the initial state of the subsequent mode actuation.
Moreover, the value of each mode is characterized by
the solution of its DARE.
Rather than treating lock-up periods as externally
imposed sampling constraints, we determine the dwell
times endogenously from system-theoretic stability
and state-control requirements.
We accordingly extend gap-based exploration to accommodate
these stability-induced restrictions on mode selection
and develop identification-time guarantees that explicitly
capture the interplay between statistical complexity
and the underlying system dynamics.

\paragraph{Learning and adaptive control of LQR systems.}
A substantial body of work studies adaptive and online
control of linear systems with unknown dynamics under
quadratic costs
\cite{dean2018regret,mania2019certainty,cohen2019learning,
simchowitz2020naive,cassel2020log}.
These studies primarily investigate the exploration--exploitation
trade-off arising from the simultaneous objectives of
learning unknown dynamics and minimizing cumulative control
regret.
In particular, input perturbations have been employed to
ensure sufficient excitation for system identification
while controlling their impact on closed-loop performance
\cite{dean2018regret, simchowitz2020naive, jedra2022minimal}. Closer to the methodological development of the present work,
\cite{chekan2024anytime} developed an anytime regret-guaranteed
adaptive LQR framework that incorporates a dwell-time-based
policy-update mechanism, establishes fully system-theoretic
high-probability bounds on the state norm, and explicitly
characterizes the trade-off between regret and state amplification.

The present work builds upon these stability-aware learning
and control techniques but considers a fundamentally different
learning objective.
Rather than minimizing cumulative regret while controlling a
single unknown dynamical system, we seek to minimize the time
required to discriminate among competing dynamical modes based
on their optimal long-run performance.
This distinction allows us to employ non-diminishing input
perturbations with covariance of order $\mathcal{O}(1)$
with respect to time, in contrast to the diminishing
perturbation schedules employed in regret minimization.
Such persistent excitation facilitates faster estimation of
the unknown mode dynamics, provided that the prescribed
state-control requirements are maintained.
Furthermore, whereas the dwell-time mechanism in
\cite{chekan2024anytime} governs transitions between successive
control policies for a single dynamical system, the dwell-time
requirements in the present framework govern transitions
between distinct dynamical modes.
Consequently, system identification and control design must
be coordinated with the statistical requirements of
best-mode identification.

\paragraph{Learning and control in switched systems.}
Learning-based control of unknown switched systems has been
investigated from both stabilization and performance
optimization perspectives.
In particular, \cite{wang2024data} employed scenario
optimization to design feedback controllers with
probabilistic stability guarantees under arbitrary switching,
while \cite{sun2024least} developed a data-driven supervisory
switching strategy for identifying an unknown linear system
from a finite collection of known candidate models.
Within the LQR setting, \cite{sattar2021identification}
and \cite{sayedana2023relative} established regret guarantees
for unknown Markov jump linear systems by combining system
identification with certainty-equivalent control.
In these studies, the switching process is governed by an
underlying Markov chain rather than being a decision variable
of the learning algorithm. For switched LQR systems under alternative switching
mechanisms, \cite{chekan2024learn} developed an optimism-based
framework for efficiently transferring control authority
between different subsets of actuators, exploiting
confidence-ellipsoid projection and weighted regularization
to transfer learned information across modes while ensuring
stability through minimum average dwell-time requirements.
Subsequently, \cite{chekan2026regret} studied externally
driven switching, where the next mode is revealed online.
By jointly learning mode-dependent dynamics, designing
feedback controllers, and estimating dwell times required
for $(\alpha,\beta)$-controllability, the authors established
an expected regret bound of order
$\mathcal{O}(|\mathcal{M}|^{1/4}n_s^{3/4}+n_m)$,
where $n_s$ and $n_m$ denote the total number of switches
and the number of malignant switches, respectively. Closely related in spirit to the under study work, \cite{li2023online} integrated
the adversarial bandit algorithm Exp3 with a stability
certification mechanism to select among candidate control
policies for an unknown nonlinear system, establishing
finite-gain stability and sublinear policy regret.
Their framework, however, concerns switching between
predefined controllers rather than distinct dynamical modes.
In contrast to these studies, the present work treats
switching as a mechanism for \emph{pure exploration}.
To the best of our knowledge, fixed-confidence identification
of the optimal LQR mode among modes with unknown dynamics,
subject to prescribed state-control requirements during
exploration, has not been addressed in this form.
We establish both system-theoretic identification-time upper
bounds and information-theoretic lower bounds, explicitly
characterizing the dependence of identification complexity
on optimality gaps and system-theoretic quantities.

\subsection{Contributions}

Our main contributions are fourfold:

\begin{enumerate}
    \item \textbf{Problem formulation.}
    We introduce the best-mode identification (BMI) problem
    for switched LQR systems with unknown mode dynamics,
    extending the classical pure-exploration framework of
    best-arm identification (BAI) to settings in which arms
    represent distinct LQR modes, observations are generated
    through controlled state--input trajectories, and states
    are inherited across successive mode activations without
    resets.

    \item \textbf{Information-theoretic lower bound.}
    We derive an instance-dependent lower bound on the
    expected identification time for a specified class
    of admissible exploration policies through
    trajectory-level change-of-measure arguments,
    revealing how optimality gaps, Riccati sensitivities,
    and system-theoretic stability parameters govern
    the fundamental complexity of best-mode identification.

    \item \textbf{Stability-constrained exploration.}
    We develop a safe gap-based identification algorithm,
    termed \emph{Safe Best-Mode Identification} (SBMI),
    that integrates UGapE-inspired mode selection with
    system-theoretic dwell-time requirements through
    stability-induced lock-up periods, ensuring
    the prescribed $(\alpha,\beta)$-controllability
    requirement across successive exploration epochs.

    \item \textbf{Identification-time upper bound.}
    We establish a high-probability, instance-dependent upper
    bound on the identification time, accounting for persistent
    excitation, stability certification, gap-dependent exploration,
    and dwell-time overhead.
    The bound exhibits an inverse-quadratic dependence on the
    optimality gaps, with system-dependent coefficients determined
    by the optimal Riccati solutions, system dimensions, exploration
    intensity, and prescribed $(\alpha,\beta)$-controllability
    parameters. Under appropriate regularity conditions, its
    gap dependence matches that of the lower bound up to
    logarithmic factors.
\end{enumerate}

\subsection{Organization and Notations}

The remainder of the paper is organized as follows.
Section~\ref{sec:probStat} presents the problem formulation.
Section~\ref{sec:systheoretc} investigates the fundamental
limits of the problem and establishes a lower bound on the
expected identification time.
Section~\ref{sec:pre} develops the theoretical foundations
for algorithm design, including stability and mode-value
confidence guarantees.
Section~\ref{sec:solutionP} introduces the SBMI algorithm.
Section~\ref{sec:theoreticalg} establishes its identification-time
guarantees, discusses the resulting complexity, and compares
the upper and lower bounds.
Section~\ref{sec:conclusion} summarizes the main findings
and discusses potential directions for future research.
Supporting technical results and proofs for the lower-bound
and algorithmic analyses are provided in
Appendices~\ref{app:1} and~\ref{app:2}, respectively.

\noindent
{\bf Notations:} The trace norm of a matrix $M$ is defined as $\|M\|_* = \operatorname{Tr}(\sqrt{M^\top M})$. $\|M\|_F=\sqrt{\operatorname{tr} (M^\top M)}$ is the Frobenius norm and $\|M\|_{\mathrm{op}}$ is the spectral (operator) norm. Additionally, $\underline{\lambda}(M)$ and $\overline{\lambda}(M)$ denote the minimum and maximum eigenvalues of $M$, respectively. For a set $\mathcal{S}$, $|\mathcal{S}|$ denotes its cardinality. We use $A \bullet B$ to represent the element-wise dot product of matrices, defined as $A \bullet B = \operatorname{Tr}(A^\top B)$.

\section{Problem Formulation} \label{sec:probStat}

Consider a finite set of LQR system modes defined by:
\begin{align}
x_{t+1}
&= A_i^\star x_t+B_i^\star u_t+\omega_{t+1},
\label{eq:dyn_atttt}\\
c_{i,t}
&=x_t^\top Q_i x_t+u_t^\top R_i u_t,
\label{eq:obs}
\end{align}
where $i\in \mathcal{M}$ and $\mathcal{M}$ is a finite index set representing all possible modes. The state and control input satisfy $x_t\in\mathbb{R}^{d_x^{i}}$ and $u_t\in\mathbb{R}^{d_u^{i}}$, respectively. For notational simplicity, we assume throughout that all modes share a common state dimension $d_x$, while the input dimension $d_u^{i}$ may depend on the active mode; the extension to mode-dependent state dimensions is straightforward.
 For each mode $i \in \mathcal{M}$, the matrices $A_i^*$ and $B_i^*$ represent the true (but initially unknown) system dynamics. The matrices $Q_i$ and $R_i$ are known, with $Q_i$ positive semi-definite and $R_i$ positive definite, representing the state and control cost weights for mode $i$, respectively. Moreover, $\omega_{t+1}$ denotes the process noise, which is assumed to satisfy the following standard assumption \cite{abbasi2011regret, cohen2019learning, lale2022reinforcement}: 
\begin{assumption}
\label{Assumption 1}
There exists a filtration $\mathcal{F}_{t}$ such that

$(1.1)$ $\omega_{t+1}$ is a martingale difference, i.e., $\mathbb{E}[\omega_{t+1}|\;\mathcal{F}_{t}]=0.$

$(1.2)$ $\mathbb{E}[\omega_{t+1}\omega_{t+1}^\top|\;\mathcal{F}_{t}]={\sigma}_{\omega}^2I_{n}=:W$ for some ${\sigma}_{\omega}^2>0.$

\end{assumption}

\begin{definition}[Strong stability] \label{def:sequentially}
Consider the dynamics in~\eqref{eq:dyn_atttt},
suppressing the mode index $i$ for notational convenience.
The closed-loop matrix $A^\star+B^\star K$ is said to be
\emph{$(\kappa,\gamma)$-strongly stable} for some
$\kappa>0$ and $0<\gamma<1$ if there exist matrices
$H\succ I$ and $L$ such that
\[
A^\star+B^\star K=HLH^{-1},
\]
and the following conditions hold:
\begin{enumerate}
    \item $\|L\|_{\op}\leq 1-\gamma$ and
    $\|K\|_{\op}\leq\kappa$;
    \item $\|H\|_{\op}\|H^{-1}\|_{\op}\leq\kappa$.
\end{enumerate}
Furthermore, a control gain $K$ is said to be
$(\kappa,\gamma)$-strongly stabilizing for a plant
$(A^\star,B^\star)$ if $A^\star+B^\star K$ is
$(\kappa,\gamma)$-strongly stable.
\end{definition}

Referring to Appendix B2 of \cite{chekan2024any}, any stabilizing policy \(K\) is indeed \((\kappa, \gamma)\)-strongly stabilizing for some values of \(\kappa\) and \(\gamma\). In the context of switched systems, the above definition is extended to all modes, where subscripts are used to denote the mode index (e.g., $\kappa_i$, $\gamma_i$).

\begin{definition}[Switching instants and dwell times]
Let $\{(s_r,t_r)\}_{r\geq0}$ denote the sequence of
mode activations, where $t_0=0$, $t_r$ is the starting
time of epoch $r$, and $s_r\in\mathcal M$ is the
corresponding activated mode.
The switching signal $\sigma(t)$ satisfies
$\sigma(t)=s_r$ for $t_r\leq t<t_{r+1}$.
We define $d_r:=t_{r+1}-t_r$ as the realized dwell
time of epoch $r$ and let $t_r^-:=t_r-1$, for $r\geq1$,
denote the time instant immediately preceding the
activation of mode $s_r$.
Accordingly, $\sigma(t_r^-)=s_{r-1}$ and
$\sigma(t_r)=s_r$.
\end{definition}


For each mode $i\in\mathcal M$, define the
class of admissible stabilizing feedback policies as
\begin{equation}
\mathcal S(\Theta^*_i)
:=
\left\{
K_i\in\mathbb R^{d_u^i\times d_x}:
K_i\text{ is }
(\kappa_c^i,\gamma_c^i)\text{-strongly stabilizing}
\right\}.
\label{eq:policyClass}
\end{equation}

\begin{definition}[$(\bar{\alpha},\bar{\beta})$-controllability]
\label{def:underControl}

Let $0<\bar{\alpha}<1$ be a user-specified parameter and $\bar{\beta}>0$. A sequence of mode activations $\{(s_r,t_r)\}_{r\geq0}$
under admissible control policies is called
\emph{$(\bar{\alpha},\bar{\beta})$-controllable}
if, for every pair of consecutive activation times
$t_r$ and $t_{r+1}$, the conditional expected squared
state norm satisfies \footnote{Here, $\bar{\alpha}$ is a user-defined parameter, while $\bar{\beta}$ depends on the specific policy class used for control design and on the cost function associated with each mode (see, Lemma \ref{lem:betaDef}).}
\begin{equation}
\begin{aligned}
&\E\left[
x_{t_{r+1}}^\top x_{t_{r+1}}
\mid\mathcal F_{t_r^-}
\right]\leq
\bar{\alpha}
\E\left[
x_{t_r}^\top x_{t_r}
\mid\mathcal F_{t_r^-}
\right]
+
\bar{\beta}\sigma_\omega^2.
\end{aligned}
\label{eq:conditional-state-contraction}
\end{equation}

\end{definition}

\begin{lemma}[\cite{chekan2026regret}]
\label{lem:betaDef}

Let $K^i\in\mathcal S(\Theta^{\star}_i)$ for every
$i\in\mathcal M$. We specify $\bar{\beta}$ in
Definition~\ref{def:underControl} as
\begin{equation}
\bar{\beta}
:=
\frac{\alpha_1^*}{\alpha_0^*}
\left(1+(\kappa_c^*)^2\right)
\frac{(\kappa_c^*)^6}{\gamma_c^*},
\label{eq:betaDef}
\end{equation}
where $\alpha_0^*$ and $\alpha_1^*$ satisfy
$\alpha_0^*I\preceq Q_i,R_i\preceq\alpha_1^*I$
for all $i\in\mathcal M$, and
\[
\kappa_c^*:=\max_{i\in\mathcal M}\kappa_c^i,
\qquad
\gamma_c^*:=\min_{i\in\mathcal M}\gamma_c^i.
\]

\end{lemma}

\begin{proof}
The proof follows the Lyapunov-based dwell-time analysis
developed in \cite{chekan2026regret}, to which we refer
the reader for the detailed derivations.
\end{proof}

This definition ensures that the expected squared state norm
contracts, up to a noise-dependent additive term, between
successive mode activations.

For each mode $i\in\mathcal M$, define the joint
dynamical parameter matrix
$\Theta_i^\star:=[A_i^\star\;\;B_i^\star]^\top
\in\mathbb R^{(d_x^i+d_u^i)\times d_x^i}$.
When mode $\sigma(t)=i$ is active at time $t$,
the dynamics in~\eqref{eq:dyn_atttt} can equivalently
be expressed as
\begin{align}
    x_{t+1}={\Theta_i^\star}^\top z_t+\omega_{t+1},
    \quad z_t=\begin{pmatrix} x_t \\ u_t \end{pmatrix},
    \label{eq:dynam_by_theta}
\end{align}
This compact representation will be used throughout
the paper for system identification, confidence-set
construction, and controller synthesis.

To characterize the optimal performance associated with
each mode, we first recall the infinite-horizon LQR
problem, temporarily omitting the mode index for
notational simplicity.

Consider the average expected cost associated with a
control policy $\pi$, defined as
\begin{equation}
J(\pi)
:=
\limsup_{T\to\infty}
\frac{1}{T}
\E_{\pi}\left[
\sum_{t=0}^{T-1}
\left(
x_t^\top Qx_t+v_t^\top Rv_t
\right)
\right].
\label{eq:average-expected-cost}
\end{equation}
The optimal average expected cost is given by
\begin{equation}
J^\star(\Theta^{\star};Q,R)
:=
\inf_{\pi\in\Pi}J(\pi),
\label{eq:optimal-average-cost}
\end{equation}
where $\Pi$ denotes the class of admissible control
policies.

Under the standard controllability and positive-definiteness
assumptions, the optimal control policy admits a linear
state-feedback representation characterized through the
stabilizing solution $P(\Theta^{\star})$ of the discrete-time
algebraic Riccati equation (DARE)~\cite{anderson1990optimal}:
\begin{equation}
\begin{aligned}
P(\Theta^{\star})
={}&
Q+A_\star^\top P(\Theta^{\star})A_\star-
{A^\star}^\top P(\Theta^{\star})B^{\star}
\left(R+{B^{\star}}^\top P(\Theta^{\star})B^{\star}\right)^{-1} {B^{\star}}^\top P(\Theta^{\star})A_\star.
\end{aligned}
\label{eq:DARE}
\end{equation}

The corresponding optimal state-feedback policy is
$v_t=K(\Theta^{\star})x_t$, where
\begin{equation}
\begin{aligned}
K(\Theta^{\star})
=
-\left(R+{B^{\star}}^\top P(\Theta^{\star})B^{\star}\right)^{-1}
{B^{\star}}^\top P(\Theta^{\star})A_*.
\end{aligned}
\label{eq:feedb}
\end{equation}

For zero-mean process noise with covariance
$\sigma_\omega^2 I$, the optimal average expected
cost is given by
\begin{equation}
J^\star(\Theta^{\star};Q,R)
=
\sigma_\omega^2\operatorname{Tr}\bigl(P(\Theta^{\star})\bigr).
\label{eq:optimal-cost-riccati}
\end{equation}

Returning to the switched-system setting, let
$P(\Theta^{\star}_i)$ and $K(\Theta^{\star}_i)$ denote the
stabilizing Riccati solution and the corresponding
optimal feedback gain associated with mode
$i\in\mathcal M$, respectively.
Accordingly, the optimal average expected cost
associated with mode $i$ is
\begin{equation}
J_i^\star
:=
J^\star(\Theta^{\star}_i;Q_i,R_i)
=
\sigma_\omega^2\operatorname{Tr}
\bigl(P(\Theta^{\star}_i)\bigr).
\end{equation}

We define the \emph{best mode} as the mode achieving
the smallest optimal average expected cost, i.e.,
\begin{equation}
i^\star
\in
\arg\min_{i\in\mathcal M}J_i^\star.
\label{eq:best-mode}
\end{equation}

The objective of best-mode identification (BMI) is to
design an algorithm that identifies $i^\star$ through
sequential interaction with the unknown dynamical modes
while satisfying the prescribed
$(\bar{\alpha},\bar{\beta})$-controllability requirement
specified in Definition~\ref{def:underControl}.

\begin{assumption}
\label{Ass_02}
There exists a known constant $\vartheta>0$ such that
$\|\Theta^{\star}\|\leq\vartheta$.
\end{assumption}

For subsequent analysis, we define
\[
\alpha_0 :=
\min\{\lambda_{\min}(Q),\lambda_{\min}(R)\},
\qquad
\alpha_1 :=
\max\{\lambda_{\max}(Q),\lambda_{\max}(R)\}.
\]

When referring to a specific mode $i$, we use the
superscript $i$ to denote the corresponding constants
$\alpha_0^i$, $\alpha_1^i$, and $\vartheta^i$.


\paragraph{Mode rewards and optimality gaps.}
To express the BMI problem in a reward-maximization
framework consistent with the bandit literature, we
associate each mode $i\in\mathcal M$ with the reward
\begin{equation}
g_i:=-J_i^\star.
\label{eq:app-ugape-reward}
\end{equation}
Throughout the paper, we assume that $|\mathcal M|\geq2$
and that the best mode $i^\star$ is unique.

For the identification-time analysis, we define the
optimality gap associated with each mode as
\begin{equation}
\Delta_i:=
\begin{cases}
g_{i^\star}
-
\displaystyle\max_{j\in\mathcal M\setminus\{i^\star\}}g_j,
& i=i^\star,\\[1ex]
g_{i^\star}-g_i,
& i\neq i^\star.
\end{cases}
\label{eq:app-ugape-gaps}
\end{equation}
In particular, the best mode is assigned the
best-versus-second-best gap, ensuring that $\Delta_i>0$
for every $i\in\mathcal M$.
These gaps are used exclusively in the performance
analysis and are not required by the identification
algorithm. The simple regret associated with recommending mode
$i$ is defined as
\begin{equation}
\mathcal R(i)
:=
g_{i^\star}-g_i
=
J_i^\star-J_{i^\star}^\star.
\label{eq:simple-regret}
\end{equation}
Accordingly, if the algorithm returns mode $\widehat i$
upon termination, its simple regret is
$\mathcal R(\widehat i)$.

Since the mode dynamics are unknown, neither the optimal
feedback policies in \eqref{eq:feedb} nor the corresponding
optimal average expected costs are directly available.
The proposed framework must therefore simultaneously
learn stabilizing feedback policies, construct confidence
bounds on the optimal performance of individual modes,
and determine the dwell times required to satisfy
the prescribed $(\bar{\alpha},\bar{\beta})$-controllability
constraint.
The following section develops the technical ingredients
required to address these coupled learning and control
tasks.

\section{Fundamental Limits of Best-Mode Identification}\label{sec:systheoretc}

In this section, we investigate the fundamental limits of
best-mode identification under the prescribed stability
requirements. While information-theoretic lower bounds on
the expected identification time are well established in
the best-arm identification literature~\cite{kaufmann2016complexity,
garivier2016optimal}, deriving analogous
bounds for BMI poses additional challenges. In particular,
the competing alternatives correspond to unknown dynamical
systems whose performance is characterized implicitly
through their corresponding algebraic Riccati equations. Unlike classical BAI, where information acquisition is
primarily governed by the number of observations collected
from each arm, information acquisition in BMI depends on
the state--input trajectories generated during mode
actuations. These trajectories are influenced by the
control policies and switching decisions, which must,
in turn, respect the prescribed stability requirements.
Consequently, characterizing the fundamental identification
complexity requires understanding not only how much
statistical information must be acquired to distinguish
competing modes, but also how efficiently such information
can be acquired under the imposed system-theoretic
constraints.

Our lower-bound analysis proceeds by first establishing
an information-theoretic requirement for distinguishing
alternative BMI instances, translating this requirement
into a lower bound on the exploration cost, and subsequently
relating the accumulated exploration cost to the expected
identification time through the prescribed
$(\bar{\alpha},\bar{\beta})$-controllability condition.

\subsection{Information-Theoretic Characterization}

Following the change-of-measure principle, we characterize
the difficulty of identifying the best mode by constructing
alternative BMI instances that are statistically difficult
to distinguish from the true instance, yet have a different
optimal mode. In contrast to classical bandit problems, where such
alternatives are typically constructed by perturbing
reward distributions, we construct alternative instances
by perturbing the underlying dynamical parameters of
individual modes. The resulting perturbations affect
both the distribution of the observed trajectories and
the optimal average cost of the perturbed mode.

Let $\mathfrak I$ denote the class of admissible BMI
instances, and let
$\mathcal I_0=(\Theta_1^\star,\ldots,\Theta_M^\star)$
denote the true instance.
We write $\Pp_0$ and $\E_0$ for the probability law
and expectation under the true instance, respectively.

Define the number of observations collected from
mode $i$ before the stopping time $\tau$ as
\begin{equation}
N_i(\tau)
=
\sum_{t<\tau}\mathbf{1}\{I_t=i\},
\label{eq:mode-count}
\end{equation}
where $I_t$ denotes the mode actuated at time $t$. The corresponding unregularized information matrix is
\begin{equation}
G_i(\tau)
=
\sum_{t<\tau}
\mathbf{1}\{I_t=i\}z_tz_t^\top.
\label{eq:information-matrix}
\end{equation}
While $N_i(\tau)$ measures the amount of time allocated
to mode $i$, the matrix $G_i(\tau)$ captures the
directional information contained in the corresponding
state--input observations. This distinction is essential
in BMI, since allocating the same number of observations
to a mode under different exploration policies may result
in substantially different levels of statistical information.

Let $i^\star$ be the optimal mode and fix a suboptimal
mode $i\ne i^\star$. For a deterministic matrix
$D_i\in\mathbb R^{(d_x+d_u^i)\times n}$, define the alternative
individual system
\[
\Theta_i'=\Theta_i^\star-D_i.
\]
The corresponding alternative BMI instance is
\[
\mathcal I_{i,D_i}
=
(\Theta_1^\star,\ldots,\Theta_{i-1}^\star,
\Theta_i^\star-D_i,\Theta_{i+1}^\star,\ldots,\Theta_M^\star).
\]

All other dynamics, cost matrices, and the process-noise
distribution remain unchanged. Write $\Pp_{i,D_i}$ for
the probability law induced by applying the same
history-dependent algorithm to this alternative instance.
The superscript $\tau$ denotes the law of the entire
stopped experiment, including the recommendation and
any internal randomization of the algorithm.

The following lemma characterizes the statistical
distinguishability of the true and alternative BMI
instances in terms of the information matrix associated
with the perturbed mode.

\begin{lemma}[Trajectory-level KL divergence]
\label{lem:trajectory-kl}

Suppose that the true and alternative instances have
the same initial-state distribution and the same
Gaussian process-noise. Suppose also that the same
history-dependent decision rule is used under both
instances. Under the standard absolute-continuity and integrability
conditions for the stopped likelihood-ratio identity,
\begin{equation}
\begin{aligned}
&\KL\left(
\Pp_0^\tau
\middle\|
\Pp_{i,D_i}^\tau
\right)=
\frac{1}{2\sigma_w^2}
\tr\left(
D_i^\top\E_0[G_i(\tau)]D_i
\right).
\end{aligned}
\label{eq:matrix-kl}
\end{equation}

\end{lemma}

Lemma~\ref{lem:trajectory-kl} shows that the statistical
distinguishability of the two BMI instances is governed
by the interaction between the parameter perturbation
$D_i$ and the information matrix generated during
actuations of mode $i$. Although perturbing one mode may influence the state
trajectory observed during subsequent mode activations,
the conditional transition laws of all unperturbed
modes remain unchanged. Consequently, only observations
collected during actuations of the perturbed mode
contribute directly to the trajectory-level KL divergence.
To translate this characterization into a fundamental
information requirement, we consider alternative instances
in which the perturbation reverses the ordering of the
optimal and suboptimal modes.

\begin{lemma}
\label{lem:change-measure}

Fix $i\ne i^\star$. Suppose that
$\mathcal I_{i,D_i}\in\mathfrak I$ and that the
perturbed individual system satisfies
\begin{equation}
J^\star(\Theta^{\star}_i-D_i;Q_i,R_i)
<
J^\star(\Theta_{i^\star}^{\star};Q_{i^\star},R_{i^\star}).
\label{eq:reversal-condition}
\end{equation}

Since all other modes remain unchanged, the unique
optimal mode in the alternative instance is $i$,
whereas in the true instance it is $i^\star$. Then every $\delta$-correct identification algorithm
over $\mathfrak I$, with $0<\delta<1/2$, satisfies
\begin{equation}
\tr\left(
D_i^\top\E_0[G_i(\tau)]D_i
\right)
\geq
2\sigma_w^2\kl(1-\delta,\delta),
\label{eq:fundamental-information}
\end{equation}
where
\[
\kl(p,q)
=
p\log\frac{p}{q}
+
(1-p)\log\frac{1-p}{1-q}
\]
denotes the binary relative entropy.

\end{lemma}

Lemma \ref{lem:change-measure} establishes a necessary information
requirement for distinguishing the true BMI instance
from any admissible alternative with a different
optimal mode. This requirement must be satisfied
regardless of the particular exploration and
control strategies employed by the identification
algorithm.

\subsection{Exploration-Cost Lower Bound and
Perturbation Geometry}

The trajectory-level information requirement established in
Lemma~\ref{lem:change-measure} depends on the state--input
information matrix generated throughout the identification process.
Consequently, the statistical information acquired from
a mode is determined not solely by its number of actuations,
but also by the magnitude and directional properties of
the corresponding regressors. Increasing the magnitude of the state or control input
along informative directions may facilitate discrimination
between alternative dynamical systems. However, such a
strategy also incurs a larger quadratic exploration cost
and must respect the prescribed stability requirements. This observation motivates characterizing the statistical
information acquired during exploration in terms of the
underlying quadratic cost. In particular, defining the
stage-cost matrix
\[
C_i=
\begin{pmatrix}
Q_i & 0\\
0 & R_i
\end{pmatrix}
\succ0,
\]
the following lemma establishes a lower bound on the
expected exploration cost required to distinguish
the true instance from an admissible alternative.

\begin{lemma}
\label{lem:weighted-exploration-cost}

Fix a suboptimal mode $i\ne i^\star$, and let $D_i$
be an admissible perturbation satisfying the cost-reversal
condition~\eqref{eq:reversal-condition}.

Then every $\delta$-correct identification algorithm,
with $0<\delta<1/2$, satisfies
\begin{equation}
\mathcal C_i(\tau)
\geq
\frac{
2\sigma_w^2\kl(1-\delta,\delta)
}{
\|C_i^{-1/2}D_i\|_{\mathrm{op}}^2
},
\label{eq:comp4-cost-lower}
\end{equation}
where
\[
\mathcal C_i(\tau)
:=
\E_0\left[
\sum_{t<\tau:I_t=i}
z_t^\top C_i z_t
\right]
\]
denotes the expected cumulative exploration cost incurred
in mode $i$.

\end{lemma}

Lemma~\ref{lem:weighted-exploration-cost} reveals that
the smaller the weighted operator norm of an admissible
cost-reversing perturbation $D_i$, the stronger the
resulting exploration-cost lower bound. This observation
motivates the use of $\|C_i^{-1/2}D_i\|_{\mathrm{op}}$
 as the geometry for constructing statistically difficult
alternative systems. In particular, this geometry incorporates the stage-cost
structure of each mode and arises from an upper bound
on the trajectory-level KL divergence whose coefficient
is independent of the exploration policy. Although the resulting geometry does not necessarily
characterize the alternative instance minimizing the
exact KL divergence under a particular exploration policy,
it provides a common framework for constructing
statistically difficult alternatives across the
admissible policy class.

\subsection{Construction of Statistically Difficult
Alternative Systems}

In classical BAI, the optimality gap plays a central role
in characterizing the statistical difficulty of identifying
the best arm. In BMI, however, the optimality gap alone
does not characterize how difficult it is to construct
a competing instance with a different optimal mode. Indeed, two modes with identical optimality gaps may
require substantially different perturbations of their
underlying dynamical parameters to become optimal.
This distinction is governed, locally, by the sensitivity
of their optimal average expected costs to perturbations in the
system dynamics. We therefore seek a perturbation direction that produces
a large reduction in the optimal average cost while
remaining small in the weighted operator-norm geometry
established in Lemma \ref{lem:weighted-exploration-cost}.

Recall that our objective is to construct an admissible
perturbation $D_i$ of the individual system $\Theta_i$
satisfying the cost-reversal condition
\begin{equation}
J^\star(\Theta^{\star}_i-D_i;Q_i,R_i)
<
J^\star(\Theta_{i^\star}^{\star};Q_{i^\star},R_{i^\star}).
\label{eq:comp4-cost-reversal}
\end{equation}

Denote the optimality gap by
\[
\Delta_i
=
J^\star(\Theta^{\star}_i;Q_i,R_i)
-
J^\star(\Theta_{i^\star}^{\star};Q_{i^\star},R_{i^\star})
>0,
\]
and define the gradient
\[
H_i^\star
:=
\left.
\nabla_{\Theta_i}J^\star(\Theta_i;Q_i,R_i)
\right|_{\Theta_i=\Theta_i^\star}.
\]

Under differentiability, a first-order Taylor expansion
around $\Theta_i$ yields
\begin{equation}
\begin{aligned}
J^\star(\Theta^{\star}_i-D_i;Q_i,R_i)
={}&
J^\star(\Theta^{\star}_i;Q_i,R_i)
-
\langle H_i^\star,D_i\rangle_F\\
&+o(\|D_i\|_F).
\end{aligned}
\label{eq:comp4-taylor-expansion}
\end{equation}

Neglecting the higher-order remainder, the linearized
cost-reversal condition (\ref{eq:comp4-cost-reversal}) becomes
\begin{equation}
\langle H_i^\star,D_i\rangle_F>\Delta_i.
\label{eq:comp4-linearized-cost-reversal}
\end{equation}

The construction of an alternative instance therefore
involves two competing objectives. On the one hand,
Lemma~\ref{lem:weighted-exploration-cost} suggests
minimizing the weighted operator norm
$\|C_i^{-1/2}D_i\|_{\mathrm{op}}$ to obtain a stronger
exploration-cost lower bound. On the other hand, the
perturbation must induce a sufficiently large reduction
in the optimal average cost to reverse the ordering
of the modes, as required by
\eqref{eq:comp4-linearized-cost-reversal}. This motivates the normalized optimization problem
\begin{equation}
\max_{\|C_i^{-1/2}D\|_{\mathrm{op}}\leq1}
\langle H_i^\star,D\rangle_F,
\label{eq:comp4-normalized-optimization}
\end{equation}
whose solution identifies the perturbation direction
that achieves the largest first-order cost reduction
per unit of weighted operator-norm magnitude.

The following lemma characterizes the solution
of this optimization problem.

\begin{lemma}
\label{lem:optimal-perturbation-direction}

Define the weighted sensitivity of mode $i$ as
\begin{equation}
\begin{aligned}
\gamma_i
&:=
\|C_i^{1/2}H_i^\star\|_*.
\end{aligned}
\label{eq:comp4-weighted-sensitivity}
\end{equation}

Then
\begin{equation}
\max_{\|C_i^{-1/2}D\|_{\mathrm{op}}\leq1}
\langle H_i^\star,D\rangle_F
=
\gamma_i.
\label{eq:comp4-nuclear-duality}
\end{equation}

Equivalently,
\begin{equation}
\gamma_i
=
\sup_{D\neq0}
\frac{
\langle H_i^\star,D\rangle_F
}{
\|C_i^{-1/2}D\|_{\mathrm{op}}
}.
\label{eq:comp4-sensitivity-ratio}
\end{equation}

Furthermore, suppose that $\gamma_i>0$ and let
\[
C_i^{1/2}H_i^\star
=
U_i\Lambda_iV_i^\top
\]
be its compact singular value decomposition.
Then the perturbation direction
\begin{equation}
E_i:=C_i^{1/2}U_iV_i^\top
\label{eq:comp4-perturbation-direction}
\end{equation}
attains the maximum in
\eqref{eq:comp4-normalized-optimization}, with
\begin{align}
\|C_i^{-1/2}E_i\|_{\mathrm{op}}
&=1,
\label{eq:comp4-direction-normalization}\\
\langle H_i^\star,E_i\rangle_F
&=\gamma_i.
\label{eq:comp4-directional-sensitivity}
\end{align}

\end{lemma}

Lemma~\ref{lem:optimal-perturbation-direction}
reveals that $\gamma_i$ characterizes the maximum
first-order reduction in the optimal average cost
per unit of weighted perturbation magnitude. From an identification perspective, a larger $\gamma_i$
indicates that a smaller perturbation of the underlying
dynamics can produce a given first-order reduction in
the optimal average cost. Consequently, for a prescribed
optimality gap, greater sensitivity may allow the
construction of statistically less distinguishable
alternative instances, thereby increasing the
exploration requirement.

The nuclear norm $\|C_i^{1/2}H_i^\star\|_*$ thus arises naturally from the
interaction between the statistical geometry induced
by the trajectory-level KL divergence bound and the local
sensitivity of the Riccati-based optimal average cost.
In this sense, the difficulty of best-mode identification
is governed not only by the separation between the
optimal average costs of competing modes, but also by
their sensitivity to uncertainty in the underlying
system dynamics.

The direction $E_i$ provides a principled choice
for constructing alternative instances of the form
\[
\Theta_i'=\Theta^{\star}_i-s_iE_i,
\qquad s_i>0.
\]

Since $\|C_i^{-1/2}E_i\|_{\mathrm{op}}=1$, the weighted
operator norm of the resulting perturbation is simply
$s_i$. Moreover, its first-order contribution to the
reduction in the optimal average cost is $s_i\gamma_i$. While this construction identifies an optimal
first-order perturbation direction, the linearized
cost-reversal condition does not, by itself, guarantee
actual cost reversal for a finite perturbation.
It therefore remains to determine a perturbation
magnitude $s_i$ that ensures actual cost reversal
while preserving admissibility.

Although the preceding analysis identifies an optimal
first-order cost-reduction direction, establishing
actual cost reversal requires controlling the effect
of higher-order terms. Rather than imposing a directional cost-decrease
assumption along the perturbation segment, we evaluate
the performance of the reference optimal feedback
controller on the perturbed system. Since the optimal
average cost of the perturbed system cannot exceed
the cost achieved by this reference controller, its
closed-loop Lyapunov equation provides a means of
quantifying the finite cost reduction.

The following lemma establishes an explicit
Riccati-dependent bound on this reduction and
characterizes a perturbation radius within which
the reference feedback controller remains stabilizing.

\begin{lemma}
\label{lem:directional-riccati-reduction}

Suppose that $Q_i,R_i\succeq\alpha_0 I$, and let
$P(\Theta^{\star}_i)$ denote the stabilizing Riccati solution
associated with mode $i$.
Let $E_i$ be the perturbation direction constructed in
\eqref{eq:comp4-perturbation-direction}, with
$\gamma_i>0$.

For every
\begin{equation}
0\leq s\leq
\frac{\alpha_0}
{4\|P(\Theta_i^\star)\|_{\op}^{3/2}},
\label{eq:directional-stability-radius}
\end{equation}
the perturbed system $\Theta^*_i-sE_i$ is controllable
and satisfies
\begin{equation}
\begin{aligned}
J^\star(\Theta^{\star}_i-sE_i;Q_i,R_i)
\leq{}&
J^\star(\Theta^{\star}_i;Q_i,R_i)-\gamma_i s\\
&+
\frac{
256n\sigma_w^2\|P(\Theta^{\star}_i)\|_{\op}^5
}{
\alpha_0^3
}s^2.
\end{aligned}
\label{eq:directional-quadratic-cost}
\end{equation}
The cost matrices and process-noise covariance remain
unchanged throughout the perturbation.

\end{lemma}

Since the nominal pair $(A^i_*,B^i_*)$ is controllable and
the perturbed dynamics depend affinely on $s$, at least
one maximal minor of the controllability matrix is a
nonzero polynomial in $s$. Hence, controllability can
fail only at finitely many values of $s$. By continuity
of the optimal average cost, any perturbation inducing
a strict reversal of the optimality ordering can be
made arbitrarily slightly smaller to preserve
controllability without destroying the reversal.

Lemma~\ref{lem:directional-riccati-reduction} provides
a quantitative characterization of the cost reduction
achievable through finite directional perturbations.
The linear term in
\eqref{eq:directional-quadratic-cost} captures the
first-order sensitivity of the optimal average cost,
whereas the quadratic term bounds the higher-order
effects of perturbing the system dynamics. In particular, both the stability radius and the
quadratic correction depend explicitly on the operator
norm of the optimal Riccati solution. This allows us
to construct finite cost-reversing perturbations using
system-theoretic quantities, without introducing an
additional directional decrease parameter.

\subsubsection{Construction of Cost-Reversing Alternatives}

Having established a quantitative bound on the
cost reduction, we now determine a sufficient
perturbation magnitude for reversing the ordering
of the optimal and suboptimal modes.

Let $\mathcal M_{\mathrm{dir}}$ denote the subset
of $\mathcal M\setminus\{i^\star\}$ consisting of
modes with $\gamma_i>0$ satisfying
\begin{equation}
\Delta_i
\leq
\frac{
\alpha_0\gamma_i
}{
8\|P(\Theta_i^\star)\|_{\op}^{3/2}
}
\label{eq:directional-gap-stability}
\end{equation}
and
\begin{equation}
\Delta_i
<
\frac{
\alpha_0^3\gamma_i^2
}{
1024n\sigma_w^2\|P(\Theta_i^\star)\|_{\op}^5
}.
\label{eq:directional-gap-curvature}
\end{equation}

For inclusion in $\mathcal M_{\mathrm{dir}}$,
the alternative instance obtained by replacing
$\Theta_i$ with
$\Theta_i-(2\Delta_i/\gamma_i)E_i$
must also belong to the admissible instance class
$\mathfrak I$.
The cost matrices, process-noise distribution, and
parameters of all other modes remain unchanged.

Condition~\eqref{eq:directional-gap-stability}
ensures that the proposed perturbation lies within
the stabilizing neighborhood established in
Lemma~\ref{lem:directional-riccati-reduction},
whereas condition~\eqref{eq:directional-gap-curvature}
ensures that the higher-order correction does not
prevent actual cost reversal.

\begin{lemma}
\label{lem:cost-reversing-alternative}

For every $i\in\mathcal M_{\mathrm{dir}}$, define
\begin{equation}
\Theta_i'=\Theta^{\star}_i-s_iE_i,
\label{eq:alternative-instance}
\end{equation}
where
\begin{equation}
s_i=\frac{2\Delta_i}{\gamma_i}.
\label{eq:optimal-step-size}
\end{equation}

Then the resulting alternative BMI instance
$\mathcal I_{i,s_iE_i}$ belongs to $\mathfrak I$
and has mode $i$ as its unique optimal mode, with
\begin{equation}
J^\star(\Theta_i';Q_i,R_i)
<
J^\star(\Theta_{i^\star}^\star;Q_{i^\star},R_{i^\star}).
\label{eq:cost-reversal}
\end{equation}

Moreover, the weighted magnitude of the perturbation
satisfies
\begin{equation}
\|C_i^{-1/2}(\Theta^{\star}_i-\Theta_i')\|_{\op}
=
\frac{2\Delta_i}{\gamma_i}.
\label{eq:alternative-distance}
\end{equation}

\end{lemma}

Lemma~\ref{lem:cost-reversing-alternative} establishes
a direct relationship between the optimality gap,
the weighted sensitivity of the optimal average cost,
and the magnitude of a cost-reversing perturbation. For a prescribed optimality gap, a greater weighted
sensitivity permits the construction of a smaller
perturbation, provided that the sufficient gap and
admissibility conditions are satisfied.
Consequently, modes whose optimal average costs are
more sensitive to uncertainty in their dynamical
parameters may require more exploration to distinguish
them from the optimal mode.

\begin{remark}
\label{rem:directional-perturbation-size}

Conditions~\eqref{eq:directional-gap-stability}
and~\eqref{eq:directional-gap-curvature} are sufficient
conditions for the particular directional construction
considered here, rather than restrictions imposed
on every BMI instance or every suboptimal mode. Although these conditions may be conservative, they
provide explicit system-theoretic guarantees for
constructing cost-reversing alternatives. The resulting
lower bounds remain valid when
$\mathcal M_{\mathrm{dir}}$ is a proper subset of
$\mathcal M\setminus\{i^\star\}$, although the bound
becomes vacuous when this set is empty. Furthermore, the constructed perturbations need not
minimize the exact trajectory-level KL divergence
under a particular exploration policy. Instead,
they provide an analytically tractable construction
based on the cost-weighted perturbation geometry.
\end{remark}

\subsection{Fundamental Lower Bound on Exploration Cost}

The preceding analysis provides an explicit construction
of cost-reversing alternative BMI instances.
Before exploiting this construction, we characterize
the exploration-cost requirement in terms of the
smallest weighted perturbation magnitude capable of
reversing the ordering of the optimal and suboptimal
modes.

For any suboptimal mode $i$, define its single-mode
reversal radius, with $\inf\varnothing=+\infty$, by
\begin{equation*}
\begin{aligned}
d_i:=\inf\big\{&
\|C_i^{-1/2}D\|_{\op}:
\mathcal I_{i,D}\in\mathfrak I,\quad
J^\star(\Theta^{\star}_i-D;Q_i,R_i)
<
J^\star(\Theta_{i^\star}^{\star};Q_{i^\star},R_{i^\star})
\big\}.
\end{aligned}
\end{equation*}
The quantity $d_i$ characterizes the proximity of
the reference instance to an admissible alternative
in which mode $i$ becomes optimal, as measured
in the cost-weighted perturbation geometry.

For an algorithm that is admissible and
$\delta$-correct on the reference instance and all
admissible cost-reversing alternatives,
Lemma~\ref{lem:weighted-exploration-cost} implies
that
\begin{equation}
\mathcal C_i(\tau)
\geq
\frac{
2\sigma_w^2\kl(1-\delta,\delta)
}{
d_i^2
}.
\label{eq:exact-radius}
\end{equation}
This inequality follows by considering a sequence of
admissible cost-reversing perturbations whose weighted
magnitudes approach $d_i$.

The right-hand side of \eqref{eq:exact-radius} is
interpreted as zero when $d_i=+\infty$ and as infinity
when $d_i=0$.
Importantly, this characterization does not require
differentiability of the optimal average cost or
a particular construction of the perturbation direction.

The directional construction established in
Lemma~\ref{lem:cost-reversing-alternative}
provides an explicit upper bound on the reversal
radius for every $i\in\mathcal M_{\mathrm{dir}}$:
\[
d_i\leq\frac{2\Delta_i}{\gamma_i}.
\]

Consequently, the statistical difficulty of
identifying the optimal mode can be characterized
through the optimality gaps and the weighted
sensitivities of the optimal average costs.

\begin{theorem}
\label{thm:exploration-cost}

Under the stopped-KL conditions, suppose that the
same algorithm is admissible and $\delta$-correct
on the reference instance and the alternative
instances specified by
Lemma~\ref{lem:cost-reversing-alternative}.

Then, for $0<\delta<1/2$ and every
$i\in\mathcal M_{\mathrm{dir}}$,
\begin{equation}
\mathcal C_i(\tau)
\geq
\frac{
\sigma_w^2\gamma_i^2
}{
2\Delta_i^2
}
\kl(1-\delta,\delta).
\label{eq:exact-cost-lower}
\end{equation}

Consequently, the expected cumulative exploration
cost satisfies
\begin{equation}
\begin{aligned}
&\E_0\left[
\sum_{t<\tau}c_{I_t}(x_t,u_t)
\right]\geq
\frac{\sigma_w^2}{2}
\kl(1-\delta,\delta)
\sum_{i\in\mathcal M_{\mathrm{dir}}}
\frac{\gamma_i^2}{\Delta_i^2}.
\end{aligned}
\label{eq:total-cost-lower}
\end{equation}

\end{theorem}

Theorem~\ref{thm:exploration-cost} reveals that the
exploration cost required to identify the optimal mode
depends not only on the optimality gaps, but also on
the sensitivity of the optimal average costs to
perturbations in the underlying system dynamics. In particular, for a prescribed optimality gap,
a larger weighted sensitivity $\gamma_i$ increases
the exploration-cost lower bound. This reflects
the fact that a smaller perturbation of a highly
sensitive mode may suffice to reverse the ordering
of the modes.

Importantly, the exploration-cost lower bound does
not require the exploration algorithm to employ the
optimal feedback gain. The reference optimal feedback
controller in the preceding analysis is used solely
to certify cost reversal in the constructed
alternative instances.

However, converting the exploration-cost lower bound
into a lower bound on the expected identification time
requires an additional characterization of the
exploration cost that can be accumulated per unit
of time under the admissible policy class.

\subsection{Identification-Time Lower Bound under
Controllability Constraints}

Unlike classical BAI, where the exploration effort
is directly measured by the number of observations
collected from each arm, the exploration cost in BMI
depends on the state--input trajectory generated during
mode actuations. Consequently, the exploration-cost lower bound established
in Theorem~\ref{thm:exploration-cost} does not, by itself,
provide a lower bound on the identification time.
To establish such a relationship, we exploit the
prescribed $(\bar\alpha,\bar\beta)$-controllability
condition to regulate the accumulated state energy
inherited across successive mode actuations.

In particular, the conditional contraction inequality
\eqref{eq:conditional-state-contraction} provides a
means of bounding the expected accumulated state energy
at the switching instants. This bound can subsequently
be combined with the Riccati-based characterization
of the stage cost to relate exploration cost to
identification time.

We establish this relationship for the reference-feedback
policy class described in the following lemma.

\begin{lemma}
\label{lem:accumulated-exploration-cost}

Let $0=t_0<\cdots<t_K=\tau$ be stopping times defining
the $K$ activation intervals up to the identification
time $\tau$. Suppose that
\eqref{eq:conditional-state-contraction} holds over
all executed activation intervals, $x_0=0$, and
the states at the activation times and $\tau$ have
finite second moments. Assume that continuation and
mode-selection decisions are $\mathcal F_{t_k^-}$-measurable
and that $I_t$ is $\mathcal F_t$-measurable.

Under the optimal LQR feedback
$u_t=K(\Theta^{\star}_i)x_t$ whenever mode $i$ is active
in the reference instance, we have
\begin{equation}
\sum_{i\in\mathcal M}
\frac{\mathcal C_i(\tau)}
{\|P(\Theta^{\star}_i)\|_{\op}}
\leq
\sigma_w^2\Lambda_{\mathrm{BMI}}
\E_0[\tau],
\label{eq:exploration-budget}
\end{equation}
where
\begin{equation}
\Lambda_{\mathrm{BMI}}
:=
\max_{i\in\mathcal M}
\left\{
\frac{\tr(P(\Theta^{\star}_i))}
{\|P(\Theta^{\star}_i)\|_{\op}}
\right\}
+
\frac{\bar\beta}{1-\bar\alpha}.
\label{eq:system-exploration-coefficient}
\end{equation}
\end{lemma}

Lemma~\ref{lem:accumulated-exploration-cost} controls
a weighted aggregate of the expected exploration costs,
rather than imposing an individual exploration-cost
budget on each mode. This distinction is important because the state at
the beginning of an actuation interval is inherited
from the preceding mode. The accumulated-cost bound
therefore accounts for the coupling between successive
mode actuations without requiring independence between
the state trajectory, mode-selection decisions, and
the identification time. The coefficient $\Lambda_{\mathrm{BMI}}$ consists of
two components. The first captures the spectral
geometry of the optimal Riccati solutions through
the ratio of their trace to their operator norm.
The second accounts for the accumulated state energy
permitted by the prescribed controllability condition.

In particular, the coefficient does not require an
explicit characterization of the minimum dwell times.
Consequently, the bound accommodates dwell-time
requirements that depend on both the currently active
mode and the subsequent mode, provided that the
conditional contraction inequality is satisfied.

\subsection{System-Theoretic Characterization of
Identification Complexity}
\begin{theorem}
\label{thm:system-theoretic-time-lower}

Suppose that the conditions of
Theorem~\ref{thm:exploration-cost} hold, with
$Q_i,R_i\succeq\alpha_0^i I$ and
$\|\Theta_i^\star\|_{\mathrm{op}}\leq\vartheta_i$,
where $\alpha_0^i,\vartheta_i>0$.

Assume that $x_0=0$, that the feedback policy under
the reference instance is $u_t=K(\Theta_i^\star)x_t$
during the actuation of mode $i$, and that each
completed actuation interval followed by a subsequent
actuation satisfies
\begin{equation}
\left\|
\left(A_i^\star+B_i^\star K(\Theta_i^\star)\right)^{d_k}
\right\|_{\mathrm{op}}^2
\leq\bar\alpha,
\qquad \bar\alpha\in(0,1).
\end{equation}
where $d_k=t_{k+1}-t_k$ denotes the corresponding
actuation duration.

The actuation boundaries may be adaptively determined
stopping times, with mode selection and continuation
decisions measurable at the beginning of each
executed interval.

Then every $\delta$-correct BMI algorithm in the
specified admissible policy class, with
$0<\delta<1/2$, satisfies
\begin{equation}
\begin{aligned}
\E_0[\tau]
\geq{}&
\frac{
d_x\sigma_\omega^4(1-\bar\alpha)^2
\kl(1-\delta,\delta)
}{
4\displaystyle\max_{j\in\mathcal M}
\left(
\frac{\|P(\Theta_j^\star)\|_{\mathrm{op}}}{\alpha_0^j}
\right)
}
\sum_{i\in\mathcal M_{\mathrm{dir}}}
\frac{
(\alpha_0^i)^2
}{
(1+\vartheta_i^2)
\left(
\frac{\|P(\Theta_i^\star)\|_{\mathrm{op}}}{\alpha_0^i}
\right)
\Delta_i^2
}
\max\left\{
\begin{aligned}
&
\left[
\frac{1}{d_x}
\tr\left(
\frac{P(\Theta_i^\star)-Q_i}{\alpha_0^i}
\right)
\right]^2,
\\[4pt]
&
\left[
\frac{1}{d_x}
\tr\sqrt{
\frac{P(\Theta_i^\star)-Q_i}{\alpha_0^i}
}
\right]^2
\end{aligned}
\right\}.
\end{aligned}
\label{eq:operator-norm-time-lower}
\end{equation}
In particular, the following operator-norm
characterization holds:
\begin{equation}
\begin{aligned}
\E_0[\tau]
\geq{}&
\frac{
d_x\sigma_\omega^4(1-\bar\alpha)^2
\kl(1-\delta,\delta)
}{
4\displaystyle\max_{j\in\mathcal M}
\left(
\frac{\|P(\Theta_j^\star)\|_{\mathrm{op}}}{\alpha_0^j}
\right)
}
\sum_{i\in\mathcal M_{\mathrm{dir}}}
\frac{
(\alpha_0^i)^2
}{
(1+\vartheta_i^2)
\left(
\frac{\|P(\Theta_i^\star)\|_{\mathrm{op}}}{\alpha_0^i}
\right)
\Delta_i^2
}
\\
&\times
\max\left\{
\begin{aligned}
&
\left(
\frac{\|P(\Theta_i^\star)-Q_i\|_{\mathrm{op}}}
{d_x\alpha_0^i}
+
\frac{d_x-1}{d_x}
\frac{\lambda_{\min}(P(\Theta_i^\star)-Q_i)}
{\alpha_0^i}
\right)^2,
\\[4pt]
&
\left(
\frac{1}{d_x}
\sqrt{
\frac{\|P(\Theta_i^\star)-Q_i\|_{\mathrm{op}}}
{\alpha_0^i}
}
+
\frac{d_x-1}{d_x}
\sqrt{
\frac{\lambda_{\min}(P(\Theta_i^\star)-Q_i)}
{\alpha_0^i}
}
\right)^2
\end{aligned}
\right\}.
\end{aligned}
\label{eq:spectral-operator-norm-time-lower}
\end{equation}
\end{theorem}

Theorem~\ref{thm:system-theoretic-time-lower}
recovers the inverse-square gap dependence
$\Delta_i^{-2}$ and the logarithmic confidence
dependence $\log(1/\delta)$ familiar from classical
BAI, while explicitly incorporating the normalized
Riccati solutions, state dimension, and contraction
margin $1-\bar\alpha$.

The dimension dependence arises from two competing
mechanisms: the accumulated exploration-cost budget
scales at most linearly with $d_x$, whereas the
squared directional sensitivity scales at least
quadratically with $d_x$ when the average eigenvalues
of the normalized Riccati increments remain uniformly
bounded away from zero.

Consequently, in this regime, holding the remaining
positive system parameters fixed,
\eqref{eq:operator-norm-time-lower} yields

\begin{equation}
\begin{aligned}
\E_0[\tau]
=
\Omega\Bigg(
&\frac{
d_x(1-\bar\alpha)^2\log(1/\delta)
}{
\displaystyle\max_{j\in\mathcal M}
\left(
\frac{\|P(\Theta_j^\star)\|_{\mathrm{op}}}{\alpha_0^j}
\right)
}
\sum_{i\in\mathcal M_{\mathrm{dir}}}
\frac{1}{
\left(
\frac{\|P(\Theta_i^\star)\|_{\mathrm{op}}}{\alpha_0^i}
\right)
\Delta_i^2
}
\Bigg),
\end{aligned}
\label{eq:dimension-dependent-time-order}
\end{equation}
as $\delta\to0$.

Unlike the exploration-cost lower bound, the
identification-time lower bound relies on the
reference-feedback restriction. Extending it to
a broader class of exploration policies requires
a corresponding accumulated-cost characterization.


\section{Preliminaries for Algorithm Design}\label{sec:pre}

\subsection{System Identification and Confidence Sets}
\label{sec:ident}

We first outline the construction of a confidence
ellipsoid for the unknown dynamical parameters
$\Theta^{\star}$, suppressing the mode index for notational
simplicity and leaving detailed derivations to the
supplementary material.

Let $X_t$ and $Z_t$ denote the matrices whose rows are
$x_1^\top,\ldots,x_t^\top$ and
$z_0^\top,\ldots,z_{t-1}^\top$, respectively.
Given an initial parameter estimate $\Theta_0$ and
a regularization parameter $\lambda>0$, the regularized
least-squares estimator is obtained as
\begin{equation}
\widehat{\Theta}_t
=
\arg\min_{\Theta}
\left\{
\|X_t-Z_t\Theta\|_F^2
+
\lambda\|\Theta-\Theta_0\|_F^2
\right\}.
\end{equation}
The resulting estimator admits the closed-form
representation
\begin{equation}
\widehat{\Theta}_t
=
V_t^{-1}
\left(Z_t^\top X_t+\lambda\Theta_0\right),
\label{eq:LSE_Sol123}
\end{equation}
where the regularized covariance matrix is defined as
$V_t=\lambda I+\sum_{s=0}^{t-1}z_sz_s^\top$.

For a prescribed $\epsilon$ satisfying
$\|\Theta^{\star}-\Theta_0\|_F^2\leq\epsilon^2$ and a
confidence parameter $\delta\in(0,1)$, the confidence
ellipsoid is constructed as
\begin{equation}
\begin{aligned}
\mathcal C_t(\delta)
:=
\Big\{
\Theta\in\mathbb R^{(d_x+d_u)\times d_x}:\;
\tr\big(
(\Theta-\widehat{\Theta}_t)^\top
V_t(\Theta-\widehat{\Theta}_t)
\big)
\leq r_t
\Big\},
\end{aligned}
\label{eq:confSet1_tighterghfff2}
\end{equation}
where
\begin{equation}
r_t
=
\left(
\sigma_\omega
\sqrt{
2d_x\log
\frac{d_x\det(V_t)}
{\delta\det(\lambda I)}
}
+
\sqrt{\lambda}\epsilon
\right)^2.
\label{radius_centralEl_realTime200}
\end{equation}

Under the prescribed noise and initialization assumptions,
the confidence ellipsoids contain the true parameter
$\Theta^{\star}$ uniformly over time with probability at least
$1-\delta$; see \cite{chekan2024any}.

To adapt the above framework to the switched-system
setting, let $n_i(t)$ denote the cumulative number
of observations collected under mode $i\in\mathcal M$
prior to global time $t$, i.e.,
\begin{equation}
n_i(t)
:=
n_i(0)+
\sum_{s=0}^{t-1}
\mathbf{1}_{\{\sigma(s)=i\}},
\end{equation}
where $n_i(0)$ accounts for any observations available
at initialization.

Accordingly, the regularized covariance matrix
associated with mode $i$ at global time $t$ is
defined as
\begin{equation}
V_{i,t}
:=
V_{i,0}
+
\sum_{s=0}^{t-1}
\mathbf{1}_{\{\sigma(s)=i\}}
z_sz_s^\top,
\label{eq:mode-dependent-covariance}
\end{equation}
where $V_{i,0}=\lambda I$ if no initial observations
are incorporated.

Similarly, we denote the corresponding parameter
estimate, confidence ellipsoid, and squared confidence
radius by $\widehat{\Theta}_{i,t}$,
$\mathcal C_{i,t}(\delta)$, and $r_{i,t}$,
respectively.
Although indexed by the global time $t$, these
quantities are updated exclusively using observations
collected during actuations of mode $i$.
Consequently, their evolution is governed by the
mode-specific observation count $n_i(t)$.

The confidence sets constructed above are valid uniformly
in time by virtue of the self-normalized concentration
inequality of~\cite{abbasi2011improved}.
To establish a simultaneous confidence guarantee across
all modes, we allocate the confidence parameter as
$\delta=\bar{\delta}/|\mathcal M|$, where
$\bar{\delta}\in(0,1)$ denotes the prescribed overall
failure-probability tolerance.
Applying a union bound over all modes yields
\begin{equation}
\Pr\left(
\bigcap_{i\in\mathcal M}
\bigcap_{t\geq0}
\left\{
\Theta^{\star}_i\in
\mathcal C_{i,t}
\left(\frac{\bar{\delta}}{|\mathcal M|}\right)
\right\}
\right)
\geq1-\bar{\delta}.
\label{eq:joint-confidence-event}
\end{equation}
For notational simplicity, we henceforth write
$\mathcal C_{i,t}$ in place of
$\mathcal C_{i,t}(\bar{\delta}/|\mathcal M|)$.

\subsection{Optimism-Based Controller Synthesis}
\label{sec:controller-synthesis}

\cite{cohen2019learning} developed a computationally
efficient adaptive LQR framework based on relaxed
semidefinite programming (SDP) formulations of the
LQR problem, incorporating uncertainty in the unknown
dynamical parameters through confidence ellipsoids.
Building upon this framework, \cite{chekan2024any}
developed an anytime regret-guaranteed algorithm
employing appropriately tuned regularization and
input perturbations, together with a dwell-time-based
policy-update mechanism.
In this subsection, we adapt the underlying
controller synthesis framework to our setting.

\paragraph{Relaxed primal SDP.}
Given the confidence ellipsoid $\mathcal C_{i,t}$
associated with mode $i\in\mathcal M$ at global time
$t$, the relaxed primal SDP is formulated as
\begin{equation}
\begin{aligned}
\min_{\Sigma}\quad&
\begin{pmatrix}
Q_i & 0\\
0 & R_i
\end{pmatrix}
\bullet\Sigma\\
\text{s.t.}\quad&
\Sigma_{xx}
\succeq
\widehat{\Theta}_{i,t}^{\top}
\Sigma
\widehat{\Theta}_{i,t}
+W-
\mu_{i,t}
\left(\Sigma\bullet V_{i,t}^{-1}\right)I,\\
&
\Sigma:=
\begin{pmatrix}
\Sigma_{xx} & \Sigma_{xv}\\
\Sigma_{vx} & \Sigma_{vv}
\end{pmatrix}
\succeq0,
\end{aligned}
\label{eq:RelaxedSDP}
\end{equation}
where $W=\sigma_\omega^2I$ denotes the process-noise
covariance matrix, and $\Sigma$ is the relaxed
state--input covariance decision variable, partitioned
according to the state and control-input components.

The relaxation parameter $\mu_{i,t}$ is defined as
\begin{equation}
\mu_{i,t}
:=
r_{i,t}
+
\sqrt{r_{i,t}}\,
\vartheta_i
\|V_{i,t}\|_{\mathrm{op}}^{1/2},
\label{eq:relaxation-parameter}
\end{equation}
where the rationale for this choice is discussed in
\cite{chekan2024any}.

Let $\Sigma(\mathcal C_{i,t})$ denote an optimal
solution of the relaxed primal SDP
\eqref{eq:RelaxedSDP}.
Provided that $\Sigma_{xx}(\mathcal C_{i,t})$
is invertible, the corresponding deterministic
linear state-feedback gain is given by
\begin{equation}
K(\mathcal C_{i,t})
=
\Sigma_{vx}(\mathcal C_{i,t})
\Sigma_{xx}^{-1}(\mathcal C_{i,t}).
\label{eq:obtPol}
\end{equation}
The resulting nominal control policy is
$v=K(\mathcal C_{i,t})x$.

\paragraph{Relaxed dual SDP.}
While the relaxed primal SDP is primarily employed
for controller synthesis, its dual formulation plays
a central role in the subsequent stability analysis,
Riccati-based confidence-bound construction, and
minimum dwell-time design.
The corresponding dual program is given by
\begin{equation}
\begin{aligned}
\max_P\quad&
P\bullet W\\
\text{s.t.}\quad&
\begin{pmatrix}
Q_i-P & 0\\
0 & R_i
\end{pmatrix}
+
\widehat{\Theta}_{i,t}
P
\widehat{\Theta}_{i,t}^{\top}\succeq
\mu_{i,t}
\|P\|_*
V_{i,t}^{-1},\\
&P\succeq0.
\end{aligned}
\label{eq:RedSDP_DUAL}
\end{equation}

We denote an optimal solution of the relaxed dual
SDP \eqref{eq:RedSDP_DUAL} by $P(\mathcal C_{i,t})$.
The properties of this solution and its relationship
to the optimal Riccati solution $P(\Theta^{\star}_i)$
will be exploited in the subsequent analysis.
We refer the reader to
\cite{cohen2019learning,chekan2024any}
for further details on the underlying SDP relaxation.

\begin{assumption}\label{Ass_2}
For each mode $i\in\mathcal M$, we assume the availability
of an initial $(\kappa_0^i,\gamma_0^i)$-strongly stabilizing
policy $K_{i,0}$.
\end{assumption}

\subsection{Input Perturbation and Persistent Excitation}
\label{sec:input-perturbation}

The feedback policy obtained from the relaxed primal SDP
is linear in the state. Consequently,
its application alone may not provide sufficient excitation
for identifying the unknown dynamical parameters.
To address this issue, following the exploration mechanism
in \cite{chekan2024any}, we augment the feedback policy
with an independent Gaussian input perturbation.

Specifically, during epoch $r$, in which mode $i=s_r$
is active, the control input is given by
\begin{equation}
v_t =
K(\mathcal C_{i,t_r})x_t+\eta_t^i,
\qquad
t_r\leq t<t_{r+1},
\label{eq:perturbed-control-policy}
\end{equation}
where
\begin{equation}
\eta_t^i\sim\mathcal N(0,\Gamma_i),
\label{eq:input-perturbation-covariance}
\end{equation}
and $\Gamma_i\succ0$ denotes the covariance matrix of
the input perturbation associated with mode $i$.
The perturbations are generated independently across
time and independently of the process noise. Unlike regret-minimizing adaptive LQR algorithms, in which
the perturbation intensity typically diminishes over time
to balance exploration and cumulative control performance,
the objective of BMI is to identify the optimal mode
in the shortest possible time.
This distinction motivates the use of non-diminishing
input perturbations throughout the exploration process.


\subsection{Stability and Mode-Value Confidence Guarantees} 

\subsubsection{Within-Mode Stability Guarantees}

The proposed SBMI algorithm invokes
Algorithm~\ref{alg:SCCS} within its main loop to
determine the state-feedback gain and input
perturbation covariance for the selected mode.
To this end, SBMI provides the current mode-specific
confidence set and its associated estimation
statistics, together with the tuning parameter
$\bar\rho$.

Algorithm~\ref{alg:SCCS} also requires an initial
parameter estimate $\Theta_0^i$, an initialization
confidence radius, and a certified fallback policy
with its associated input perturbation covariance
for each mode. These quantities are obtained through
a mode-specific warm-up procedure, whose algorithm
and duration analysis are provided in
Appendix~\ref{app:bmi-warm-up}. Algorithm~\ref{alg:SCCS} employs a stability
certification condition to determine whether a
new feedback policy can be safely implemented.
If the condition is satisfied, the feedback policy
and its associated input perturbation covariance
are constructed using the most recent confidence
set. Otherwise, the algorithm implements the
certified policy synthesized at initialization,
together with its associated perturbation
covariance. The following theorem establishes uniform
strong-stability guarantees for the implemented
feedback policies and characterizes their input
perturbation covariances in terms of the optimal
Riccati solutions.

\begin{theorem}
\label{thm:BMI-stability}

Fix $\bar\rho\in[0,2]$ and let $\lambda>0$ be an
arbitrary regularization parameter.
For each mode $i\in\mathcal M$, let $\Theta_{i,0}$
and $\bar\kappa_i$ be the outputs of
Algorithm~\ref{alg:bmi-warm-up}.
Initialize the confidence set $\mathcal C_{i,0}$
using $\Theta_{i,0}$,
$V_{i,0}=\lambda I_{d_x+d_u^i}$, and
\[
r_{i,0}
=
\lambda\underline\epsilon_i^2
(\bar\kappa_i,\bar\rho).
\]

At the beginning of epoch $r$, with active mode
$i=s_r$, consider the stability certification
condition
\begin{equation}
\mu_{i,t_r}V_{i,t_r}^{-1}
\preceq
\frac{1}{2d_x\kappa_{i,t_r}^{\bar\rho+2}}
I_{d_x+d_u^i},
\label{eq:BMI-regularization-condition}
\end{equation}
where
\begin{equation}
\kappa_{i,t}
:=
\max\left\{
1,
\sqrt{
\frac{
2\|P(\mathcal C_{i,t})\|_{\mathrm{op}}
}{
\alpha_0^i
}
}
\right\}.
\label{eq:BMI-kappa}
\end{equation}

Then, on the simultaneous confidence event of
probability at least $1-\bar\delta$, the following
statements hold for all modes and epochs:

\begin{enumerate}

\item The initial parameter estimate satisfies
\begin{equation}
\|\Theta_{i,0}-\Theta_i^\star\|_F
\leq
\underline\epsilon_i(\bar\kappa_i,\bar\rho),
\label{eq:BMI-initial-accuracy}
\end{equation}
and $\kappa_i^\star\leq\bar\kappa_i$, where
\begin{equation}
\kappa_i^\star
:=
\sqrt{
\frac{2\|P(\Theta_i^\star)\|_{\mathrm{op}}}
{\alpha_0^i}
},
\qquad
\gamma_i^\star
:=
\frac{1}{2(\kappa_i^\star)^2}.
\label{eq:BMI-uniform-stability-parameters}
\end{equation}
Moreover, condition
\eqref{eq:BMI-regularization-condition}
is satisfied at initialization.

\item If condition
\eqref{eq:BMI-regularization-condition}
is satisfied at the beginning of epoch $r$,
the learner implements
\[
K_r=K(\mathcal C_{i,t_r}),
\]
with perturbation covariance
\begin{equation}
\Gamma_r
:=
\sigma_\omega^2
\left(
K_rK_r^\top+
\frac{
\|P(\mathcal C_{i,t_r})\|_{\mathrm{op}}
}{
\alpha_0^i
}I_{d_u^i}
\right).
\label{eq:bmi-perturbation-covariance}
\end{equation}

Otherwise, the learner implements the retained pair
\[
(K_r,\Gamma_r)
=
(K_{i,0}^{\mathrm{cert}},
\Gamma_{i,0}^{\mathrm{cert}}),
\]
where $K_{i,0}^{\mathrm{cert}}=K(\mathcal C_{i,0})$
and
\begin{equation}
\begin{aligned}
\Gamma_{i,0}^{\mathrm{cert}}
:=
\sigma_\omega^2
\left(
K_{i,0}^{\mathrm{cert}}
(K_{i,0}^{\mathrm{cert}})^\top
+
\frac{
\|P(\mathcal C_{i,0})\|_{\mathrm{op}}
}{
\alpha_0^i
}I_{d_u^i}
\right).
\end{aligned}
\label{eq:bmi-first-certified-covariance}
\end{equation}

\item In either case, the implemented feedback policy
is $(\kappa_i^\star,\gamma_i^\star)$-strongly
stabilizing, and the perturbation covariance
satisfies
\begin{equation}
\frac{\sigma_\omega^2}{2}I_{d_u^i}
\preceq
\Gamma_r
\preceq
\frac{
3\sigma_\omega^2\|P(\Theta_i^\star)\|_{\mathrm{op}}
}{
\alpha_0^i
}I_{d_u^i}.
\label{eq:bmi-uniform-perturbation-covariance}
\end{equation}

\end{enumerate}

The selected feedback gain and input perturbation
covariance remain fixed throughout the corresponding
epoch.

\end{theorem}

The proof is provided in
Appendix~\ref{app:proof-BMI-stability}.

\begin{algorithm}[H]
\caption{Stability-Certified Controller Synthesis (SCCS)}
\label{alg:SCCS}
\begin{algorithmic}[1]

\State \textbf{Input:}
$i$, $\mathcal C_{i,t}$, $V_{i,t}$, $\mu_{i,t}$, $\alpha_0^i$,
$(K_{i,0}^{\mathrm{cert}},\Gamma_{i,0}^{\mathrm{cert}})$,
and $\bar\rho\in[0,2]$

\State Solve the relaxed dual SDP~\eqref{eq:RedSDP_DUAL}
to obtain $P\gets P(\mathcal C_{i,t})$

\State Compute
$\kappa_{i,t}\gets
\max\{1,\sqrt{2\|P\|_{\mathrm{op}}/\alpha_0^i}\}$

\If{$\mu_{i,t}V_{i,t}^{-1}
\preceq
\dfrac{1}{2d_x\kappa_{i,t}^{\bar\rho+2}}
I_{d_x+d_u^i}$}

    \State Solve the relaxed primal SDP~\eqref{eq:RelaxedSDP}
    to obtain $K\gets K(\mathcal C_{i,t})$

    \State $\Gamma\gets
    \sigma_\omega^2
    \left(KK^\top+
    \frac{\|P\|_{\mathrm{op}}}{\alpha_0^i}I_{d_u^i}
    \right)$

\Else

    \State $(K,\Gamma)\gets
    (K_{i,0}^{\mathrm{cert}},\Gamma_{i,0}^{\mathrm{cert}})$

\EndIf

\State \textbf{Return} $(K,\Gamma)$

\end{algorithmic}
\end{algorithm}

\subsubsection{Confidence Bounds on the Optimal Riccati Solution}
\label{sec:riccati-confidence}

Having established the strong stability of the certified
feedback policies, we next investigate the accuracy of
the corresponding solutions of the relaxed dual SDP as
approximations of the optimal Riccati solutions.
The following theorem characterizes this approximation
error in terms of the uncertainty in the estimated
dynamical parameters, the accumulated regressor covariance,
and the stability-certification parameter $\bar\rho$.

\begin{theorem}
\label{lem:bmi-riccati-confidence}

Suppose that the conditions of
Theorem~\ref{thm:BMI-stability} hold.
Then, on the simultaneous confidence event of
probability at least $1-\bar\delta$, for every mode
$i\in\mathcal M$ and every post-warm-up policy-design
instant $t$ satisfying the stability certification
condition \eqref{eq:BMI-regularization-condition},
we have
\begin{equation}
\begin{aligned}
0\preceq P(\Theta_i^\star)-P(\mathcal C_{i,t})
\preceq
\frac{
4\mu_{i,t}
\|P(\mathcal C_{i,t})\|_*
\|P(\mathcal C_{i,t})\|_{\mathrm{op}}
}{
\alpha_0^i\lambda_{\min}(V_{i,t})
}I_{d_x}.
\end{aligned}
\label{eq:bmi-riccati-confidence-bound}
\end{equation}

Furthermore,
\begin{equation}
0\preceq P(\Theta_i^\star)-P(\mathcal C_{i,t})
\preceq
\frac{\alpha_0^i}{2}
\kappa_{i,t}^{2-\bar\rho}I_{d_x}.
\label{eq:bmi-rho-riccati-bound}
\end{equation}
\end{theorem}

The proof is provided in
Appendix~\ref{app:riccati-confidence}.

Theorem~\ref{lem:bmi-riccati-confidence} reveals the role
of the stability-certification parameter $\bar\rho$
in regulating the accuracy of the optimistic Riccati
solution. While $\bar\rho=0$ corresponds to the least
restrictive stability certification condition, increasing
$\bar\rho$ allows for a tighter bound in
\eqref{eq:bmi-rho-riccati-bound}, at the expense of a more
restrictive certification requirement and potentially
longer initialization.

This trade-off will subsequently be incorporated into
the identification-time complexity analysis.

\subsubsection{Stability-Induced Minimum Dwell Times}

To ensure control of the state norm under switching,
we impose a minimum dwell-time condition.
This section adapts the minimum dwell-time
characterization developed in \cite{chekan2026regret}
to the present best-mode identification framework.

\begin{theorem}[\cite{chekan2026regret}]
\label{thm:minimum_average_dwell_revised}

Consider the switched system described by
\eqref{eq:dyn_atttt}, and suppose that mode
$i=s_r\in\mathcal M$ is activated at time $t_r$.
Let $K_r$ denote the feedback policy selected by
Algorithm~\ref{alg:SCCS}, which remains fixed
throughout epoch $r$.
At time $t\geq t_r$, consider a prospective
transition to mode $j\in\mathcal M\setminus\{i\}$.
Let $\mathcal C_i$ and $\mathcal C_j$ denote the
confidence sets associated with the selected
feedback policies of the current and prospective
modes, respectively. Define
\begin{align}
\eta(\mathcal C_i)
&:=
\frac{
\lambda_{\min}(\mathcal H(\mathcal C_i))
}{
\lambda_{\max}(P(\mathcal C_i))
},
\label{wq:etaDef}\\
\rho(\mathcal C_\ell)
&:=
\frac{
\lambda_{\max}(P(\mathcal C_\ell))
}{
\lambda_{\min}(P(\mathcal C_\ell))
},
\qquad \ell\in\{i,j\}.
\label{eq:rhoDef}
\end{align}
For the selected feedback policies, define the
corresponding coefficients as
\begin{equation}
\rho_{i,r}:=\rho(\mathcal C_i),
\qquad
\rho_{j,t}:=\rho(\mathcal C_j),
\qquad
\eta_{i,r}:=\eta(\mathcal C_i).
\end{equation}

Then, on the simultaneous confidence event of
Theorem~\ref{thm:BMI-stability}, a sufficient
minimum dwell time for the transition from mode
$i$ to mode $j$ is given by
\begin{equation}
\tau_{i,j}(t)
:=
\max\left\{
1,
\left\lceil
\frac{
\ln\rho_{i,r}
+
\ln\rho_{j,t}
-
\ln\bar\alpha
}{
-\ln(1-\eta_{i,r})
}
\right\rceil
\right\},
\label{eq:tau_a_fast}
\end{equation}
where $\bar\alpha\in(0,1)$.

\end{theorem}

For a certified feedback policy associated with
$\mathcal C_{i,\ell}$, the matrix
$\mathcal H(\mathcal C_{i,\ell})$ is defined as
\begin{equation}
\begin{aligned}
\mathcal H(\mathcal C_{i,\ell})
:={}&
Q_i+
K(\mathcal C_{i,\ell})^\top
R_iK(\mathcal C_{i,\ell})
\\
&-
2\mu_{i,\ell}
\|P(\mathcal C_{i,\ell})\|_*
\begin{pmatrix}
I\\
K(\mathcal C_{i,\ell})
\end{pmatrix}^{\!\top}
V_{i,\ell}^{-1}
\begin{pmatrix}
I\\
K(\mathcal C_{i,\ell})
\end{pmatrix}.
\end{aligned}
\label{eq:HDef3p}
\end{equation}

Recall that Algorithm~\ref{alg:SCCS} implements
either a newly certified feedback policy or the
retained fallback policy
$K_{i,0}^{\mathrm{cert}}=K(\mathcal C_{i,0})$,
obtained immediately after warm-up.
Accordingly, four controller combinations arise
when considering a transition from mode $i$ to
mode $j$. The corresponding coefficients in
\eqref{eq:tau_a_fast} are summarized below:
\begin{equation}
\begin{array}{cc|ccc}
\text{Current}
&
\text{Next}
&
\rho_{i,r}
&
\rho_{j,t}
&
\eta_{i,r}
\\ \hline
\text{Certified}
&
\text{Certified}
&
\rho(\mathcal C_{i,t_r})
&
\rho(\mathcal C_{j,t})
&
\eta(\mathcal C_{i,t_r})
\\[1ex]
\text{Certified}
&
\text{Fallback}
&
\rho(\mathcal C_{i,t_r})
&
\rho(\mathcal C_{j,0})
&
\eta(\mathcal C_{i,t_r})
\\[1ex]
\text{Fallback}
&
\text{Certified}
&
\rho(\mathcal C_{i,0})
&
\rho(\mathcal C_{j,t})
&
\eta(\mathcal C_{i,0})
\\[1ex]
\text{Fallback}
&
\text{Fallback}
&
\rho(\mathcal C_{i,0})
&
\rho(\mathcal C_{j,0})
&
\eta(\mathcal C_{i,0})
\end{array}.
\label{eq:dwell-controller-combinations}
\end{equation}

Within the SBMI algorithm framework, the prospective
mode $j$ is determined by the gap-based exploration
rule.
Accordingly, setting $j=k_t$ in
\eqref{eq:tau_a_fast}, with the coefficients specified
in \eqref{eq:dwell-controller-combinations}, yields
the stability-induced minimum dwell-time threshold
$\tau_{s_r,k_t}(t)$.
Enforcing this threshold at each mode transition
ensures that SBMI satisfies the prescribed
$(\alpha,\beta)$-controllability condition.


\section{Safe Best-Mode Identification (SBMI) Algorithm}
\label{sec:solutionP}

\begin{algorithm}[t]
\caption{Safe Best-Mode Identification (SBMI)}
\label{alg:SBMI}
\small
\begin{algorithmic}[1]

\State \textbf{Input:}
$\{\mathcal C_{i,0},V_{i,0},
K_{i,0}^{\mathrm{cert}},
\Gamma_{i,0}^{\mathrm{cert}}\}_{i\in\mathcal M}$,
accuracy $\rho\geq0$,
confidence tolerance $\bar\delta\in(0,1)$,
$\bar\rho\in[0,2]$, $\bar\alpha\in(0,1)$,
and initial mode $s_0\in\mathcal M$

\State Initialize $t\gets0$, $r\gets0$, $t_0\gets0$,
and $n_i(0)\gets0$ for all $i\in\mathcal M$

\State Construct $[L_i(0),U_i(0)]$ for all $i\in\mathcal M$

\State $(K_r,\Gamma_r)\gets\operatorname{SCCS}(s_r,t_r)$

\While{\textnormal{true}}

    \State Compute
    $B_i(t)\gets
    \max_{j\in\mathcal M\setminus\{i\}}U_j(t)-L_i(t)$
    for all $i\in\mathcal M$

    \State Select $l_t\in\arg\min_{i\in\mathcal M}B_i(t)$

    \State Select
    $h_t\in\arg\max_{j\in\mathcal M\setminus\{l_t\}}U_j(t)$

    \State Set $B(t)\gets U_{h_t}(t)-L_{l_t}(t)$

    \If{$B(t)\leq\rho$}
        \State \textbf{break}
    \EndIf

    \State Select the nominal mode according to UGapE:
    \[
    k_t\in\arg\max_{i\in\{l_t,h_t\}}
    \bigl(U_i(t)-L_i(t)\bigr)
    \]

    \If{$k_t\neq s_r$}

        \State $(\widetilde K,\widetilde\Gamma)
        \gets\operatorname{SCCS}(k_t,t)$

        \State Compute the minimum dwell-time threshold
        $\tau_{s_r,k_t}(t)$ according to
        \eqref{eq:tau_a_fast}, using the coefficients
        specified in \eqref{eq:dwell-controller-combinations}
        for the currently implemented and prospective
        feedback policies

        \If{$t-t_r\geq\tau_{s_r,k_t}(t)$}

            \State $r\gets r+1$, $s_r\gets k_t$,
            $t_r\gets t$

            \State $(K_r,\Gamma_r)
            \gets(\widetilde K,\widetilde\Gamma)$

        \EndIf

    \EndIf

    \State Generate $\eta_t^{s_r}\sim\mathcal N(0,\Gamma_r)$

    \State Apply $u_t=K_rx_t+\eta_t^{s_r}$
    and observe $x_{t+1}$

    \State Update
    $n_i(t+1)\gets n_i(t)+\mathbf 1_{\{i=s_r\}}$
    for all $i\in\mathcal M$

    \State Update $V_{s_r,t+1}$, $\mathcal C_{s_r,t+1}$,
    and $[L_{s_r}(t+1),U_{s_r}(t+1)]$

    \State Keep the corresponding quantities of
    all other modes unchanged

    \State $t\gets t+1$

\EndWhile

\State \textbf{Return}
$\widehat i=l_t$, $T_{\mathrm{ID}}=t$

\end{algorithmic}
\end{algorithm}

In this section, we introduce the proposed online
algorithm, referred to as the \emph{Safe Best Mode
Identification (SBMI) algorithm}, which aims to
identify the mode with the minimum optimal average
expected cost. The algorithm employs the
stability-certified controller synthesis procedure
in Algorithm~\ref{alg:SCCS} and exploits the
mode-value confidence bounds established in
Corollary~\ref{cor:bmi-optimal-cost-confidence}
to guide exploration and determine when sufficient
statistical evidence has been accumulated to
identify the best mode.

\subsection{Mode-Value Confidence Intervals}
\label{sec:mode-value-confidence}

The Riccati confidence bounds established in
Theorem~\ref{lem:bmi-riccati-confidence} enable us
to construct confidence intervals for the optimal
average expected costs of individual modes.
These intervals constitute the statistical basis
of the gap-based exploration strategy developed
in the subsequent subsection.

\begin{corollary}
\label{cor:bmi-optimal-cost-confidence}

Suppose that the conditions of
Theorem~\ref{lem:bmi-riccati-confidence} hold
for mode $i$ at time $t$.

Define
\begin{equation}
\widehat J_{i,t}
:=
\sigma_\omega^2\tr\big(P(\mathcal C_{i,t})\big).
\end{equation}

Then, on the simultaneous confidence event,
\begin{equation}
\widehat J_{i,t}
\leq
J_i^\star
\leq
\widehat J_{i,t}
+
\mathcal R_{i,t}(\bar\rho),
\label{eq:bmi-average-cost-confidence}
\end{equation}
where
\begin{equation}
\mathcal R_{i,t}(\bar\rho)
:=
\frac{
2\sigma_\omega^2
\mu_{i,t}
\|P(\mathcal C_{i,t})\|_*^2
}{
\alpha_0^i\lambda_{\min}(V_{i,t})
\left(
1-\dfrac{1}{2\kappa_{i,t}^{\bar\rho}}
\right)
}.
\label{eq:bmi-rho-confidence-radius}
\end{equation}

\end{corollary}

Under the persistent-excitation and state-growth
guarantees, the confidence radius
$\mathcal R_{i,t}(\bar\rho)$ decreases, up to
logarithmic factors, at a rate proportional to
$1/\sqrt{n_i(t)}$.
Its precise dependence on the mode-specific
observation count, the underlying state trajectory,
and the system-theoretic parameters will be
characterized in the identification-time analysis.

Recalling that the reward associated with mode $i$
is defined as $g_i=-J_i^\star$, we use
Corollary~\ref{cor:bmi-optimal-cost-confidence}
to construct the corresponding reward confidence
interval.
Whenever the stability certification
condition~\eqref{eq:BMI-regularization-condition}
is satisfied, we define
\begin{equation}
\begin{aligned}
L_i(t)&:=-\widehat J_{i,t}
-\mathcal R_{i,t}(\bar\rho),\\
U_i(t)&:=-\widehat J_{i,t}.
\end{aligned}
\label{eq:bmi-reward-confidence}
\end{equation}

Otherwise, we retain the reward lower confidence
bound obtained at initialization, where the stability
certification condition is guaranteed to hold, while
exploiting the optimism property of the most recent
cost estimate to define
\begin{equation}
\begin{aligned}
L_i(t)&:=-\widehat J_{i,0}
-\mathcal R_{i,0}(\bar\rho),\\
U_i(t)&:=-\widehat J_{i,t}.
\end{aligned}
\label{eq:bmi-initial-reward-confidence}
\end{equation}

Although the stability certification condition need
not hold at every policy-design instant, the retained
certified policy ensures stability and persistent
excitation during the corresponding epochs.
As established in the subsequent identification-time
analysis, these epochs contribute only a
polylogarithmic overhead to the identification time.

Define the simultaneous reward confidence event as
\begin{equation}
\mathcal E
:=
\bigcap_{t\geq0}
\bigcap_{i\in\mathcal M}
\left\{
L_i(t)\leq g_i\leq U_i(t)
\right\}.
\label{eq:app-ugape-event}
\end{equation}
By the simultaneous parameter confidence guarantee
in \eqref{eq:joint-confidence-event} and
Corollary~\ref{cor:bmi-optimal-cost-confidence},
we have
\[
\Pr(\mathcal E)\geq1-\bar{\delta}.
\]
Unlike classical bandit settings, this confidence
guarantee is obtained by propagating uncertainty
in the estimated dynamical parameters through
the Riccati-based characterization of the optimal
average expected cost, rather than by constructing
confidence intervals directly from reward observations.

For each mode $i\in\mathcal M$, define the
confidence-interval width as
\begin{equation}
d_i(t):=U_i(t)-L_i(t).
\label{eq:app-ugape-width}
\end{equation}
By \eqref{eq:bmi-reward-confidence} and
\eqref{eq:bmi-initial-reward-confidence}, the
confidence-interval width $d_i(t):=U_i(t)-L_i(t)$
is given by
\begin{equation}
d_i(t)=
\begin{cases}
\mathcal R_{i,t}(\bar\rho),
& \text{if certification holds},\\[1mm]
\widehat J_{i,0}
+\mathcal R_{i,0}(\bar\rho)
-\widehat J_{i,t},
& \text{otherwise}.
\end{cases}
\label{eq:bmi-reward-confidence-width}
\end{equation}
The confidence intervals need not be symmetric
around a reward estimate.

\paragraph{Gap-based mode selection.}

Inspired by the UGapE framework
\cite{gabillon2012best}, we employ a gap-based
selection mechanism that directs exploration toward
modes whose uncertainties prevent the identification
of the best mode.

For every $i\in\mathcal M$, define the index
\begin{equation}
B_i(t)
:=
\max_{j\in\mathcal M\setminus\{i\}}
U_j(t)-L_i(t).
\label{eq:app-ugape-index}
\end{equation}
This index quantifies the largest plausible advantage
of a competing mode over mode $i$, given the
available confidence intervals. The algorithm identifies a candidate mode $l_t$
and its most competitive challenger $u_t$ according to
\begin{align}
l_t
&\in
\underset{i\in\mathcal M}{\operatorname{arg\,min}}
\,B_i(t),
\label{eq:app-ugape-candidate}\\
u_t
&\in
\underset{j\in\mathcal M\setminus\{l_t\}}
{\operatorname{arg\,max}}
\,U_j(t).
\label{eq:app-ugape-challenger}
\end{align}
The corresponding stopping index is defined as
\begin{equation}
B(t):=B_{l_t}(t)=U_{u_t}(t)-L_{l_t}(t).
\label{eq:app-ugape-stopping-index}
\end{equation}

On the confidence event $\mathcal E$, the
suboptimality of the candidate mode satisfies
\begin{equation}
J_{l_t}^\star-J_{i^\star}^\star
=
g_{i^\star}-g_{l_t}
\leq
\max\{0,B(t)\}.
\end{equation}
Consequently, for a prescribed accuracy
$\rho\geq0$, the algorithm terminates when
$B(t)\leq\rho$ and returns $l_t$ as the
identified mode.
The identification time is therefore given by
\begin{equation}
T_{\mathrm{ID}}
:=
\inf\left\{
t\geq0:B(t)\leq\rho
\right\}.
\label{eq:bmi-identification-time}
\end{equation}

Whenever the stopping condition is not satisfied,
the algorithm selects the nominal exploration mode
according to
\begin{equation}
k_t\in
\underset{i\in\{l_t,u_t\}}{\operatorname{arg\,max}}
\,d_i(t).
\label{eq:app-ugape-sampling}
\end{equation}
That is, among the candidate mode and its challenger,
the algorithm prioritizes the mode with the greater
uncertainty in its optimal average expected cost.
Throughout, ties are resolved using a fixed
tie-breaking rule.

\paragraph{Stability-constrained switching.}

Unlike classical UGapE, the nominal exploration
decision in \eqref{eq:app-ugape-sampling} is subject
to the minimum dwell-time requirement established in
Theorem~\ref{thm:minimum_average_dwell_revised}.

Throughout epoch $r$, the active mode $s_r$ is
operated under
\begin{equation}
v_t=K_rx_t+\eta_t^{s_r},
\qquad
\eta_t^{s_r}\sim\mathcal N(0,\Gamma_r),
\label{eq:bmi-epoch-control}
\end{equation}
where $(K_r,\Gamma_r)$ is obtained through
Algorithm~\ref{alg:SCCS} at time $t_r$.
While this pair remains fixed throughout the epoch,
the confidence set and reward confidence interval
of the active mode are updated after each observation,
allowing the nominal exploration mode $k_t$ to change.

Whenever $k_t\neq s_r$, the learner invokes
Algorithm~\ref{alg:SCCS} for the prospective mode
$k_t$ and evaluates the corresponding dwell-time
threshold $\tau_{s_r,k_t}(t)$.
The transition is permitted only if
\begin{equation}
t-t_r\geq\tau_{s_r,k_t}(t).
\label{eq:bmi-switching-condition}
\end{equation}
Accordingly, the switching instants are defined
recursively as
\begin{equation}
t_{r+1}:=
\inf\left\{
\begin{aligned}
&t_r<t<T_{\mathrm{ID}}:\\
&k_t\neq s_r,\quad
t-t_r\geq\tau_{s_r,k_t}(t)
\end{aligned}
\right\},
\label{eq:bmi-switching-instants}
\end{equation}
with $s_{r+1}=k_{t_{r+1}}$ whenever
$t_{r+1}<\infty$.

Thus, the gap-based exploration rule determines
which mode to explore, whereas the minimum dwell-time
requirement determines when the transition is
dynamically admissible.
The resulting Safe Best-Mode Identification (SBMI)
procedure is presented in Algorithm~\ref{alg:SBMI}.

\section{Identification-Time Upper Bound for SBMI}
\label{sec:theoreticalg}

We begin by establishing the properties of the
gap-based mode selection rule underlying SBMI.
These results characterize the relationship between
the stopping index, the optimality gaps, and the
confidence-interval widths of the nominally selected
modes.
We subsequently incorporate the effect of
stability-imposed dwell times to characterize the
identification time of SBMI.

\begin{lemma}
\label{lem:app-ugape-one}

On the simultaneous confidence event $\mathcal E$,
for every decision time $t$ and every suboptimal
mode $i\in\mathcal M\setminus\{i^\star\}$,
\begin{equation}
B_i(t)
\geq
g_{i^\star}-g_i
=
\Delta_i.
\label{eq:app-ugape-lemma-one}
\end{equation}

\end{lemma}

\begin{lemma}
\label{lem:app-ugape-two}

On the simultaneous confidence event $\mathcal E$,
let $k_t$ denote the nominal exploration mode selected
at decision time $t$ according to
\eqref{eq:app-ugape-sampling}.

Then
\begin{equation}
B(t)
\leq
\min\left\{
d_{k_t}(t),\,
2d_{k_t}(t)-\Delta_{k_t}
\right\}.
\label{eq:app-ugape-lemma-two}
\end{equation}
\end{lemma}

The proofs of Lemmas~\ref{lem:app-ugape-one}
and~\ref{lem:app-ugape-two} are deferred to the
appendix.

Lemma~\ref{lem:app-ugape-one} establishes the
statistical validity of the stopping criterion,
whereas Lemma~\ref{lem:app-ugape-two} relates
the termination of the identification process to
the confidence-interval width of the nominally
selected exploration mode. The confidence intervals established in
Corollary~\ref{cor:bmi-optimal-cost-confidence}
connect the statistical uncertainty governing
the gap-based exploration rule to the
system-theoretic properties of individual modes.
Under persistent excitation, the minimum eigenvalue
of the mode-specific covariance matrix grows
at least linearly with the number of collected
observations, while Lemma~\ref{lem:defCbarz}
controls the growth of the confidence-radius
numerator. Combining these results, we characterize
the number of observations required from each mode
before it can no longer be nominally selected
for exploration. The identification complexity of SBMI is governed
by both statistical and system-theoretic requirements.
In particular, five contributions arise in the
identification-time analysis.

\paragraph{Warm-up phase.}
The warm-up phase provides the initial parameter
estimate, confidence set, and certified fallback
controller for each mode, without requiring prior
knowledge of its optimal average cost.
The corresponding duration $\tau_i^w$ and its
dependence on the system-theoretic parameters and
the initial stabilizing controller are characterized
in Appendix~\ref{app:bmi-warm-up}.

\paragraph{Persistent excitation.}
The contribution $\tau_i^{\mathrm{PE}}$
characterizes the number of observations required
before the high-probability linear lower bound
on the minimum eigenvalue of the mode-specific
covariance matrix becomes valid.

\paragraph{Stability certification.}
Whenever the stability certification
condition~\eqref{eq:BMI-regularization-condition}
fails at a controller-synthesis instant, the learner
relies on the retained certified controller.
The contribution $\tau_i^{\mathrm{cert}}(\bar\rho)$
characterizes the observation requirement for
satisfying this condition. As established in the
subsequent analysis, the number of observations
collected while the current confidence set remains
uncertified grows at most polylogarithmically
with time.

\paragraph{Gap-dependent statistical exploration.}
The contribution $\tau_i^{\mathrm{gap}}(\rho)$
characterizes the number of observations required
to reduce the confidence-interval width sufficiently
for statistical discrimination among modes.
This contribution captures the interplay between
the optimality gaps and the system-theoretic
properties of the individual modes.

\paragraph{Stability-induced lock-up.}
An intended transition may be delayed by the
minimum dwell-time requirement, resulting in
additional observations beyond those required
by the gap-based exploration rule.
This contribution is characterized by the uniform
upper bound $\overline\tau_i$ on the dwell-time
thresholds associated with transitions from mode $i$.

While the warm-up duration and stability-induced
lock-up contribute additively to the identification
time, persistent excitation, stability certification,
and statistical discrimination are addressed
concurrently through the same observations.
Consequently, the identification-time upper bound
takes the form (\ref{eq:sbmi-warm-up-order-main}).
Among these contributions, only
$\tau_i^{\mathrm{gap}}(\rho)$ exhibits explicit
polynomial dependence on the optimality gaps
and consequently governs the identification
complexity in the small-gap regime.

The following theorem characterizes the individual
contributions in
\eqref{eq:identification-time-bound}
and establishes the identification-time upper
bound of SBMI.

\begin{theorem}
\label{thm:sbmi-identification-time-upper}

Fix $\bar\rho\in[0,2]$ and a stopping threshold
$\rho\geq0$, and set $\lambda=\sigma_\omega^2$.
Suppose that the preceding stability, confidence-set,
and mode-specific persistent-excitation guarantees
hold for Algorithm~\ref{alg:SBMI}, and that the
optimal mode $i^\star$ is unique.
Choose the warm-up dwell durations according to
the strong-stability parameters of the initial
feedback policies.
Then, with probability at least $1-\bar\delta$,
Algorithm~\ref{alg:SBMI} terminates and returns
a mode $\widehat i$ satisfying
\[
J_{\widehat i}^\star-J_{i^\star}^\star\leq\rho.
\]

Furthermore, its identification time satisfies
\begin{equation}
\begin{aligned}
\tau
\leq
\tau^{\mathrm{UB}}(\rho,\bar\rho)
:=
\sum_{i\in\mathcal M}
\Big[
&\tau_i^w(\bar\rho)
+\overline\tau_i+
\max\big\{
\tau_i^{\mathrm{PE}}(\rho,\bar\rho),
\tau_i^{\mathrm{cert}}(\rho,\bar\rho),
\tau_i^{\mathrm{gap}}(\rho,\bar\rho)
\big\}
\Big].
\end{aligned}
\label{eq:identification-time-bound}
\end{equation}

The individual contributions admit the following
system-theoretic characterizations.

\begin{enumerate}

\item \textbf{Warm-up duration:}

\begin{equation}
\begin{aligned}
\tau_i^w(\bar\rho)
\leq
\widetilde{\mathcal O}\Bigg(
&
\frac{1}{\gamma_0^i}
\log\frac{2\kappa_0^i}{\sqrt{\bar\alpha}}
+
d_x^3(d_x+d_u^i)(1+\vartheta_i^2)
\left(
\frac{2\|P(\Theta_i^\star)\|_{\mathrm{op}}}
{\alpha_0^i}
\right)^{\bar\rho+2}
(1+\bar\rho)
\log\frac{e\kappa_0^i}
{\gamma_0^i\bar\delta}
\Bigg).
\end{aligned}
\label{eq:sbmi-warm-up-order-main}
\end{equation}

\item \textbf{Persistent excitation:}

\begin{equation}
\tau_i^{\mathrm{PE}}(\rho,\bar\rho)
\leq
\widetilde{\mathcal O}\left(
(d_x+d_u^i)(1+\bar\rho)
\log\frac{e}{\bar\delta}
\right).
\label{eq:sbmi-pe-coefficient}
\end{equation}

\item \textbf{Stability certification:}

\begin{equation}
\begin{aligned}
\tau_i^{\mathrm{cert}}(\rho,\bar\rho)
\leq
\widetilde{\mathcal O}\Bigg(
&
\frac{
d_x^4(d_x+d_u^i)^2(1+\vartheta_i^2)
}{
(1-\sqrt{\bar\alpha})^2
}
\left(
\frac{2\|P(\Theta_i^\star)\|_{\mathrm{op}}}
{\alpha_0^i}
\right)^{\bar\rho+3}
\max_{j\in\mathcal M}
\left\{
(1+\vartheta_j^2)
\left[
\frac{\|P(\Theta_j^\star)\|_{\mathrm{op}}^2}
{(\alpha_0^j)^2}
+
\frac{(\kappa_0^j)^4}{\gamma_0^j}
\right]
\right\}
\\
&\times
\left(
1+\frac{\|x_0\|_2^2}{\sigma_\omega^2}
\right)
(1+\bar\rho)^2
\log^2\frac{e}{\bar\delta}
\Bigg).
\end{aligned}
\label{eq:sbmi-cert-coefficient}
\end{equation}

\item \textbf{Gap-dependent statistical exploration:}

\begin{equation}
\begin{aligned}
\tau_i^{\mathrm{gap}}(\rho,\bar\rho)
\leq
\widetilde{\mathcal O}\Bigg(
1+
&
\frac{
\sigma_\omega^4
d_x^6(d_x+d_u^i)^2
(1+\vartheta_i^2)
\|P(\Theta_i^\star)\|_{\mathrm{op}}^5
}{
(\alpha_0^i)^3
(1-\sqrt{\bar\alpha})^2
\max\{\rho,\widetilde\Delta_i\}^2
}
\max_{j\in\mathcal M}
\left\{
(1+\vartheta_j^2)
\left[
\frac{\|P(\Theta_j^\star)\|_{\mathrm{op}}^2}
{(\alpha_0^j)^2}
+
\frac{(\kappa_0^j)^4}{\gamma_0^j}
\right]
\right\}
\\
&\times
\left(
1+\frac{\|x_0\|_2^2}{\sigma_\omega^2}
\right)
(1+\bar\rho)^2
\log^2\frac{e}{\bar\delta}
\Bigg).
\end{aligned}
\label{eq:sbmi-stat-coefficient}
\end{equation}

\item \textbf{Stability-induced lock-up:}

\begin{equation}
\begin{aligned}
\overline\tau_i
\lesssim
\frac{\|P(\Theta_i^\star)\|_{\mathrm{op}}}{\alpha_0^i}
\log\left(
\frac{4}{\bar\alpha}
\frac{\|P(\Theta_i^\star)\|_{\mathrm{op}}}{\alpha_0^i}
\max_{j\in\mathcal M}
\frac{\|P(\Theta_j^\star)\|_{\mathrm{op}}}{\alpha_0^j}
\right).
\end{aligned}
\label{eq:sbmi-lockup-order}
\end{equation}

\end{enumerate}

Here, $x_0$ denotes the initial state prior to
the warm-up phase, and $\widetilde{\mathcal O}$
suppresses logarithmic factors in the dimensions,
system-theoretic parameters, and optimality gaps,
while retaining the displayed dependence on
$\bar\rho$ and $\bar\delta$.

\end{theorem}

The upper-bound characterization established in
Theorem~\ref{thm:sbmi-identification-time-upper}
is minimized with respect to the tuning parameter
$\bar\rho$ by choosing $\bar\rho=0$.
Table~\ref{tab:sbmi-complexity-summary} summarizes
the resulting dominant dependencies of the individual
contributions for exact best-mode identification.

\begin{table}[H]
\centering
\captionsetup{font=footnotesize}
\caption{Dominant dependencies of the SBMI identification-time
upper bound for $\rho=\bar\rho=0$, suppressing logarithmic
factors except those involving $\bar\delta$.}
\label{tab:sbmi-complexity-summary}

\footnotesize
\renewcommand{\arraystretch}{1.8}
\setlength{\tabcolsep}{4pt}

\begin{tabular*}{\linewidth}{@{\extracolsep{\fill}}lcccc@{}}
\hline

Contribution
& Dimension
& Riccati
& Gap
& Confidence
\\
\hline

Warm-up
& $d_x^3(d_x+d_u^i)$
& $\left(\frac{\|P(\Theta_i^\star)\|_{\mathrm{op}}}
{\alpha_0^i}\right)^2$
& --
& $\log(1/\bar\delta)$
\\

Persistent excitation
& $d_x+d_u^i$
& --
& --
& $\log(1/\bar\delta)$
\\

Stability certification
& $d_x^4(d_x+d_u^i)^2$
& $\left(\frac{\|P(\Theta_i^\star)\|_{\mathrm{op}}}
{\alpha_0^i}\right)^3
\max_{j\in\mathcal M}
\left(\frac{\|P(\Theta_j^\star)\|_{\mathrm{op}}}
{\alpha_0^j}\right)^2$
& --
& $\log^2(1/\bar\delta)$
\\

Statistical exploration
& $d_x^6(d_x+d_u^i)^2$
& $\left(\frac{\|P(\Theta_i^\star)\|_{\mathrm{op}}}
{\alpha_0^i}\right)^5
\max_{j\in\mathcal M}
\left(\frac{\|P(\Theta_j^\star)\|_{\mathrm{op}}}
{\alpha_0^j}\right)^2$
& $\Delta_i^{-2}$
& $\log^2(1/\bar\delta)$
\\

Stability-induced lock-up
& --
& $\frac{\|P(\Theta_i^\star)\|_{\mathrm{op}}}{\alpha_0^i}$
& --
& --
\\

\hline
\end{tabular*}
\end{table}

As summarized in Table~\ref{tab:sbmi-complexity-summary},
only statistical exploration exhibits an inverse-square
dependence on the optimality gaps.
The confidence dependence is logarithmic for warm-up
and persistent excitation, and quadratic logarithmic
for stability certification and statistical exploration.
The latter exhibits a stronger polynomial dependence
on the optimal Riccati solutions, reflecting the
sensitivity of the optimal average cost to model
uncertainty. In contrast, the lock-up contribution
is independent of the gaps and confidence level,
and scales linearly with $\|P(\Theta_i^\star)\|_{\mathrm{op}}$,
up to logarithmic factors.
\subsection{Comparison of the Upper and Lower Bounds}
\label{subsec:comparison-upper-lower}

We now compare the identification-time upper bound
of SBMI in
Theorem~\ref{thm:sbmi-identification-time-upper}
with the system-theoretic lower bound in
Theorem~\ref{thm:system-theoretic-time-lower},
focusing on exact best-mode identification
($\rho=0$) with $\bar\rho=0$.

\paragraph{Gap and confidence dependencies.}
Both bounds exhibit an inverse-square dependence
on the optimality gaps, $\Delta_i^{-2}$, for the
directionally eligible modes. Thus, the gap dependence
familiar from classical BAI is recovered despite the
controlled evolution of the observations and the
stability-induced switching constraints.
Regarding confidence, the lower bound scales as
$\log(1/\delta)$, whereas the gap-dependent upper
bound scales as $\log^2(1/\bar\delta)$.

\paragraph{Riccati dependence.}
A substantial discrepancy remains in the dependence
on the optimal Riccati solutions.
In particular, when the normalized state-cost
matrices remain uniformly bounded and the normalized
Riccati norms become sufficiently large, the
operator-norm contribution to the lower bound
contains the dependence
\[
\frac{
\|P(\Theta_i^\star)\|_{\mathrm{op}}/\alpha_0^i
}{
\displaystyle\max_{j\in\mathcal M}
\left(\|P(\Theta_j^\star)\|_{\mathrm{op}}/\alpha_0^j\right)
},
\]
whereas the gap-dependent upper-bound characterization
contains, up to logarithmic factors,
\[
\left(
\frac{\|P(\Theta_i^\star)\|_{\mathrm{op}}}{\alpha_0^i}
\right)^5
\max_{j\in\mathcal M}
\left(
\frac{\|P(\Theta_j^\star)\|_{\mathrm{op}}}{\alpha_0^j}
\right)^2.
\]
This discrepancy highlights the potential for
improving the system-theoretic dependence of the
statistical exploration requirement.

\paragraph{Dimension dependence.}
The state dimension enters the lower bound through
two competing mechanisms. While the accumulated
exploration-cost budget scales linearly with $d_x$,
the squared directional sensitivity scales at least
quadratically with $d_x$ when the minimum eigenvalues
of the normalized Riccati increments remain uniformly
bounded away from zero. Consequently, the resulting
lower-bound coefficient scales at least linearly
with $d_x$, holding the remaining system quantities
fixed. In contrast, the gap-dependent upper bound
exhibits a polynomial dimension dependence of
$d_x^6(d_x+d_u^i)^2$, up to logarithmic factors.

\paragraph{Contraction-margin dependence.}
The upper and lower bounds exhibit contrasting
dependencies on the contraction margin
$1-\bar\alpha$. Specifically, the stability-certification
and statistical exploration requirements scale
inversely quadratically with $1-\bar\alpha$,
whereas the lower bound scales quadratically
with this margin.
Moreover, stronger contraction reduces the
derived state-energy bounds but increases the
stability-induced lock-up requirement.
This reveals a trade-off in the upper-bound
characterization between statistical efficiency
and switching flexibility.

\paragraph{Scope of the comparison.}
The upper bound provides a high-probability guarantee
for SBMI, whereas the lower bound characterizes
the expected identification time within the
prescribed admissible policy class.
Consequently, the matching inverse-square gap
dependencies do not, by themselves, establish
the order optimality of SBMI.
Establishing matching bounds under comparable
policy classes and performance criteria, particularly
with respect to the Riccati solutions, dimensions,
and contraction margin, remains an important
direction for future research.

\section{Conclusion}
\label{sec:conclusion}

This paper introduced the problem of best-mode
identification in switched dynamical systems, extending
the classical best-arm identification framework to
settings in which information acquisition, system
dynamics, and stability constraints are inherently
coupled. For switched linear quadratic systems with
unknown mode dynamics, we developed SBMI, a
fixed-confidence identification algorithm that
integrates adaptive control, uncertainty quantification,
gap-dependent exploration, and stability-aware
switching. We established a finite-time identification guarantee
and explicitly characterized its dependence on the
optimality gaps, confidence level, state and input
dimensions, optimal Riccati solutions, and prescribed
contraction margin. The analysis distinguishes the
complexity contributions arising from statistical
exploration, stability certification, persistent
excitation, and stability-induced switching restrictions.
Complementary information-theoretic lower bounds
recover the inverse-square gap dependence familiar
from classical best-arm identification while revealing
additional dependencies on the spectral properties
of the optimal Riccati solutions and the state
dimension. Several directions remain open, including establishing
matching upper and lower bounds with respect to the
system-theoretic parameters, extending the
identification-time lower bound to broader classes
of adaptive exploration policies, and jointly
optimizing exploration and switching-stability
requirements. More broadly, extending best-mode identification beyond linear-quadratic systems offers a promising direction. Another natural extension is to incorporate explicit switching budgets, further coupling information acquisition, stability, and resource allocation.

\bibliography{main}
\bibliographystyle{tmlr}

 \newpage
\appendix

\section{Supporting analysis of lower bound on identification time}\label{app:1}





\begin{proof}[\textbf{Proof of Lemma \ref{lem:trajectory-kl}}]

Let $\mathcal H_t$ denote the history available
immediately before observing $x_{t+1}$, including
the selected mode $I_t$ and the regressor $z_t$.

Since the initial-state distribution and the
history-dependent decision and stopping rules
are identical under the two instances, the
corresponding likelihood terms cancel.
Moreover, the transition kernels coincide
whenever a mode other than $i$ is activated.
Consequently, the likelihood ratio of the
stopped trajectory satisfies
\begin{equation}
\begin{aligned}
\log\frac{d\Pp_0^\tau}{d\Pp_{i,D_i}^\tau}
=
\sum_{\substack{t<\tau\\I_t=i}}
\log
\frac{
p_0(x_{t+1}\mid\mathcal H_t)
}{
p_{i,D_i}(x_{t+1}\mid\mathcal H_t)
},
\end{aligned}
\end{equation}
where $p_0$ and $p_{i,D_i}$ denote the conditional
transition densities under the true and
alternative instances, respectively.

Whenever $I_t=i$, these conditional distributions
are given by
\begin{align*}
\mathcal N\left(
\Theta_i^\top z_t,\sigma_w^2 I_n
\right)
\quad\text{and}\quad
\mathcal N\left(
(\Theta_i-D_i)^\top z_t,\sigma_w^2 I_n
\right),
\end{align*}
respectively.

Since the two Gaussian distributions have the same
covariance, their conditional KL divergence is
\begin{equation}
\begin{aligned}
&\KL\left(
p_0(\cdot\mid\mathcal H_t)
\middle\|
p_{i,D_i}(\cdot\mid\mathcal H_t)
\right)=
\frac{1}{2\sigma_w^2}
\|D_i^\top z_t\|_2^2.
\end{aligned}
\end{equation}

Taking expectations of the stopped log-likelihood
ratio under the true instance and applying the
tower property yields
\begin{equation}
\begin{aligned}
\KL\left(
\Pp_0^\tau
\middle\|
\Pp_{i,D_i}^\tau
\right)
=
\frac{1}{2\sigma_w^2}
\E_0\left[
\sum_{\substack{t<\tau\\I_t=i}}
\|D_i^\top z_t\|_2^2
\right].
\end{aligned}
\end{equation}

Finally, recalling the definition of $G_i(\tau)$,
we have
\begin{align*}
\sum_{\substack{t<\tau\\I_t=i}}
\|D_i^\top z_t\|_2^2
&=
\tr\left(
D_i^\top
\left(
\sum_{\substack{t<\tau\\I_t=i}}
z_tz_t^\top
\right)
D_i
\right)\\
&=
\tr\left(D_i^\top G_i(\tau)D_i\right).
\end{align*}

The result follows from the linearity of the
trace and expectation.

\end{proof}

\subsection{Proof of Lemma~\ref{lem:change-measure}}

\begin{proof}

Define the event
\[
\mathcal E:=\{\widehat i_\tau=i^\star\}.
\]

By $\delta$-correctness,
\[
\Pp_0(\mathcal E)\geq1-\delta,
\qquad
\Pp_{i,D_i}(\mathcal E)\leq\delta.
\]

Mapping the stopped trajectory to the indicator
$\mathbf{1}_{\mathcal E}$ reduces the two trajectory
distributions to Bernoulli distributions with parameters
$\Pp_0(\mathcal E)$ and $\Pp_{i,D_i}(\mathcal E)$,
respectively.
By the data-processing inequality,
\begin{align*}
\KL\left(
\Pp_0^\tau
\middle\|
\Pp_{i,D_i}^\tau
\right)
&\geq
\kl\left(
\Pp_0(\mathcal E),
\Pp_{i,D_i}(\mathcal E)
\right)\geq
\kl(1-\delta,\delta),
\end{align*}
where the last inequality follows from the
monotonicity of the binary relative entropy for
$\Pp_0(\mathcal E)>\Pp_{i,D_i}(\mathcal E)$.

Invoking Lemma~\ref{lem:trajectory-kl} yields
\[
\tr\left(
D_i^\top\E_0[G_i(\tau)]D_i
\right)
\geq
2\sigma_w^2\kl(1-\delta,\delta),
\]
which completes the proof.

\end{proof}

Unlike classical multi-armed bandit models, the
information acquired from a mode depends not only
on the number of observations but also on the
state-control regressors generated by the
exploration policy.

We now aim to characterize the sensitivity of the optimal
LQ cost with respect to the full unknown parameter. First we give a formula to Gradient with respect to the full parameter.

\subsection{Proof of Lemma~\ref{lem:weighted-exploration-cost}}

\begin{proof}

By Lemma~\ref{lem:trajectory-kl}, the trajectory-level
KL divergence satisfies
\begin{equation}
\begin{aligned}
\KL\left(
\Pp_0^\tau
\middle\|
\Pp_{i,D_i}^\tau
\right)
=
\frac{1}{2\sigma_w^2}
\E_0\left[
\sum_{t<\tau:I_t=i}
\|D_i^\top z_t\|_2^2
\right].
\end{aligned}
\end{equation}

Since $C_i\succ0$, we have
\begin{align*}
\|D_i^\top z_t\|_2^2
&=
\|D_i^\top C_i^{-1/2}C_i^{1/2}z_t\|_2^2\\
&\leq
\|D_i^\top C_i^{-1/2}\|_{\mathrm{op}}^2
\|C_i^{1/2}z_t\|_2^2\\
&=
\|C_i^{-1/2}D_i\|_{\mathrm{op}}^2
z_t^\top C_i z_t.
\end{align*}

Substituting this inequality into the trajectory-level
KL divergence yields
\begin{equation}
\KL\left(
\Pp_0^\tau
\middle\|
\Pp_{i,D_i}^\tau
\right)
\leq
\frac{
\|C_i^{-1/2}D_i\|_{\mathrm{op}}^2
}{
2\sigma_w^2
}
\mathcal C_i(\tau).
\label{eq:comp4-kl-upper}
\end{equation}

On the other hand, since $D_i$ satisfies the
cost-reversal condition~\eqref{eq:reversal-condition},
Lemma~\ref{lem:change-measure} together with
Lemma~\ref{lem:trajectory-kl} implies
\[
\KL\left(
\Pp_0^\tau
\middle\|
\Pp_{i,D_i}^\tau
\right)
\geq
\kl(1-\delta,\delta).
\]

Combining the preceding inequalities and rearranging
establishes~\eqref{eq:comp4-cost-lower}.

\end{proof}

\subsection{Proof of Lemma~\ref{lem:optimal-perturbation-direction}}

\begin{proof}

Introduce the change of variables
\[
X=C_i^{-1/2}D,
\qquad
D=C_i^{1/2}X.
\]

Since $C_i\succ0$, we have
\begin{align*}
\langle H_i^\star,D\rangle_F
&=
\langle H_i^\star,C_i^{1/2}X\rangle_F\\
&=
\langle C_i^{1/2}H_i^\star,X\rangle_F.
\end{align*}

Consequently,
\begin{equation}
\begin{aligned}
&\max_{\|C_i^{-1/2}D\|_{\mathrm{op}}\leq1}
\langle H_i^\star,D\rangle_F\\
&\qquad=
\max_{\|X\|_{\mathrm{op}}\leq1}
\langle C_i^{1/2}H_i^\star,X\rangle_F.
\end{aligned}
\label{eq:comp4-transformed-optimization}
\end{equation}

By the duality between the operator norm and
the nuclear norm,
\[
\max_{\|X\|_{\mathrm{op}}\leq1}
\langle Y,X\rangle_F
=
\|Y\|_*.
\]

Applying this identity with
$Y=C_i^{1/2}H_i^\star$ yields
\begin{equation}
\begin{aligned}
\max_{\|C_i^{-1/2}D\|_{\mathrm{op}}\leq1}
\langle H_i^\star,D\rangle_F
&=
\|C_i^{1/2}H_i^\star\|_*\\
&=\gamma_i,
\end{aligned}
\end{equation}
which establishes
\eqref{eq:comp4-nuclear-duality}.

Furthermore, for any $D\neq0$, the normalized
direction
\[
\frac{D}{\|C_i^{-1/2}D\|_{\mathrm{op}}}
\]
has unit weighted operator norm. Hence, by
positive homogeneity,
\[
\gamma_i
=
\sup_{D\neq0}
\frac{
\langle H_i^\star,D\rangle_F
}{
\|C_i^{-1/2}D\|_{\mathrm{op}}
},
\]
which establishes
\eqref{eq:comp4-sensitivity-ratio}.

We next show that the perturbation direction
defined in \eqref{eq:comp4-perturbation-direction}
attains the maximum in
\eqref{eq:comp4-normalized-optimization}.

Suppose that $\gamma_i>0$, and consider the
compact singular value decomposition
\[
C_i^{1/2}H_i^\star
=
U_i\Lambda_iV_i^\top,
\]
where
\[
r_i=\operatorname{rank}(H_i^\star)\leq d_x,
\]
and
\[
U_i\in\mathbb R^{(d_x+d_u^i)\times r_i},
\qquad
V_i\in\mathbb R^{d_x\times r_i}
\]
satisfy
\[
U_i^\top U_i=V_i^\top V_i=I_{r_i}.
\]

Moreover,
\[
\Lambda_i
=
\operatorname{diag}
(\sigma_{i,1},\ldots,\sigma_{i,r_i}),
\]
where $\sigma_{i,j}>0$ are the nonzero singular
values of $C_i^{1/2}H_i^\star$.

We first verify that $E_i$ has unit weighted
operator norm. By its definition,
\[
C_i^{-1/2}E_i=U_iV_i^\top.
\]

Since $U_i$ and $V_i$ have orthonormal columns,
\begin{align*}
(U_iV_i^\top)^\top(U_iV_i^\top)
&=
V_iU_i^\top U_iV_i^\top\\
&=
V_iV_i^\top.
\end{align*}

The matrix $V_iV_i^\top$ is an orthogonal
projection of rank $r_i>0$, whose nonzero
eigenvalues are all equal to one.
Consequently,
\[
\|C_i^{-1/2}E_i\|_{\mathrm{op}}
=
\|U_iV_i^\top\|_{\mathrm{op}}
=1,
\]
which establishes
\eqref{eq:comp4-direction-normalization}.

Next, to evaluate the first-order cost reduction
associated with this direction, observe that
\begin{align*}
\langle H_i^\star,E_i\rangle_F
&=
\langle H_i^\star,
C_i^{1/2}U_iV_i^\top\rangle_F\\
&=
\langle C_i^{1/2}H_i^\star,
U_iV_i^\top\rangle_F\\
&=
\langle U_i\Lambda_iV_i^\top,
U_iV_i^\top\rangle_F\\
&=
\tr\left(
V_i\Lambda_iU_i^\top U_iV_i^\top
\right)\\
&=
\tr\left(
\Lambda_iV_i^\top V_i
\right)\\
&=
\tr(\Lambda_i)\\
&=
\sum_{j=1}^{r_i}\sigma_{i,j}\\
&=
\|C_i^{1/2}H_i^\star\|_*\\
&=
\gamma_i.
\end{align*}

This establishes
\eqref{eq:comp4-directional-sensitivity}.
Combining
\eqref{eq:comp4-direction-normalization}
and \eqref{eq:comp4-directional-sensitivity},
we conclude that $E_i$ is feasible for the
normalized optimization problem
\eqref{eq:comp4-normalized-optimization}
and attains its optimal value.

Thus, $E_i$ is an optimal first-order
cost-reduction direction under the weighted
operator-norm constraint.

\end{proof}

\begin{lemma}
\label{lem:joint-gradient}

Suppress the mode index for notational simplicity.
Suppose that the stabilizing Riccati solution $P(\Theta)$
depends smoothly on $\Theta$ in an admissible neighborhood.
Then the gradient of the optimal average LQ cost with
respect to the full unknown parameter
$\Theta=[A\;\;B]^\top$ is given by
\begin{equation}
\nabla_\Theta J^\star(\Theta;Q,R)
=
2\mathcal L(\Theta)
\Sigma_x(\Theta)
F(\Theta)^\top P(\Theta),
\label{eq:joint-gradient}
\end{equation}
where $\mathcal L(\Theta)$, $\Sigma_x(\Theta)$,
and $F(\Theta)$ are defined below.

\end{lemma}

\begin{proof}

Define the optimal feedback gain
\begin{equation}
K(\Theta)
=
-(R+B^\top P(\Theta)B)^{-1}
B^\top P(\Theta)A,
\label{eq:optimal-gain}
\end{equation}
with the feedback convention
\[
u_t=K(\Theta)x_t.
\]

Let
\begin{equation}
\mathcal L(\Theta)
=
\begin{pmatrix}
I_{d_x}\\
K(\Theta)
\end{pmatrix}
\in\mathbb R^{(d_x+d_u)\times d_x}.
\label{eq:feedback-embedding}
\end{equation}

The optimal closed-loop matrix is
\begin{equation}
F(\Theta)
=
\Theta^\top\mathcal L(\Theta)
=
A+BK(\Theta).
\label{eq:closed-loop}
\end{equation}

The Riccati equation can be equivalently written as
\begin{equation}
P(\Theta)
=
\mathcal L(\Theta)^\top C\mathcal L(\Theta)
+
F(\Theta)^\top P(\Theta)F(\Theta),
\label{eq:feedback-riccati}
\end{equation}
where
\[
C=
\begin{pmatrix}
Q & 0\\
0 & R
\end{pmatrix}.
\]

Let $\Sigma_x(\Theta)$ denote the stationary state
covariance under the optimal feedback controller,
satisfying
\begin{equation}
\Sigma_x(\Theta)
=
F(\Theta)\Sigma_x(\Theta)F(\Theta)^\top
+
\sigma_\omega^2 I_{d_x}.
\label{eq:stationary-covariance}
\end{equation}

Since $F(\Theta)$ is Schur stable,
\[
\Sigma_x(\Theta)
=
\sigma_\omega^2
\sum_{k=0}^{\infty}
F(\Theta)^k
\big(F(\Theta)^\top\big)^k.
\]

In particular,
\begin{equation}
\Sigma_x(\Theta)
\succeq
\sigma_\omega^2 I_{d_x}.
\label{eq:covariance-lower}
\end{equation}

Differentiating the closed-loop Riccati equation
\eqref{eq:feedback-riccati}, with $Q$ and $R$ held fixed,
we obtain
\begin{align*}
dP(\Theta)
={}&
\big(d\mathcal L(\Theta)\big)^\top
C\mathcal L(\Theta)
+
\mathcal L(\Theta)^\top C
d\mathcal L(\Theta)
\\
&+
\big(dF(\Theta)\big)^\top
P(\Theta)F(\Theta)
+
F(\Theta)^\top dP(\Theta)F(\Theta)
\\
&+
F(\Theta)^\top P(\Theta)dF(\Theta).
\end{align*}

Since
\[
F(\Theta)=\Theta^\top\mathcal L(\Theta),
\]
we have
\[
dF(\Theta)
=
(d\Theta)^\top\mathcal L(\Theta)
+
\Theta^\top d\mathcal L(\Theta).
\]

The first-order optimality condition
\[
RK(\Theta)+B^\top P(\Theta)F(\Theta)=0
\]
implies that all first-order terms involving
$dK(\Theta)$, or equivalently
$d\mathcal L(\Theta)$, cancel.

Consequently,
\begin{align}
dP(\Theta)
={}&
F(\Theta)^\top dP(\Theta)F(\Theta)
\nonumber\\
&+
\mathcal L(\Theta)^\top
d\Theta P(\Theta)F(\Theta)
\nonumber\\
&+
F(\Theta)^\top P(\Theta)
(d\Theta)^\top\mathcal L(\Theta).
\label{eq:riccati-differential}
\end{align}

Given
\[
J^\star(\Theta;Q,R)
=
\sigma_\omega^2\tr\big(P(\Theta)\big),
\]
we have
\[
dJ^\star(\Theta;Q,R)
=
\sigma_\omega^2\tr\big(dP(\Theta)\big).
\]

Using the stationary covariance equation
\eqref{eq:stationary-covariance},
\begin{align*}
dJ^\star(\Theta;Q,R)
&=
\tr\left[
\big(
\Sigma_x(\Theta)
-
F(\Theta)\Sigma_x(\Theta)F(\Theta)^\top
\big)
dP(\Theta)
\right]
\\
&=
\tr\left[
\Sigma_x(\Theta)
\big(
dP(\Theta)
-
F(\Theta)^\top dP(\Theta)F(\Theta)
\big)
\right].
\end{align*}

Substituting \eqref{eq:riccati-differential} yields
\begin{align*}
dJ^\star(\Theta;Q,R)
={}&
\tr\left(
\Sigma_x(\Theta)\mathcal L(\Theta)^\top
d\Theta P(\Theta)F(\Theta)
\right)
\\
&+
\tr\left(
\Sigma_x(\Theta)F(\Theta)^\top P(\Theta)
(d\Theta)^\top\mathcal L(\Theta)
\right)
\\
={}&
2\tr\left(
P(\Theta)F(\Theta)\Sigma_x(\Theta)
\mathcal L(\Theta)^\top d\Theta
\right)
\\
={}&
2\left\langle
\mathcal L(\Theta)\Sigma_x(\Theta)
F(\Theta)^\top P(\Theta),
d\Theta
\right\rangle_F.
\end{align*}

Therefore,
\[
\nabla_\Theta J^\star(\Theta;Q,R)
=
2\mathcal L(\Theta)
\Sigma_x(\Theta)
F(\Theta)^\top P(\Theta).
\]

\end{proof}

\subsection{Proof of Lemma~\ref{lem:directional-riccati-reduction}}

\begin{proof}

For notational convenience, write
$p_i=\|P(\Theta_i^\star)\|_{\op}$.
Using the feedback convention
$u_t=K(\Theta_i^\star)x_t$,
define
\[
\mathcal L(\Theta_i^\star)
=
\begin{bmatrix}
I_{d_x}\\
K(\Theta_i^\star)
\end{bmatrix},
\qquad
F(\Theta_i^\star)
=
A_i^\star+B_i^\star K(\Theta_i^\star),
\]
and
\[
M_i^\star
=
\mathcal L(\Theta_i^\star)^\top
C_i
\mathcal L(\Theta_i^\star)
=
Q_i+
K(\Theta_i^\star)^\top
R_iK(\Theta_i^\star).
\]

The algebraic Riccati equation can be written as
\[
P(\Theta_i^\star)
=
M_i^\star+
F(\Theta_i^\star)^\top
P(\Theta_i^\star)
F(\Theta_i^\star).
\]


Under the perturbed system $\Theta_i^\star-sE_i$
and the fixed reference optimal feedback gain
$K(\Theta_i^\star)$, the closed-loop matrix becomes
\[
F_i(s)
=
F(\Theta_i^\star)
-
sE_i^\top\mathcal L(\Theta_i^\star).
\]

Since
\[
P(\Theta_i^\star)
\succeq M_i^\star
\succeq\alpha_0 I_{d_x},
\]
the Riccati equation implies
\[
\left\|
(P(\Theta_i^\star))^{1/2}
F(\Theta_i^\star)
(P(\Theta_i^\star))^{-1/2}
\right\|_{\op}
\leq
\sqrt{1-\frac{\alpha_0}{p_i}}.
\]

Moreover, using
\[
M_i^\star
=
\mathcal L(\Theta_i^\star)^\top
C_i
\mathcal L(\Theta_i^\star)
\preceq P(\Theta_i^\star),
\]
we obtain
\[
\left\|
C_i^{1/2}\mathcal L(\Theta_i^\star)
(P(\Theta_i^\star))^{-1/2}
\right\|_{\op}
\leq1.
\]

Consequently, by
\eqref{eq:comp4-direction-normalization},
\begin{equation}
\begin{aligned}
&
\left\|
(P(\Theta_i^\star))^{1/2}
E_i^\top\mathcal L(\Theta_i^\star)
(P(\Theta_i^\star))^{-1/2}
\right\|_{\op}
\\
&\quad\leq
\|(P(\Theta_i^\star))^{1/2}\|_{\op}
\|C_i^{-1/2}E_i\|_{\op}
\left\|
C_i^{1/2}\mathcal L(\Theta_i^\star)
(P(\Theta_i^\star))^{-1/2}
\right\|_{\op}
\\
&\quad\leq\sqrt{p_i}.
\end{aligned}
\label{eq:directional-perturbation-bound}
\end{equation}

It follows that
\begin{align*}
&
\left\|
(P(\Theta_i^\star))^{1/2}
F_i(s)
(P(\Theta_i^\star))^{-1/2}
\right\|_{\op}
\\
&\qquad\leq
\sqrt{1-\frac{\alpha_0}{p_i}}
+s\sqrt{p_i}
\\
&\qquad\leq
1-\frac{\alpha_0}{2p_i}
+s\sqrt{p_i},
\end{align*}
where the last inequality follows from
$\sqrt{1-x}\leq1-x/2$ for $x\in[0,1]$.

For every $s$ satisfying
\eqref{eq:directional-stability-radius},
we therefore have
\begin{equation}
\left\|
(P(\Theta_i^\star))^{1/2}
F_i(s)
(P(\Theta_i^\star))^{-1/2}
\right\|_{\op}
\leq
1-\frac{\alpha_0}{4p_i}
<1.
\label{eq:directional-uniform-contraction}
\end{equation}

Thus, the closed-loop matrix $F_i(s)$ is Schur
stable throughout the prescribed perturbation interval.
In particular, the reference optimal feedback gain
$K(\Theta_i^\star)$ stabilizes the perturbed system,
establishing its stabilizability.


Let $P_i^{\mathrm{ref}}(s)$ denote the solution of the
closed-loop Lyapunov equation associated with the
fixed reference feedback gain $K(\Theta_i^\star)$:
\[
P_i^{\mathrm{ref}}(s)
=
M_i^\star+
F_i(s)^\top P_i^{\mathrm{ref}}(s)F_i(s).
\]

The corresponding long-run average expected cost is
\[
\phi_i(s)
:=
\sigma_\omega^2
\tr\left(P_i^{\mathrm{ref}}(s)\right).
\]

Since $K(\Theta_i^\star)$ is a stabilizing feedback gain
for the perturbed system, optimality of the
perturbed LQR controller implies
\begin{equation}
J^\star(\Theta_i^\star-sE_i;Q_i,R_i)
\leq
\phi_i(s).
\label{eq:directional-reference-cost}
\end{equation}

Furthermore, at $s=0$, the reference feedback gain
is optimal for the original system. Hence,
\[
P_i^{\mathrm{ref}}(0)=P(\Theta_i^\star),
\qquad
\phi_i(0)=J^\star(\Theta_i^\star;Q_i,R_i).
\]

It therefore suffices to establish an upper bound
on $\phi_i(s)$.


Recall that the stationary state covariance under
the reference optimal feedback satisfies
\[
\Sigma_x(\Theta_i^\star)
=
F(\Theta_i^\star)
\Sigma_x(\Theta_i^\star)
F(\Theta_i^\star)^\top
+
\sigma_\omega^2 I_{d_x}.
\]

Differentiating the fixed-controller Lyapunov
equation with respect to $s$ at $s=0$ gives
\begin{align*}
\dot P_i^{\mathrm{ref}}(0)
={}&
F(\Theta_i^\star)^\top
\dot P_i^{\mathrm{ref}}(0)
F(\Theta_i^\star)
\\
&-
\mathcal L(\Theta_i^\star)^\top
E_iP(\Theta_i^\star)
F(\Theta_i^\star)
\\
&-
F(\Theta_i^\star)^\top
P(\Theta_i^\star)
E_i^\top\mathcal L(\Theta_i^\star).
\end{align*}

Using the stationary covariance equation and the
cyclic property of the trace, we obtain
\begin{align*}
\phi_i'(0)
&=
\sigma_\omega^2
\tr\left(\dot P_i^{\mathrm{ref}}(0)\right)
\\
&=
\tr\left[
\left(
\Sigma_x(\Theta_i^\star)
-
F(\Theta_i^\star)
\Sigma_x(\Theta_i^\star)
F(\Theta_i^\star)^\top
\right)
\dot P_i^{\mathrm{ref}}(0)
\right]
\\
&=
\tr\left[
\Sigma_x(\Theta_i^\star)
\left(
\dot P_i^{\mathrm{ref}}(0)
-
F(\Theta_i^\star)^\top
\dot P_i^{\mathrm{ref}}(0)
F(\Theta_i^\star)
\right)
\right]
\\
&=
-2\tr\left(
\Sigma_x(\Theta_i^\star)
F(\Theta_i^\star)^\top
P(\Theta_i^\star)
E_i^\top\mathcal L(\Theta_i^\star)
\right).
\end{align*}

Recalling the Riccati gradient identity
established in Lemma~\ref{lem:joint-gradient},
\[
H_i^\star
=
2\mathcal L(\Theta_i^\star)
\Sigma_x(\Theta_i^\star)
F(\Theta_i^\star)^\top
P(\Theta_i^\star),
\]
we obtain
\begin{equation}
\begin{aligned}
\phi_i'(0)
&=
-\langle H_i^\star,E_i\rangle_F\\
&=
-\gamma_i,
\end{aligned}
\label{eq:directional-first-order-reduction}
\end{equation}
where the last equality follows from
Lemma~\ref{lem:optimal-perturbation-direction}.


To control the higher-order effects of the perturbation,
define
\[
T_i(s)
:=
(P(\Theta_i^\star))^{1/2}
F_i(s)
(P(\Theta_i^\star))^{-1/2},
\qquad
q_i
:=
1-\frac{\alpha_0}{4p_i},
\]
and
\[
\widetilde M_i
:=
(P(\Theta_i^\star))^{-1/2}
M_i^\star
(P(\Theta_i^\star))^{-1/2}.
\]

Since $M_i^\star\preceq P(\Theta_i^\star)$, we have
\[
0\preceq\widetilde M_i\preceq I_{d_x}.
\]

Moreover, by
\eqref{eq:directional-uniform-contraction} and
\eqref{eq:directional-perturbation-bound},
\[
\|T_i(s)\|_{\op}\leq q_i<1,
\qquad
\|T_i'(s)\|_{\op}\leq\sqrt{p_i},
\qquad
T_i''(s)=0.
\]

Repeated applications of the product rule yield,
for every $k\geq1$,
\begin{equation}
\left\|
\frac{d}{ds}T_i(s)^k
\right\|_{\op}
\leq
k\sqrt{p_i}q_i^{k-1}.
\label{eq:directional-power-first-derivative}
\end{equation}

Similarly, for every $k\geq2$,
\begin{equation}
\left\|
\frac{d^2}{ds^2}T_i(s)^k
\right\|_{\op}
\leq
k(k-1)p_iq_i^{k-2},
\label{eq:directional-power-second-derivative}
\end{equation}
where the second derivative vanishes for $k=1$.

The Lyapunov series representation of
$P_i^{\mathrm{ref}}(s)$ gives
\[
P_i^{\mathrm{ref}}(s)
=
\sum_{k=0}^{\infty}
(F_i(s)^k)^\top M_i^\star F_i(s)^k.
\]

Expressing this series in terms of $T_i(s)$ and
using the cyclic property of the trace, we obtain
\begin{equation}
\phi_i(s)
=
\sigma_\omega^2
\sum_{k=0}^{\infty}
\tr\left[
P(\Theta_i^\star)
(T_i(s)^k)^\top
\widetilde M_i
T_i(s)^k
\right].
\label{eq:directional-lyapunov-series}
\end{equation}

The preceding geometric bounds imply uniform
convergence of this series and its first two
derivative series over the perturbation interval
\eqref{eq:directional-stability-radius}.
Therefore, the series may be differentiated
term by term.

In particular, applying the product rule and using
\eqref{eq:directional-power-first-derivative},
\eqref{eq:directional-power-second-derivative},
and $\|\widetilde M_i\|_{\op}\leq1$, gives
\begin{align*}
&
\left\|
\frac{d^2}{ds^2}
\left[
(T_i(s)^k)^\top
\widetilde M_iT_i(s)^k
\right]
\right\|_{\op}
\\
&\qquad\leq
2\|T_i(s)^k\|_{\op}
\left\|
\frac{d^2}{ds^2}T_i(s)^k
\right\|_{\op}
+
2\left\|
\frac{d}{ds}T_i(s)^k
\right\|_{\op}^2
\\
&\qquad\leq
2k(k-1)p_iq_i^{2k-2}
+
2k^2p_iq_i^{2k-2}
\\
&\qquad=
2k(2k-1)p_iq_i^{2k-2}.
\end{align*}

Since $P(\Theta_i^\star)\succeq0$, it follows from
\eqref{eq:directional-lyapunov-series} that
\begin{align*}
|\phi_i''(s)|
&\leq
2\sigma_\omega^2p_i
\tr(P(\Theta_i^\star))
\sum_{k=1}^{\infty}
k(2k-1)q_i^{2k-2}
\\
&=
\frac{
2\sigma_\omega^2p_i
\tr(P(\Theta_i^\star))(1+3q_i^2)
}{
(1-q_i^2)^3
},
\end{align*}
where the equality follows from the geometric-series
identity
\[
\sum_{k=1}^{\infty}k(2k-1)x^{k-1}
=
\frac{1+3x}{(1-x)^3},
\qquad |x|<1.
\]

Using
\[
\tr(P(\Theta_i^\star))\leq d_xp_i,
\qquad
1+3q_i^2\leq4,
\]
and
\[
1-q_i^2
\geq
1-q_i
=
\frac{\alpha_0}{4p_i},
\]
we obtain
\begin{align*}
|\phi_i''(s)|
&\leq
\frac{
8d_x\sigma_\omega^2p_i^2
}{
\left(\alpha_0/(4p_i)\right)^3
}
\\
&=
\frac{
512d_x\sigma_\omega^2p_i^5
}{
\alpha_0^3
}.
\end{align*}

Consequently,
\begin{equation}
|\phi_i''(s)|
\leq
\frac{
512d_x\sigma_\omega^2
\|P(\Theta_i^\star)\|_{\op}^5
}{
\alpha_0^3
}
\label{eq:directional-explicit-curvature}
\end{equation}
uniformly over the perturbation interval
\eqref{eq:directional-stability-radius}.


Taylor's theorem with integral remainder gives
\[
\phi_i(s)
=
\phi_i(0)
+
s\phi_i'(0)
+
\int_0^s(s-v)\phi_i''(v)\,dv.
\]

Combining
\eqref{eq:directional-first-order-reduction}
and
\eqref{eq:directional-explicit-curvature}
yields
\begin{align*}
\phi_i(s)
\leq{}&
J^\star(\Theta_i^\star;Q_i,R_i)
-
\gamma_i s
+
\frac{
512d_x\sigma_\omega^2p_i^5
}{
\alpha_0^3
}
\int_0^s(s-v)\,dv
\\
={}&
J^\star(\Theta_i^\star;Q_i,R_i)
-
\gamma_i s
+
\frac{
256d_x\sigma_\omega^2p_i^5
}{
\alpha_0^3
}
s^2.
\end{align*}

Finally, recalling
\eqref{eq:directional-reference-cost}
and substituting
$p_i=\|P(\Theta_i^\star)\|_{\op}$
gives
\begin{equation*}
\begin{aligned}
J^\star(\Theta_i^\star-sE_i;Q_i,R_i)
\leq{}&
J^\star(\Theta_i^\star;Q_i,R_i)
-
\gamma_i s
\\
&+
\frac{
256d_x\sigma_\omega^2
\|P(\Theta_i^\star)\|_{\op}^5
}{
\alpha_0^3
}s^2,
\end{aligned}
\end{equation*}
which establishes \eqref{eq:directional-quadratic-cost}
and completes the proof.

\end{proof}

\subsection{Proof of Lemma~\ref{lem:cost-reversing-alternative}}

\begin{proof}

Fix an arbitrary mode $i\in\mathcal M_{\mathrm{dir}}$
and recall the definition
\[
s_i=\frac{2\Delta_i}{\gamma_i}.
\]

By \eqref{eq:directional-gap-stability},
\[
s_i
=
\frac{2\Delta_i}{\gamma_i}
\leq
\frac{\alpha_0}
{4\|P(\Theta_i^\star)\|_{\op}^{3/2}}.
\]

Thus, the perturbation magnitude $s_i$ belongs
to the stability interval specified in
\eqref{eq:directional-stability-radius}.
Applying Lemma~\ref{lem:directional-riccati-reduction}
gives
\begin{align*}
J^\star(\Theta_i^\star-s_iE_i;Q_i,R_i)
\leq{}&
J^\star(\Theta_i^\star;Q_i,R_i)
-
\gamma_i s_i
+
\frac{
256d_x\sigma_\omega^2
\|P(\Theta_i^\star)\|_{\op}^5
}{
\alpha_0^3
}s_i^2\\
={}&
J^\star(\Theta_i^\star;Q_i,R_i)
-2\Delta_i
+
\frac{
1024d_x\sigma_\omega^2
\|P(\Theta_i^\star)\|_{\op}^5
\Delta_i^2
}{
\alpha_0^3\gamma_i^2
}.
\end{align*}

Moreover, by \eqref{eq:directional-gap-curvature},
\[
\frac{
1024d_x\sigma_\omega^2
\|P(\Theta_i^\star)\|_{\op}^5
\Delta_i^2
}{
\alpha_0^3\gamma_i^2
}
<
\Delta_i.
\]

Consequently,
\begin{align*}
J^\star(\Theta_i^\star-s_iE_i;Q_i,R_i)
&<
J^\star(\Theta_i^\star;Q_i,R_i)-\Delta_i\\
&=
J^\star(
\Theta_{i^\star}^\star;
Q_{i^\star},R_{i^\star}
),
\end{align*}
which establishes the strict cost-reversal condition
\eqref{eq:cost-reversal}.

Since the parameters and costs of all other modes
remain unchanged, mode $i$ is the unique optimal
mode of the alternative BMI instance.
Furthermore, admissibility of the constructed
alternative follows from the definition of
$\mathcal M_{\mathrm{dir}}$.

Finally, using the normalization property
\eqref{eq:comp4-direction-normalization}, we obtain
\begin{align*}
\|C_i^{-1/2}(\Theta_i^\star-\Theta_i')\|_{\op}
&=
s_i\|C_i^{-1/2}E_i\|_{\op}\\
&=
s_i\\
&=
\frac{2\Delta_i}{\gamma_i},
\end{align*}
which establishes \eqref{eq:alternative-distance}.

\end{proof}

\subsection{Proof of Theorem~\ref{thm:exploration-cost}}

\begin{proof}

Fix $i\in\mathcal M_{\mathrm{dir}}$ and consider
the perturbation
\[
D_i=s_iE_i,
\qquad
s_i=\frac{2\Delta_i}{\gamma_i}.
\]

By Lemma~\ref{lem:cost-reversing-alternative},
the resulting alternative instance is admissible,
and mode $i$ is its unique optimal mode.
Moreover,
\[
\|C_i^{-1/2}D_i\|_{\op}=s_i.
\]

Applying Lemma~\ref{lem:weighted-exploration-cost}
gives
\begin{align*}
\mathcal C_i(\tau)
&\geq
\frac{
2\sigma_\omega^2\kl(1-\delta,\delta)
}{
\|C_i^{-1/2}D_i\|_{\op}^2
}\\
&=
\frac{
2\sigma_\omega^2\kl(1-\delta,\delta)
}{
s_i^2
}\\
&=
\frac{
\sigma_\omega^2\gamma_i^2
}{
2\Delta_i^2
}
\kl(1-\delta,\delta),
\end{align*}
which establishes \eqref{eq:exact-cost-lower}.

Recalling the definition of $\gamma_i$,
the mode-specific lower bound can equivalently
be written as
\begin{equation}
\mathcal C_i(\tau)
\geq
\frac{
\sigma_\omega^2
\|C_i^{1/2}H_i^\star\|_*^2
}{
2\Delta_i^2
}
\kl(1-\delta,\delta).
\label{eq:simple-mode-cost-lower}
\end{equation}

Finally, nonnegativity of the stage costs
implies that
\begin{align*}
\E_0\left[
\sum_{t<\tau}c_{I_t}(x_t,u_t)
\right]
&=
\sum_{i\in\mathcal M}\mathcal C_i(\tau)\\
&\geq
\sum_{i\in\mathcal M_{\mathrm{dir}}}
\mathcal C_i(\tau).
\end{align*}

Summing \eqref{eq:exact-cost-lower} over
$\mathcal M_{\mathrm{dir}}$ establishes
\eqref{eq:total-cost-lower}.

\end{proof}

\subsection{Proof of Lemma~\ref{lem:accumulated-exploration-cost}}

\begin{proof}

We first exploit the conditional contraction
inequality to bound the expected accumulated
state energy at the switching instants.
We subsequently use the algebraic Riccati
equation to relate this accumulated state
energy to the cumulative exploration cost.


We start with deriving the expected accumulated state energy. Rearranging the conditional contraction inequality
\eqref{eq:conditional-state-contraction} gives
\begin{equation*}
\begin{aligned}
&(1-\bar\alpha)
\E_0\left[
x_{t_k}^\top x_{t_k}
\mid\mathcal F_{t_k^-}
\right]\leq
\E_0\left[
x_{t_k}^\top x_{t_k}
-
x_{t_{k+1}}^\top x_{t_{k+1}}
\mid\mathcal F_{t_k^-}
\right]+
\bar\beta\sigma_\omega^2.
\end{aligned}
\end{equation*}

Since $\{k<K\}\in\mathcal F_{t_k^-}$,
multiplying both sides by
$\mathbf{1}_{\{k<K\}}$ and taking expectations
yields, by the tower property,
\begin{equation}
\begin{aligned}
&(1-\bar\alpha)
\E_0\left[
\mathbf{1}_{\{k<K\}}
x_{t_k}^\top x_{t_k}
\right]\\
&\quad\leq
\E_0\left[
\mathbf{1}_{\{k<K\}}
\left(
x_{t_k}^\top x_{t_k}
-
x_{t_{k+1}}^\top x_{t_{k+1}}
\right)
\right]\\
&\qquad+
\bar\beta\sigma_\omega^2\Pr_0(k<K).
\end{aligned}
\label{eq:stopped-contraction-cost}
\end{equation}

To accommodate the potentially unbounded stopping
index $K$, fix an arbitrary deterministic integer
$m\geq1$ and sum \eqref{eq:stopped-contraction-cost}
over $k=0,\ldots,m-1$.

Using the identity
\[
\sum_{k=0}^{m-1}\Pr_0(k<K)
=
\E_0[K\wedge m],
\]
we obtain
\begin{equation*}
\begin{aligned}
&(1-\bar\alpha)
\E_0\left[
\sum_{k=0}^{(K\wedge m)-1}
x_{t_k}^\top x_{t_k}
\right]\\
&\quad\leq
\E_0\left[
\sum_{k=0}^{(K\wedge m)-1}
\left(
x_{t_k}^\top x_{t_k}
-
x_{t_{k+1}}^\top x_{t_{k+1}}
\right)
\right]+
\bar\beta\sigma_\omega^2
\E_0[K\wedge m].
\end{aligned}
\end{equation*}

The summation on the right-hand side telescopes,
yielding
\begin{equation*}
\begin{aligned}
&(1-\bar\alpha)
\E_0\left[
\sum_{k=0}^{(K\wedge m)-1}
x_{t_k}^\top x_{t_k}
\right]\\
&\quad\leq
\E_0[x_0^\top x_0]
-
\E_0\left[
x_{t_{K\wedge m}}^\top
x_{t_{K\wedge m}}
\right]+
\bar\beta\sigma_\omega^2
\E_0[K\wedge m].
\end{aligned}
\end{equation*}

Since $x_0=0$ and
\[
x_{t_{K\wedge m}}^\top
x_{t_{K\wedge m}}\geq0,
\]
discarding the nonpositive terminal-state term
gives
\[
\E_0\left[
\sum_{k=0}^{(K\wedge m)-1}
x_{t_k}^\top x_{t_k}
\right]
\leq
\frac{
\bar\beta\sigma_\omega^2
}{
1-\bar\alpha
}
\E_0[K\wedge m].
\]

Letting $m\to\infty$ and applying the monotone
convergence theorem yields
\begin{equation}
\E_0\left[
\sum_{k=0}^{K-1}
x_{t_k}^\top x_{t_k}
\right]
\leq
\frac{
\bar\beta\sigma_\omega^2
}{
1-\bar\alpha
}
\E_0[K].
\label{eq:accumulated-switching-energy}
\end{equation}


Now, we relate the number of actuations
to the identification time. we Since every executed actuation interval contains
at least one time step,
\[
\tau
=
\sum_{k=0}^{K-1}(t_{k+1}-t_k)
\geq K.
\]

Moreover, the mode-specific actuation intervals form
a partition of the identification horizon.
Hence,
\[
N_i(\tau)
=
\sum_{\substack{k<K:\\I_{t_k}=i}}
(t_{k+1}-t_k),
\]
and
\[
\tau=\sum_{i\in\mathcal M}N_i(\tau).
\]

Consequently,
\[
\E_0[K]
\leq
\sum_{i\in\mathcal M}\E_0[N_i(\tau)]
=
\E_0[\tau].
\]

Substituting this inequality into
\eqref{eq:accumulated-switching-energy}
gives
\begin{equation}
\begin{aligned}
\E_0\left[
\sum_{k=0}^{K-1}
x_{t_k}^\top x_{t_k}
\right]
&\leq
\frac{
\bar\beta\sigma_\omega^2
}{
1-\bar\alpha
}
\sum_{i\in\mathcal M}\E_0[N_i(\tau)]\\
&=
\frac{
\bar\beta\sigma_\omega^2
}{
1-\bar\alpha
}
\E_0[\tau].
\end{aligned}
\label{eq:accumulated-energy-time}
\end{equation}

Importantly, the preceding bound requires no
explicit characterization of the minimum dwell
times associated with individual modes or
mode-to-mode transitions.


Next, we aim to derive riccati-dependent stage-cost identity. During an actuation of mode $i$, the reference
feedback policy is
\[
u_t=K(\Theta_i^\star) x_t.
\]

The algebraic Riccati equation implies
\begin{equation*}
\begin{aligned}
P(\Theta_i^\star)
={}&
Q_i+K(\Theta_i^\star)^\top R_iK(\Theta_i^\star)+
(A_i^\star+B_i^\star K(\Theta_i^\star))^\top
P(\Theta_i^\star)
(A_i^\star+B_i^\star K(\Theta_i^\star)).
\end{aligned}
\end{equation*}

Since
\[
c_i(x_t,u_t)
=
x_t^\top
(Q_i+K(\Theta_i^\star)^\top R_iK(\Theta_i^\star))x_t,
\]
we obtain
\begin{equation*}
\begin{aligned}
c_i(x_t,u_t)
={}&
x_t^\top P(\Theta_i^\star) x_t-
x_t^\top
(A_i^\star+B_i^\star K(\Theta_i^\star))^\top
P(\Theta_i^\star)
(A_i^\star+B_i^\star K(\Theta_i^\star))x_t.
\end{aligned}
\end{equation*}

Under the closed-loop dynamics
\[
x_{t+1}
=
(A_i^\star+B_i^\star K(\Theta_i^\star))x_t+\omega_{t+1},
\]
the conditional moments of the process noise
imply that
\begin{equation*}
\begin{aligned}
&\E_0\left[
x_{t+1}^\top P(\Theta_i^\star) x_{t+1}
\mid\mathcal F_t
\right]\\
&\quad=
x_t^\top
(A_i^\star+B_i^\star K(\Theta_i^\star))^\top
P(\Theta_i^\star)
(A_i^\star+B_i^\star K(\Theta_i^\star))x_t+
\sigma_\omega^2\tr(P(\Theta_i^\star)).
\end{aligned}
\end{equation*}

Recalling that
\[
J_i^\star=\sigma_\omega^2\tr(P(\Theta_i^\star)),
\]
we arrive at the stage-cost identity
\begin{equation}
\begin{aligned}
c_i(x_t,u_t)
={}&
x_t^\top P(\Theta_i^\star) x_t-
\E_0\left[
x_{t+1}^\top P(\Theta_i^\star) x_{t+1}
\mid\mathcal F_t
\right]
+
J_i^\star.
\end{aligned}
\label{eq:riccati-stage-cost-identity}
\end{equation}


Now, we aim to obtain expected accumulated cost
associated with each mode. Fix a deterministic integer $m\geq1$ and
define
\[
T_m:=\tau\wedge m.
\]

Since $\tau$ is a stopping time and the active
mode is $\mathcal F_t$-measurable, the indicator
\[
\mathbf{1}_{\{t<T_m,I_t=i\}}
\]
is $\mathcal F_t$-measurable.

Multiplying \eqref{eq:riccati-stage-cost-identity}
by this indicator, summing over
$t=0,\ldots,m-1$, and taking expectations
gives, by the tower property,
\begin{equation*}
\begin{aligned}
&\E_0\left[
\sum_{t<T_m:I_t=i}
c_i(x_t,u_t)
\right]\\
&\quad=
\E_0\left[
\sum_{t<T_m:I_t=i}
\left(
x_t^\top P(\Theta_i^\star) x_t
-
x_{t+1}^\top P(\Theta_i^\star) x_{t+1}
\right)
\right]+
J_i^\star\E_0[N_i(T_m)],
\end{aligned}
\end{equation*}
where
\[
N_i(T_m)
:=
\sum_{t<T_m}\mathbf{1}_{\{I_t=i\}}.
\]

The first summation on the right-hand side
telescopes within each actuation interval
associated with mode $i$. Consequently,
\begin{equation*}
\begin{aligned}
&\sum_{t<T_m:I_t=i}
\left(
x_t^\top P(\Theta_i^\star) x_t
-
x_{t+1}^\top P(\Theta_i^\star) x_{t+1}
\right)\\
&\quad=
\sum_{\substack{k<K:\\
t_k<T_m,\ I_{t_k}=i}}
\left(
x_{t_k}^\top P(\Theta_i^\star) x_{t_k}
-
x_{t_{k+1}\wedge T_m}^\top
P(\Theta_i^\star)
x_{t_{k+1}\wedge T_m}
\right).
\end{aligned}
\end{equation*}

Since $P(\Theta_i^\star)\succeq0$, discarding the
nonpositive terminal-state contributions
gives
\begin{equation*}
\begin{aligned}
&\E_0\left[
\sum_{t<T_m:I_t=i}
c_i(x_t,u_t)
\right]\\
&\quad\leq
\E_0\left[
\sum_{\substack{k<K:\\
t_k<T_m,\ I_{t_k}=i}}
x_{t_k}^\top P(\Theta_i^\star) x_{t_k}
\right]+
J_i^\star\E_0[N_i(T_m)].
\end{aligned}
\end{equation*}

Using
\[
x_{t_k}^\top P(\Theta_i^\star) x_{t_k}
\leq
\|P(\Theta_i^\star)\|_{\op}
x_{t_k}^\top x_{t_k},
\]
we obtain
\begin{equation*}
\begin{aligned}
&\E_0\left[
\sum_{t<T_m:I_t=i}
c_i(x_t,u_t)
\right]\\
&\quad\leq
\|P(\Theta_i^\star)\|_{\op}
\E_0\left[
\sum_{\substack{k<K:\\
t_k<T_m,\ I_{t_k}=i}}
x_{t_k}^\top x_{t_k}
\right]+
J_i^\star\E_0[N_i(T_m)].
\end{aligned}
\end{equation*}

Letting $m\to\infty$ and applying the monotone
convergence theorem gives
\begin{equation}
\begin{aligned}
&\E_0\left[
\sum_{t<\tau:I_t=i}
c_i(x_t,u_t)
\right]\\
&\quad\leq
\|P(\Theta_i^\star)\|_{\op}
\E_0\left[
\sum_{\substack{k<K:\\I_{t_k}=i}}
x_{t_k}^\top x_{t_k}
\right]+
J_i^\star\E_0[N_i(\tau)].
\end{aligned}
\label{eq:individual-accumulated-cost}
\end{equation}


We next derive accumulated exploration cost
across all modes. Dividing both sides of
\eqref{eq:individual-accumulated-cost}
by $\|P(\Theta_i^\star)\|_{\op}$ and summing over
all modes yields
\begin{equation*}
\begin{aligned}
&\sum_{i\in\mathcal M}
\frac{\mathcal C_i(\tau)}
{\|P(\Theta_i^\star)\|_{\op}}\leq
\sum_{i\in\mathcal M}
\E_0\left[
\sum_{\substack{k<K:\\I_{t_k}=i}}
x_{t_k}^\top x_{t_k}
\right]+
\sum_{i\in\mathcal M}
\frac{J_i^\star}{\|P(\Theta_i^\star)\|_{\op}}
\E_0[N_i(\tau)].
\end{aligned}
\end{equation*}

Since the mode-specific actuation intervals
form a partition of all executed intervals,
\[
\sum_{i\in\mathcal M}
\sum_{\substack{k<K:\\I_{t_k}=i}}
x_{t_k}^\top x_{t_k}
=
\sum_{k=0}^{K-1}x_{t_k}^\top x_{t_k}.
\]

Consequently,
\begin{equation*}
\begin{aligned}
&\sum_{i\in\mathcal M}
\frac{\mathcal C_i(\tau)}
{\|P(\Theta_i^\star)\|_{\op}}\\
&\quad\leq
\E_0\left[
\sum_{k=0}^{K-1}
x_{t_k}^\top x_{t_k}
\right]+
\sum_{i\in\mathcal M}
\frac{J_i^\star}{\|P(\Theta_i^\star)\|_{\op}}
\E_0[N_i(\tau)].
\end{aligned}
\end{equation*}

Invoking \eqref{eq:accumulated-energy-time}
gives
\begin{equation*}
\begin{aligned}
&\sum_{i\in\mathcal M}
\frac{\mathcal C_i(\tau)}
{\|P(\Theta_i^\star)\|_{\op}}\\
&\quad\leq
\sum_{i\in\mathcal M}
\left(
\frac{J_i^\star}{\|P(\Theta_i^\star)\|_{\op}}
+
\frac{\bar\beta\sigma_\omega^2}{1-\bar\alpha}
\right)
\E_0[N_i(\tau)].
\end{aligned}
\end{equation*}

Define
\begin{equation}
\overline J_i
:=
J_i^\star
+
\frac{
\bar\beta\sigma_\omega^2
\|P(\Theta_i^\star)\|_{\op}
}{
1-\bar\alpha
}.
\label{eq:explicit-exploration-budget}
\end{equation}

The preceding inequality can then be written as
\begin{equation}
\sum_{i\in\mathcal M}
\frac{\mathcal C_i(\tau)}
{\|P(\Theta_i^\star)\|_{\op}}
\leq
\sum_{i\in\mathcal M}
\frac{\overline J_i}
{\|P(\Theta_i^\star)\|_{\op}}
\E_0[N_i(\tau)].
\label{eq:accumulated-exploration-budget}
\end{equation}

Notice that the quantities $\overline J_i$
are coefficients in a weighted aggregate
exploration-cost bound. In particular,
\eqref{eq:accumulated-exploration-budget}
does not assert an individual exploration-cost
budget for each mode.


We next relate accumulated exploration
cost to the expected identification time. Using
\[
\sum_{i\in\mathcal M}N_i(\tau)=\tau,
\]
we obtain
\begin{equation*}
\begin{aligned}
&\sum_{i\in\mathcal M}
\frac{\overline J_i}
{\|P(\Theta_i^\star)\|_{\op}}
\E_0[N_i(\tau)]\leq
\max_{i\in\mathcal M}
\left\{
\frac{\overline J_i}
{\|P(\Theta_i^\star)\|_{\op}}
\right\}
\E_0[\tau].
\end{aligned}
\end{equation*}

By \eqref{eq:explicit-exploration-budget}
and the identity
$J_i^\star=\sigma_\omega^2\tr(P(\Theta_i^\star))$,
\[
\frac{\overline J_i}
{\|P(\Theta_i^\star)\|_{\op}}
=
\sigma_\omega^2
\left(
\frac{\tr(P(\Theta_i^\star))}
{\|P(\Theta_i^\star)\|_{\op}}
+
\frac{\bar\beta}{1-\bar\alpha}
\right).
\]

Consequently,
\begin{equation}
\begin{aligned}
&\sum_{i\in\mathcal M}
\frac{\mathcal C_i(\tau)}
{\|P(\Theta_i^\star)\|_{\op}}\leq
\sigma_\omega^2
\left(
\max_{i\in\mathcal M}
\frac{\tr(P(\Theta_i^\star))}
{\|P(\Theta_i^\star)\|_{\op}}
+
\frac{\bar\beta}{1-\bar\alpha}
\right)
\E_0[\tau].
\end{aligned}
\label{eq:accumulated-cost-time-bound}
\end{equation}

Recalling the definition of
$\Lambda_{\mathrm{BMI}}$ in
\eqref{eq:system-exploration-coefficient}
establishes \eqref{eq:exploration-budget}.

\end{proof}

\section{Proof of the System-Theoretic Identification-Time
Lower Bound}
\label{app:system-theoretic-time-lower}

\begin{proof}[Proof of
Theorem~\ref{thm:system-theoretic-time-lower}]

For notational convenience, throughout the proof,
let
\[
p_i:=\|P(\Theta_i^\star)\|_{\mathrm{op}},
\qquad
q_i:=\frac{p_i}{\alpha_0^i},
\qquad
q_{\max}:=\max_{j\in\mathcal M}q_j,
\]
and define
\[
D_i:=\frac{P(\Theta_i^\star)-Q_i}{\alpha_0^i},
\qquad
F(\Theta_i^\star):=A_i^\star+B_i^\star K(\Theta_i^\star).
\]

Since $P(\Theta_i^\star)\succeq Q_i\succeq\alpha_0^i I$,
we have $q_i\geq1$ and $D_i\succeq0$.

Without loss of generality, suppose that
$\E_0[\tau]<\infty$, since otherwise the claimed
lower bound holds trivially.


We first characterize the directional sensitivity in terms
of the Riccati solution. Recall that the directional sensitivity is given by
\[
\gamma_i
=
\left\|
C_i^{1/2}H_i^\star
\right\|_*,
\qquad
C_i=
\begin{bmatrix}
Q_i&0\\
0&R_i
\end{bmatrix}.
\]

Let $\Sigma_x(\Theta_i^\star)$ denote the stationary state
covariance under the optimal feedback controller,
and define
\[
M_i^\star
:=
Q_i+K(\Theta_i^\star)^\top R_iK(\Theta_i^\star).
\]

Using the gradient representation
\begin{equation}
H_i^\star
=
2\mathcal L(\Theta_i^\star)
\Sigma_x(\Theta_i^\star)
F(\Theta_i^\star)^\top P(\Theta_i^\star),
\qquad
\mathcal L(\Theta_i^\star)=
\begin{bmatrix}
I_{d_x}\\K(\Theta_i^\star)
\end{bmatrix},
\end{equation}
and the identity
\[
(\mathcal L(\Theta_i^\star))^\top
C_i\mathcal L(\Theta_i^\star)=M_i^\star,
\]
there exists a matrix $U_i$ with orthonormal
columns such that
\[
C_i^{1/2}\mathcal L(\Theta_i^\star)
=
U_i(M_i^\star)^{1/2}.
\]

Consequently, by invariance of the nuclear norm
under left multiplication by a matrix with
orthonormal columns,
\begin{equation}
\gamma_i
=
2\left\|
(M_i^\star)^{1/2}
\Sigma_x(\Theta_i^\star)
F(\Theta_i^\star)^\top P(\Theta_i^\star)
\right\|_*.
\label{eq:lb-sensitivity-identity}
\end{equation}

Moreover,
\[
M_i^\star\succeq\alpha_0^i I,
\]
and
\[
\Sigma_x(\Theta_i^\star)
=
\sigma_\omega^2
\sum_{h=0}^{\infty}
(F(\Theta_i^\star))^h(F(\Theta_i^\star)^\top)^h
\succeq\sigma_\omega^2 I.
\]

Hence, using the nuclear-norm inequality
\[
\|UV\|_*
\geq
\sigma_{\min}(U)\|V\|_*,
\]
for square invertible $U$, we obtain
\begin{equation}
\gamma_i
\geq
2\sigma_\omega^2\sqrt{\alpha_0^i}
\|P(\Theta_i^\star) F(\Theta_i^\star)\|_*.
\label{eq:lb-basic-sensitivity}
\end{equation}


The optimality condition for the LQR feedback
gain gives
\begin{equation}
R_iK(\Theta_i^\star)
+
{B_i^\star}^\top P(\Theta_i^\star) F(\Theta_i^\star)=0.
\label{eq:lb-optimality-condition}
\end{equation}

Furthermore, the closed-loop Riccati identity is
\begin{equation}
P(\Theta_i^\star)-Q_i
=
K(\Theta_i^\star)^\top R_iK(\Theta_i^\star)
+
F(\Theta_i^\star)^\top P(\Theta_i^\star) F(\Theta_i^\star).
\label{eq:lb-closed-loop-riccati}
\end{equation}

Substituting \eqref{eq:lb-optimality-condition}
into \eqref{eq:lb-closed-loop-riccati}
and recalling that
$F(\Theta_i^\star)=A_i^\star+B_i^\star K(\Theta_i^\star)$, we obtain
\begin{align}
P(\Theta_i^\star)-Q_i
&=
-K(\Theta_i^\star)^\top{B_i^\star}^\top P(\Theta_i^\star) F(\Theta_i^\star)
+
F(\Theta_i^\star)^\top P(\Theta_i^\star) F(\Theta_i^\star)
\nonumber\\
&=
{A_i^\star}^\top P(\Theta_i^\star) F(\Theta_i^\star).
\label{eq:lb-riccati-cross-identity}
\end{align}

By duality between the operator and nuclear norms,
\begin{align}
\tr(P(\Theta_i^\star)-Q_i)
&=
\tr({A_i^\star}^\top P(\Theta_i^\star) F(\Theta_i^\star))
\nonumber\\
&\leq
\|A_i^\star\|_{\mathrm{op}}
\|P(\Theta_i^\star) F(\Theta_i^\star)\|_*
\nonumber\\
&\leq
\vartheta_i
\|P(\Theta_i^\star) F(\Theta_i^\star)\|_*.
\end{align}

Combining with \eqref{eq:lb-basic-sensitivity}
and recalling that
$P(\Theta_i^\star)-Q_i=\alpha_0^iD_i$, we obtain
\begin{equation}
\gamma_i^2
\geq
\frac{
4\sigma_\omega^4(\alpha_0^i)^3
}{
\vartheta_i^2
}
[\tr(D_i)]^2.
\end{equation}

Since $\vartheta_i^2\leq1+\vartheta_i^2$,
it follows that
\begin{equation}
\gamma_i^2
\geq
\frac{
4\sigma_\omega^4(\alpha_0^i)^3
}{
1+\vartheta_i^2
}
[\tr(D_i)]^2.
\label{eq:lb-quadratic-sensitivity}
\end{equation}


By \eqref{eq:lb-optimality-condition},
\[
K(\Theta_i^\star)
=
-R_i^{-1}{B_i^\star}^\top P(\Theta_i^\star) F(\Theta_i^\star).
\]

Substitution into
\eqref{eq:lb-closed-loop-riccati} gives
\begin{equation}
\begin{aligned}
P(\Theta_i^\star)-Q_i
={}&
(P(\Theta_i^\star) F(\Theta_i^\star))^\top
\\
&\times
\left(
(P(\Theta_i^\star))^{-1}
+B_i^\star R_i^{-1}{B_i^\star}^\top
\right)
(P(\Theta_i^\star) F(\Theta_i^\star)).
\end{aligned}
\label{eq:lb-riccati-factorization}
\end{equation}

Since
$P(\Theta_i^\star)\succeq\alpha_0^i I$,
$R_i\succeq\alpha_0^i I$, and
$\|B_i^\star\|_{\mathrm{op}}\leq\vartheta_i$,
we have
\[
(P(\Theta_i^\star))^{-1}
+B_i^\star R_i^{-1}{B_i^\star}^\top
\preceq
\frac{1+\vartheta_i^2}{\alpha_0^i}I.
\]

Consequently,
\begin{equation}
P(\Theta_i^\star)-Q_i
\preceq
\frac{1+\vartheta_i^2}{\alpha_0^i}
(P(\Theta_i^\star) F(\Theta_i^\star))^\top
(P(\Theta_i^\star) F(\Theta_i^\star)).
\end{equation}

By operator monotonicity of the matrix square root,
\begin{align}
\tr\sqrt{P(\Theta_i^\star)-Q_i}
&\leq
\sqrt{\frac{1+\vartheta_i^2}{\alpha_0^i}}
\tr\sqrt{
(P(\Theta_i^\star) F(\Theta_i^\star))^\top
(P(\Theta_i^\star) F(\Theta_i^\star))
}
\nonumber\\
&=
\sqrt{\frac{1+\vartheta_i^2}{\alpha_0^i}}
\|P(\Theta_i^\star) F(\Theta_i^\star)\|_*.
\end{align}

Therefore,
\[
\|P(\Theta_i^\star) F(\Theta_i^\star)\|_*
\geq
\sqrt{\frac{\alpha_0^i}{1+\vartheta_i^2}}
\tr\sqrt{P(\Theta_i^\star)-Q_i}.
\]

Combining with \eqref{eq:lb-basic-sensitivity}
and using
$P(\Theta_i^\star)-Q_i=\alpha_0^iD_i$ gives
\begin{equation}
\gamma_i^2
\geq
\frac{
4\sigma_\omega^4(\alpha_0^i)^3
}{
1+\vartheta_i^2
}
[\tr\sqrt{D_i}]^2.
\label{eq:lb-linear-sensitivity}
\end{equation}

Combining \eqref{eq:lb-quadratic-sensitivity}
and \eqref{eq:lb-linear-sensitivity}, and
explicitly extracting the dimension dependence,
we obtain
\begin{equation}
\begin{aligned}
\gamma_i^2
\geq{}&
\frac{
4d_x^2\sigma_\omega^4(\alpha_0^i)^3
}{
1+\vartheta_i^2
}
\max\left\{
\left[\frac{\tr(D_i)}{d_x}\right]^2,
\left[\frac{\tr\sqrt{D_i}}{d_x}\right]^2
\right\}.
\end{aligned}
\label{eq:lb-combined-sensitivity}
\end{equation}

This characterization explicitly reveals the
quadratic dimension dependence of the squared
directional sensitivity, modulated by the spectral
averages of the normalized Riccati increment.


We next bound the accumulated switching-state energy under adaptive actuation durations. Let $\{t_k\}_{k\geq0}$ denote the actuation
boundaries, with $t_0=0$, and let $K$ denote
the number of executed actuation intervals
before termination.

Truncating the final actuation interval at $\tau$
if necessary, we have
\[
d_k=t_{k+1}-t_k,
\qquad
\sum_{k=0}^{K-1}d_k=\tau.
\]

During an actuation interval associated with mode $i$,
the reference state evolves according to
\[
x_{t+1}=F(\Theta_i^\star) x_t+\omega_{t+1}.
\]

For the $k$th actuation interval associated with
mode $i$, write
\begin{equation}
x_{t_k+h}
=
(F(\Theta_i^\star))^h x_{t_k}+Y_{k,h},
\label{eq:lb-state-decomposition}
\end{equation}
where
\[
Y_{k,0}=0,
\qquad
Y_{k,h+1}
=
F(\Theta_i^\star) Y_{k,h}+\omega_{t_k+h+1}.
\]

Recall that the optimal Riccati solution satisfies
the Lyapunov identity
\begin{equation}
P(\Theta_i^\star)
=
M_i^\star+
F(\Theta_i^\star)^\top P(\Theta_i^\star) F(\Theta_i^\star).
\label{eq:lb-optimal-lyapunov}
\end{equation}

Let $\mathcal F_t$ denote the available history
before the realization of $\omega_{t+1}$.
Under the conditional noise moment identities
\[
\E_0[\omega_{t+1}\mid\mathcal F_t]=0,
\qquad
\E_0[\omega_{t+1}\omega_{t+1}^\top\mid\mathcal F_t]
=
\sigma_\omega^2 I,
\]
we obtain, prior to the end of the interval,
\begin{align}
&\E_0\left[
Y_{k,h+1}^\top P(\Theta_i^\star) Y_{k,h+1}
-
Y_{k,h}^\top P(\Theta_i^\star) Y_{k,h}
\mid\mathcal F_{t_k+h}
\right]
\nonumber\\
&\qquad=
-Y_{k,h}^\top M_i^\star Y_{k,h}
+\sigma_\omega^2\tr(P(\Theta_i^\star))
\nonumber\\
&\qquad\leq
\sigma_\omega^2\tr(P(\Theta_i^\star)).
\label{eq:lb-noise-drift}
\end{align}

Applying the stopped drift inequality to the
bounded stopping time $d_k\wedge N$ yields
\begin{align}
&\E_0\left[
Y_{k,d_k\wedge N}^\top
P(\Theta_i^\star) Y_{k,d_k\wedge N}
\mid\mathcal F_{t_k}
\right]
\nonumber\\
&\qquad\leq
\sigma_\omega^2\tr(P(\Theta_i^\star))
\E_0[d_k\wedge N\mid\mathcal F_{t_k}],
\end{align}
on the event that interval $k$ is executed and
associated with mode $i$.

Letting $N\to\infty$ and applying conditional
Fatou's lemma and monotone convergence gives
\begin{align}
&\E_0\left[
Y_{k,d_k}^\top P(\Theta_i^\star) Y_{k,d_k}
\mid\mathcal F_{t_k}
\right]
\nonumber\\
&\qquad\leq
\sigma_\omega^2\tr(P(\Theta_i^\star))
\E_0[d_k\mid\mathcal F_{t_k}].
\end{align}

Since $P(\Theta_i^\star)\succeq\alpha_0^i I$,
it follows that
\begin{align}
\E_0\left[
\|Y_{k,d_k}\|_2^2
\mid\mathcal F_{t_k}
\right]
&\leq
\frac{
\sigma_\omega^2\tr(P(\Theta_i^\star))
}{
\alpha_0^i
}
\E_0[d_k\mid\mathcal F_{t_k}]
\nonumber\\
&\leq
\sigma_\omega^2d_xq_i
\E_0[d_k\mid\mathcal F_{t_k}].
\label{eq:lb-stopped-noise-energy}
\end{align}

Importantly, this inequality remains valid for
adaptively determined actuation durations and
does not require independence between the
actuation duration and the within-interval noise.

By the prescribed homogeneous contraction condition,
every completed actuation interval followed by a
subsequent actuation satisfies
\[
\|x_{t_{k+1}}\|_2
\leq
\sqrt{\bar\alpha}\|x_{t_k}\|_2
+
\|Y_{k,d_k}\|_2.
\]

Since $x_0=0$, iterating this inequality gives
\[
\|x_{t_k}\|_2
\leq
\sum_{\ell=0}^{k-1}
(\sqrt{\bar\alpha})^{k-1-\ell}
\|Y_{\ell,d_\ell}\|_2.
\]

Applying Young's inequality for discrete convolutions
yields the pathwise bound
\begin{equation}
\sum_{k=0}^{K-1}\|x_{t_k}\|_2^2
\leq
\frac{1}{(1-\sqrt{\bar\alpha})^2}
\sum_{k=0}^{K-1}\|Y_{k,d_k}\|_2^2.
\label{eq:lb-pathwise-state-energy}
\end{equation}

Taking expectations and using
\eqref{eq:lb-stopped-noise-energy}, together with
the measurability of the continuation and
mode-selection events, we obtain
\begin{align}
\E_0\left[
\sum_{k=0}^{K-1}\|Y_{k,d_k}\|_2^2
\right]
&\leq
\sigma_\omega^2d_xq_{\max}
\E_0\left[
\sum_{k=0}^{K-1}d_k
\right]
\nonumber\\
&=
\sigma_\omega^2d_xq_{\max}\E_0[\tau].
\end{align}

The interchange of expectation and summation is
justified by Tonelli's theorem, since all summands
are nonnegative.

Combining with \eqref{eq:lb-pathwise-state-energy}
gives
\begin{equation}
\E_0\left[
\sum_{k=0}^{K-1}\|x_{t_k}\|_2^2
\right]
\leq
\frac{
\sigma_\omega^2d_xq_{\max}
}{
(1-\sqrt{\bar\alpha})^2
}
\E_0[\tau].
\label{eq:lb-accumulated-state-energy}
\end{equation}


Let
\[
\mathcal C_i(\tau)
:=
\E_0\left[
\sum_{t<\tau:I_t=i}
c_i(x_t,u_t)
\right]
\]
denote the expected accumulated exploration cost
associated with mode $i$.

Under the reference feedback policy
$u_t=K(\Theta_i^\star) x_t$,
the Lyapunov identity \eqref{eq:lb-optimal-lyapunov}
implies
\begin{align}
c_i(x_t,u_t)
={}&
x_t^\top P(\Theta_i^\star) x_t
\nonumber\\
&-
\E_0\left[
x_{t+1}^\top P(\Theta_i^\star) x_{t+1}
\mid\mathcal F_t
\right]
+
\sigma_\omega^2\tr(P(\Theta_i^\star)).
\label{eq:lb-stage-cost-identity}
\end{align}

Summing over the bounded stopping interval
$d_k\wedge N$, and discarding the nonnegative
terminal quadratic term, yields
\begin{align}
&\E_0\left[
\sum_{h=0}^{(d_k\wedge N)-1}
c_i(x_{t_k+h},u_{t_k+h})
\mid\mathcal F_{t_k}
\right]
\nonumber\\
&\qquad\leq
x_{t_k}^\top P(\Theta_i^\star) x_{t_k}
+
\sigma_\omega^2\tr(P(\Theta_i^\star))
\E_0[d_k\wedge N\mid\mathcal F_{t_k}].
\end{align}

Since the stage costs are nonnegative, conditional
monotone convergence gives, as $N\to\infty$,
\begin{align}
&\E_0\left[
\sum_{t=t_k}^{t_{k+1}-1}
c_i(x_t,u_t)
\mid\mathcal F_{t_k}
\right]
\nonumber\\
&\qquad\leq
p_i\|x_{t_k}\|_2^2
+
\sigma_\omega^2\tr(P(\Theta_i^\star))
\E_0[d_k\mid\mathcal F_{t_k}].
\label{eq:lb-interval-cost}
\end{align}

Dividing each interval's contribution by the
operator norm of the corresponding Riccati solution
and summing over all executed intervals, with the
associated mode-selection and continuation indicators,
yields
\begin{align}
\sum_{i\in\mathcal M}
\frac{\mathcal C_i(\tau)}{p_i}
\leq{}&
\sigma_\omega^2
\max_{j\in\mathcal M}
\frac{\tr(P(\Theta_j^\star))}{p_j}
\E_0[\tau]
\nonumber\\
&+
\E_0\left[
\sum_{k=0}^{K-1}\|x_{t_k}\|_2^2
\right].
\end{align}

Using $\tr(P(\Theta_j^\star))/p_j\leq d_x$
and substituting
\eqref{eq:lb-accumulated-state-energy}, we obtain
\begin{equation}
\begin{aligned}
\sum_{i\in\mathcal M}
\frac{\mathcal C_i(\tau)}{p_i}
\leq
\sigma_\omega^2d_x
\left(
1+
\frac{q_{\max}}{(1-\sqrt{\bar\alpha})^2}
\right)
\E_0[\tau].
\end{aligned}
\label{eq:lb-exact-exploration-budget}
\end{equation}

Since $q_{\max}\geq1$ and
$(1-\sqrt{\bar\alpha})^2\leq1$, we conclude that
\begin{equation}
\sum_{i\in\mathcal M}
\frac{\mathcal C_i(\tau)}{p_i}
\leq
\frac{
2\sigma_\omega^2d_xq_{\max}
}{
(1-\sqrt{\bar\alpha})^2
}
\E_0[\tau].
\label{eq:lb-exploration-budget}
\end{equation}

Thus, holding the normalized Riccati norms and
the contraction margin fixed, the weighted
exploration-cost budget scales at most linearly
with the state dimension.


We now derive a system-theoretic identification-time
lower bound. By Theorem~\ref{thm:exploration-cost}, every
$i\in\mathcal M_{\mathrm{dir}}$ satisfies
\begin{equation}
\mathcal C_i(\tau)
\geq
\frac{
\sigma_\omega^2\gamma_i^2
}{
2\Delta_i^2
}
\kl(1-\delta,\delta).
\end{equation}

Dividing by $p_i$, summing over the eligible modes,
and using nonnegativity of the accumulated costs
of the remaining modes yields
\begin{equation}
\begin{aligned}
\sum_{i\in\mathcal M}
\frac{\mathcal C_i(\tau)}{p_i}
\geq
\frac{
\sigma_\omega^2\kl(1-\delta,\delta)
}{2}
\sum_{i\in\mathcal M_{\mathrm{dir}}}
\frac{\gamma_i^2}{p_i\Delta_i^2}.
\end{aligned}
\label{eq:lb-weighted-cost-information}
\end{equation}

Combining \eqref{eq:lb-exploration-budget} and
\eqref{eq:lb-weighted-cost-information} gives
\begin{equation}
\E_0[\tau]
\geq
\frac{
(1-\sqrt{\bar\alpha})^2
\kl(1-\delta,\delta)
}{
4d_xq_{\max}
}
\sum_{i\in\mathcal M_{\mathrm{dir}}}
\frac{\gamma_i^2}{p_i\Delta_i^2}.
\label{eq:lb-directional-time-intermediate}
\end{equation}

Substituting the dimension-dependent sensitivity
bound \eqref{eq:lb-combined-sensitivity} yields
\begin{equation}
\begin{aligned}
\E_0[\tau]
\geq{}&
\frac{
(1-\sqrt{\bar\alpha})^2
\kl(1-\delta,\delta)
}{
4d_xq_{\max}
}
\sum_{i\in\mathcal M_{\mathrm{dir}}}
\frac{
4d_x^2\sigma_\omega^4(\alpha_0^i)^3
}{
(1+\vartheta_i^2)p_i\Delta_i^2
}
\max\left\{
\left[\frac{\tr(D_i)}{d_x}\right]^2,
\left[\frac{\tr\sqrt{D_i}}{d_x}\right]^2
\right\}.
\end{aligned}
\end{equation}

Using $p_i=\alpha_0^i q_i$ and simplifying,
we obtain
\begin{equation}
\begin{aligned}
\E_0[\tau]
\geq{}&
\frac{
d_x\sigma_\omega^4
(1-\sqrt{\bar\alpha})^2
\kl(1-\delta,\delta)
}{
q_{\max}
}
\sum_{i\in\mathcal M_{\mathrm{dir}}}
\frac{(\alpha_0^i)^2}
{(1+\vartheta_i^2)q_i\Delta_i^2}
\max\left\{
\left[\frac{\tr(D_i)}{d_x}\right]^2,
\left[\frac{\tr\sqrt{D_i}}{d_x}\right]^2
\right\}.
\end{aligned}
\label{eq:lb-dimension-explicit-time}
\end{equation}

Since
\[
(1-\sqrt{\bar\alpha})^2
=
\frac{(1-\bar\alpha)^2}
{(1+\sqrt{\bar\alpha})^2}
\geq
\frac{(1-\bar\alpha)^2}{4},
\]
restoring the definitions of $q_i$, $q_{\max}$,
and $D_i$ establishes
\eqref{eq:operator-norm-time-lower}.


Since $D_i\succeq0$, its eigenvalues satisfy
\begin{align}
\frac{\tr(D_i)}{d_x}
&\geq
\frac{\|D_i\|_{\mathrm{op}}}{d_x}
+
\frac{d_x-1}{d_x}\lambda_{\min}(D_i),
\label{eq:lb-normalized-trace-spectral}
\\
\frac{\tr\sqrt{D_i}}{d_x}
&\geq
\frac{\sqrt{\|D_i\|_{\mathrm{op}}}}{d_x}
+
\frac{d_x-1}{d_x}
\sqrt{\lambda_{\min}(D_i)}.
\label{eq:lb-normalized-square-root-spectral}
\end{align}

Substituting these inequalities into
\eqref{eq:lb-dimension-explicit-time}, using
\[
(1-\sqrt{\bar\alpha})^2
\geq
\frac{(1-\bar\alpha)^2}{4},
\]
and restoring the original definitions establishes
\eqref{eq:spectral-operator-norm-time-lower}.

This completes the proof.

\end{proof}

\newpage
\section{Supplementary Material for BMI Algorithm Analysis}
\label{app:2}

\subsection{Preliminaries and Supplementary Results}

In this section, we provide preliminary results and
supplementary materials to support the theoretical
analysis presented in this paper.

\subsection*{Primal-Dual SDP Formulation of LQR}
\label{sec:primaldualSDP}

For a system $\Theta^\star$ with quadratic cost matrices
$Q$ and $R$, the infinite-horizon LQR problem can be
reformulated as the following semidefinite program
(SDP) (see \cite{cohen2018online}):

\begin{equation}
\begin{aligned}
\min_{\Sigma}\quad&
\begin{pmatrix}
Q & 0\\
0 & R
\end{pmatrix}
\bullet\Sigma\\
\text{s.t.}\quad&
\Sigma_{xx}
=
{\Theta^\star}^\top\Sigma\Theta^\star+W,\\
&\Sigma\succeq0.
\end{aligned}
\label{eq:SDPKhali}
\end{equation}
Here, $\Sigma$ denotes the steady-state covariance
matrix of the state-action pair $(x,u)$, partitioned as
\[
\Sigma=
\begin{pmatrix}
\Sigma_{xx} & \Sigma_{xu}\\
\Sigma_{ux} & \Sigma_{uu}
\end{pmatrix},
\]
where
$\Sigma_{xx}\in\mathbb R^{d_x\times d_x}$,
$\Sigma_{uu}\in\mathbb R^{d_u\times d_u}$, and
$\Sigma_{ux}=\Sigma_{xu}^\top
\in\mathbb R^{d_u\times d_x}$.

Let $\Sigma(\Theta^\star)$ denote an optimal solution
of the SDP. The corresponding optimal feedback gain
is given by
\[
K(\Theta^\star)
=
\Sigma_{ux}(\Theta^\star)
\Sigma_{xx}^{-1}(\Theta^\star).
\]

Since $W\succ0$, it follows that
$\Sigma_{xx}(\Theta^\star)\succ0$, and hence
$\Sigma_{xx}^{-1}(\Theta^\star)$ exists.

Moreover, by applying the stabilizing feedback policy
$u_t=K(\Theta^\star)x_t$, the closed-loop state
covariance converges to the stationary covariance
$X=\mathbb E[xx^\top]$. In this case, the matrix
\[
\mathcal E(K(\Theta^\star))
=
\begin{pmatrix}
X & XK(\Theta^\star)^\top\\
K(\Theta^\star)X &
K(\Theta^\star)XK(\Theta^\star)^\top
\end{pmatrix}
\]
constitutes a feasible solution to the SDP.

The corresponding dual program, with the
positive semidefinite restriction on $P$,
can be written as follows:
\begin{equation}
\begin{aligned}
\max_P\quad&
P\bullet W\\
\text{s.t.}\quad&
\begin{pmatrix}
Q-P & 0\\
0 & R
\end{pmatrix}
+
\Theta^\star P{\Theta^\star}^\top
\succeq0,\\
&P\succeq0.
\end{aligned}
\label{SDPDualkhali}
\end{equation}

Let $P(\Theta^\star)$ denote an optimal solution
of the dual program. The corresponding optimal
infinite-horizon average expected cost is given by
\[
J^\star(\Theta^\star;Q,R)
=
P(\Theta^\star)\bullet W.
\]

Under standard stabilizability and detectability
assumptions, strong duality holds between the
primal and dual SDPs, and the positive semidefinite
restriction on $P$ preserves the optimal dual value.
Consequently, the optimal values of the two
programs coincide:
\[
\begin{pmatrix}
Q & 0\\
0 & R
\end{pmatrix}
\bullet\Sigma(\Theta^\star)
=
P(\Theta^\star)\bullet W.
\]

\subsection{Supplementary Material for Stability Analysis}
\label{app:stability-analysis}

\subsubsection{Lower Bound on the Minimum Eigenvalue of the
Covariance Matrix}

\begin{lemma}
\label{lem:lowboundV}

Suppressing the mode index for notational simplicity,
let the system~\eqref{eq:dyn_atttt} be controlled
by an input
\[
u_t=K_tx_t+\eta_t,
\]
where $K_t$ is a $(\kappa,\gamma)$-strongly
stabilizing policy.

Suppose that $K_t$ and $P_t$ are
$\mathcal F_{t-1}$-measurable and that the
input perturbation satisfies
\begin{equation}
\eta_t\mid\mathcal F_{t-1}
\sim
\mathcal N\left(
0,\,
\sigma_\omega^2
\left(
K_tK_t^\top
+
\frac{\|P_t\|_{\mathrm{op}}}{\alpha_0}I_{d_u}
\right)
\right).
\label{eq:constant-input-perturbation}
\end{equation}

Assume that $\eta_t$ is conditionally independent
of the process noise generating $x_t$ and that
\[
\frac{\|P_t\|_{\mathrm{op}}}{\alpha_0}
\geq\frac{1}{2}.
\]

Then, for every $t\geq1$,
\begin{equation}
\mathbb E\left[
z_tz_t^\top\mid\mathcal F_{t-1}
\right]
\succeq
\frac{\sigma_\omega^2}{2}I_{d_x+d_u}.
\label{eq:conditional-regressor-covariance}
\end{equation}

Consequently,
\begin{equation}
\mathbb E[z_tz_t^\top]
\succeq
\frac{\sigma_\omega^2}{2}I_{d_x+d_u}.
\label{eq:unconditional-regressor-covariance}
\end{equation}

\end{lemma}

\begin{proof}

By the system dynamics and the assumption on
the process noise,
\begin{equation}
\mathbb E\left[
x_tx_t^\top\mid\mathcal F_{t-1}
\right]
\succeq
\sigma_\omega^2 I_{d_x}.
\end{equation}

Recall that
\[
z_t=
\begin{bmatrix}
x_t\\
u_t
\end{bmatrix}
=
\begin{bmatrix}
I_{d_x}\\
K_t
\end{bmatrix}x_t
+
\begin{bmatrix}
0\\
\eta_t
\end{bmatrix}.
\]

By conditional independence and the zero-mean
property of $\eta_t$, we obtain
\begin{equation}
\begin{aligned}
&\mathbb E\left[
z_tz_t^\top\mid\mathcal F_{t-1}
\right]\\
&=
\begin{bmatrix}
I_{d_x}\\
K_t
\end{bmatrix}
\mathbb E\left[
x_tx_t^\top\mid\mathcal F_{t-1}
\right]
\begin{bmatrix}
I_{d_x}\\
K_t
\end{bmatrix}^{\top}+
\sigma_\omega^2
\begin{bmatrix}
0&0\\
0&
K_tK_t^\top+
\dfrac{\|P_t\|_{\mathrm{op}}}{\alpha_0}I_{d_u}
\end{bmatrix}.
\end{aligned}
\end{equation}

Consequently,
\begin{equation}
\begin{aligned}
&\mathbb E\left[
z_tz_t^\top\mid\mathcal F_{t-1}
\right]\succeq
\sigma_\omega^2
\begin{bmatrix}
I_{d_x}&K_t^\top\\
K_t&
2K_tK_t^\top+
\dfrac{\|P_t\|_{\mathrm{op}}}{\alpha_0}I_{d_u}
\end{bmatrix}.
\end{aligned}
\label{eq:regressor-block-covariance}
\end{equation}

Using
\[
\frac{\|P_t\|_{\mathrm{op}}}{\alpha_0}
\geq\frac{1}{2},
\]
we further obtain
\begin{equation}
\begin{aligned}
&\mathbb E\left[
z_tz_t^\top\mid\mathcal F_{t-1}
\right]\succeq
\frac{\sigma_\omega^2}{2}I_{d_x+d_u}
+
\sigma_\omega^2
\begin{bmatrix}
\dfrac{1}{2}I_{d_x}&K_t^\top\\
K_t&2K_tK_t^\top
\end{bmatrix}.
\end{aligned}
\end{equation}

Observe that
\begin{equation}
\begin{aligned}
&\begin{bmatrix}
\dfrac{1}{2}I_{d_x}&K_t^\top\\
K_t&2K_tK_t^\top
\end{bmatrix}=
\frac{1}{2}
\begin{bmatrix}
I_{d_x}\\
2K_t
\end{bmatrix}
\begin{bmatrix}
I_{d_x}\\
2K_t
\end{bmatrix}^{\top}
\succeq0.
\end{aligned}
\end{equation}

Therefore,
\[
\mathbb E\left[
z_tz_t^\top\mid\mathcal F_{t-1}
\right]
\succeq
\frac{\sigma_\omega^2}{2}I_{d_x+d_u},
\]
which establishes
\eqref{eq:conditional-regressor-covariance}.

Finally, applying the tower property gives
\[
\mathbb E[z_tz_t^\top]
\succeq
\frac{\sigma_\omega^2}{2}I_{d_x+d_u}.
\]

\end{proof}

\begin{lemma}
\label{lem:borrowedBycohen}

Suppose that the conditions of
Lemma~\ref{lem:lowboundV} hold and that the
process noise is Gaussian with covariance
$\sigma_\omega^2I_n$.

Let $a\in\mathbb R^{d_x+m}$ be a deterministic
unit vector and define
\[
S_t:=a^\top z_t.
\]

Consider the indicator variable
\[
I_t:=
\mathbf{1}_{\left\{
S_t^2>\dfrac{\sigma_\omega^2}{4}
\right\}}.
\]

Then
\begin{equation}
\mathbb E[I_t\mid\mathcal F_{t-1}]
\geq\frac{1}{5}.
\label{eq:constant-small-ball}
\end{equation}

\end{lemma}

\begin{proof}

By the Gaussianity of the process noise and
input perturbation, conditional on
$\mathcal F_{t-1}$, the scalar $S_t$ is Gaussian.

Moreover, by the same covariance calculation
as in Lemma~\ref{lem:lowboundV},
\[
\operatorname{Var}
(S_t\mid\mathcal F_{t-1})
\geq
\frac{\sigma_\omega^2}{2}.
\]

Let $G\sim\mathcal N(0,1)$.
Since a centered Gaussian distribution
maximizes the probability of belonging to
a symmetric interval among Gaussian
distributions with the same variance,
\begin{equation}
\begin{aligned}
&\mathbb P\left(
S_t^2>\frac{\sigma_\omega^2}{4}
\;\middle|\;
\mathcal F_{t-1}
\right)\geq
\mathbb P\left(
G^2>\frac{1}{2}
\right) >
\frac{1}{5}.
\end{aligned}
\end{equation}

This completes the proof.

\end{proof}

\begin{lemma}
\label{lem:vsdge}

Let $a\in\mathbb R^{d_x+d_u}$ be a deterministic
unit vector.

Under the conditions of
Lemma~\ref{lem:borrowedBycohen}, with probability
at least $1-\delta$,
\begin{equation}
a^\top
\left(
\sum_{k=1}^{t}z_kz_k^\top
\right)a
\geq
\frac{\sigma_\omega^2}{40}t
\label{eq:kmk092}
\end{equation}
for any fixed
\[
t\geq200\log\frac{1}{\delta}.
\]

\end{lemma}

\begin{proof}

Define
\[
S_k=a^\top z_k,
\qquad
I_k=
\mathbf{1}_{\left\{
S_k^2>\dfrac{\sigma_\omega^2}{4}
\right\}},
\]
and the martingale difference sequence
\[
\mathcal M_k
=
I_k-
\mathbb E[I_k\mid\mathcal F_{k-1}].
\]

Since $|\mathcal M_k|\leq1$,
Azuma's inequality yields
\begin{equation}
\mathbb P\left(
\sum_{k=1}^{t}\mathcal M_k
\leq-\frac{t}{10}
\right)
\leq
\exp\left(-\frac{t}{200}\right).
\end{equation}

Consequently, for
\[
t\geq200\log\frac{1}{\delta},
\]
with probability at least $1-\delta$,
\begin{equation}
\sum_{k=1}^{t}\mathcal M_k
\geq-\frac{t}{10}.
\end{equation}

By Lemma~\ref{lem:borrowedBycohen},
\[
\mathbb E[I_k\mid\mathcal F_{k-1}]
\geq\frac{1}{5}.
\]

Therefore,
\begin{equation}
\begin{aligned}
\sum_{k=1}^{t}I_k
&=
\sum_{k=1}^{t}\mathcal M_k
+
\sum_{k=1}^{t}
\mathbb E[I_k\mid\mathcal F_{k-1}]\\
&\geq
-\frac{t}{10}+\frac{t}{5}\\
&=\frac{t}{10}.
\end{aligned}
\end{equation}

Furthermore, by the definition of $I_k$,
\[
S_k^2
\geq
\frac{\sigma_\omega^2}{4}I_k.
\]

Hence,
\begin{equation}
\begin{aligned}
a^\top
\left(
\sum_{k=1}^{t}z_kz_k^\top
\right)a
&=
\sum_{k=1}^{t}S_k^2\geq
\frac{\sigma_\omega^2}{4}
\sum_{k=1}^{t}I_k\geq
\frac{\sigma_\omega^2}{40}t.
\end{aligned}
\end{equation}

This establishes \eqref{eq:kmk092}.

\end{proof}

\begin{lemma}[Minimum eigenvalue of the accumulated
regressor covariance]
\label{eq:lowerbndcov}

Let
\[
\bar V_t
:=
\sum_{k=1}^{t}z_kz_k^\top,
\]
and suppose that the conditions of
Lemma~\ref{lem:vsdge} hold.

Let $L_t>0$ be a deterministic upper bound
such that
\begin{equation}
\mathbb P\left(
\|\bar V_t\|_{\mathrm{op}}\leq L_t
\right)
\geq1-\frac{\delta}{2}.
\label{eq:gram-matrix-upper}
\end{equation}

Define
\[
\epsilon_t
:=
\min\left\{
\frac{1}{4},
\frac{\sigma_\omega^2t}{160L_t}
\right\}.
\]

Then, for any fixed $t$ satisfying
\begin{equation}
t\geq
200\left(
(d_x+d_u)\log\left(1+\frac{2}{\epsilon_t}\right)
+
\log\frac{2}{\delta}
\right),
\label{eq:minimum-covariance-time}
\end{equation}
with probability at least $1-\delta$,
\begin{equation}
\lambda_{\min}\left(
\sum_{k=1}^{t}z_kz_k^\top
\right)
\geq
\frac{\sigma_\omega^2}{80}t.
\label{eq:resLem10}
\end{equation}

\end{lemma}

\begin{proof}

Let $\mathcal N(\epsilon_t)$ be a deterministic
$\epsilon_t$-net of the unit sphere
$\mathbb S^{d_x+d_u-1}$ satisfying
\[
|\mathcal N(\epsilon_t)|
\leq
\left(1+\frac{2}{\epsilon_t}\right)^{d_x+d_u}.
\]

By Lemma~\ref{lem:vsdge}, for every fixed
$v\in\mathcal N(\epsilon_t)$,
\[
\mathbb P\left(
v^\top\bar V_tv
<
\frac{\sigma_\omega^2}{40}t
\right)
\leq
\exp\left(-\frac{t}{200}\right).
\]

Applying a union bound over
$\mathcal N(\epsilon_t)$ yields
\begin{equation}
\begin{aligned}
&\mathbb P\left(
\exists v\in\mathcal N(\epsilon_t):
v^\top\bar V_tv
<
\frac{\sigma_\omega^2}{40}t
\right)\\
&\quad\leq
\left(1+\frac{2}{\epsilon_t}\right)^{d_x+d_u}
\exp\left(-\frac{t}{200}\right)\leq\frac{\delta}{2},
\end{aligned}
\end{equation}
where the last inequality follows from
\eqref{eq:minimum-covariance-time}.

Consequently, with probability at least
$1-\delta/2$,
\begin{equation}
v^\top\bar V_tv
\geq
\frac{\sigma_\omega^2}{40}t,
\qquad
\forall v\in\mathcal N(\epsilon_t).
\label{eq:deterministic-net-lower}
\end{equation}

Let $a^\star$ be a unit eigenvector associated
with $\lambda_{\min}(\bar V_t)$.

By the definition of the covering net,
there exists $v^\star\in\mathcal N(\epsilon_t)$
such that
\[
\|a^\star-v^\star\|_2\leq\epsilon_t.
\]

Therefore,
\begin{equation}
\begin{aligned}
\lambda_{\min}(\bar V_t)
&=
a^{\star\top}\bar V_ta^\star\\
&=
v^{\star\top}\bar V_tv^\star+
(a^\star-v^\star)^\top
\bar V_t(a^\star+v^\star)\\
&\geq
v^{\star\top}\bar V_tv^\star
-
2\epsilon_t\|\bar V_t\|_{\mathrm{op}}.
\end{aligned}
\end{equation}

On the intersection of the events
\eqref{eq:gram-matrix-upper} and
\eqref{eq:deterministic-net-lower},
which has probability at least $1-\delta$,
we obtain
\begin{equation}
\begin{aligned}
\lambda_{\min}(\bar V_t)
&\geq
\frac{\sigma_\omega^2}{40}t
-
2\epsilon_t L_t\\
&\geq
\frac{\sigma_\omega^2}{40}t
-
\frac{\sigma_\omega^2}{80}t=
\frac{\sigma_\omega^2}{80}t,
\end{aligned}
\end{equation}
where the second inequality follows from
the definition of $\epsilon_t$.

This completes the proof.

\end{proof}

\subsection{Persistent Excitation under the Initial
Stabilizing Policy}
\label{app:initial-policy-excitation}

The preceding covariance lower-bound analysis also applies
during initialization, when the learner uses the known
stabilizing feedback policy rather than a certified
SDP-generated policy. For notational consistency with the
preceding lemmas, we suppress the mode index and index the
observations locally within the mode.

\begin{corollary}
\label{cor:initial-policy-covariance}

Suppose that the learner applies the known
$(\kappa_0,\gamma_0)$-strongly stabilizing feedback policy
$K_0$ with input perturbation
\begin{equation}
u_t=K_0x_t+\eta_t,
\qquad
\eta_t\mid\mathcal F_{t-1}
\sim\mathcal N\left(
0,\,
\sigma_\omega^2
\left(K_0K_0^\top+\frac12 I_{d_u}\right)
\right).
\label{eq:initial-policy-excitation-noise}
\end{equation}
Suppose that the Gaussian process-noise and filtration
conditions of Lemmas~\ref{lem:lowboundV}
and~\ref{lem:borrowedBycohen} hold for the collected
regressors, with the input perturbation conditionally
independent of the process noise generating $x_t$.

Then, for every $t\geq1$,
\begin{equation}
\mathbb E\left[
z_tz_t^\top\mid\mathcal F_{t-1}
\right]
\succeq
\frac{\sigma_\omega^2}{2}I_{d_x+d_u}.
\label{eq:initial-policy-regressor-covariance}
\end{equation}

Let
\[
\bar V_t^{(0)}:=\sum_{k=1}^{t}z_kz_k^\top,
\qquad
V_t^{(0)}:=\lambda I_{d_x+d_u}+\bar V_t^{(0)},
\]
where the regressors are collected under $K_0$.
Let $\delta\in(0,1)$ and let $L_t^{(0)}>0$ be
a deterministic bound satisfying
\begin{equation}
\mathbb P\left(
\|\bar V_t^{(0)}\|_{\mathrm{op}}\leq L_t^{(0)}
\right)
\geq1-\frac{\delta}{2}.
\label{eq:initial-policy-gram-upper}
\end{equation}
Define
\[
\epsilon_t^{(0)}
:=
\min\left\{
\frac14,
\frac{\sigma_\omega^2t}{160L_t^{(0)}}
\right\}.
\]

Then, for any fixed $t$ satisfying
\begin{equation}
t\geq
200\left(
(d_x+d_u)\log\left(1+\frac{2}{\epsilon_t^{(0)}}\right)
+\log\frac{2}{\delta}
\right),
\label{eq:initial-policy-minimum-covariance-time}
\end{equation}
with probability at least $1-\delta$,
\begin{equation}
\lambda_{\min}(V_t^{(0)})
\geq
\lambda+\frac{\sigma_\omega^2}{80}t.
\label{eq:initial-policy-minimum-eigenvalue}
\end{equation}

\end{corollary}

\begin{proof}
The covariance calculation in the proof of
Lemma~\ref{lem:lowboundV} applies with $K_t=K_0$
and with the scalar coefficient
$\|P_t\|_{\mathrm{op}}/\alpha_0$ replaced by $1/2$.
In particular,
\begin{align*}
\mathbb E[z_tz_t^\top\mid\mathcal F_{t-1}]
&\succeq
\frac{\sigma_\omega^2}{2}I_{d_x+d_u}
+
\frac{\sigma_\omega^2}{2}
\begin{bmatrix} I_{d_x}\\2K_0\end{bmatrix}
\begin{bmatrix} I_{d_x}\\2K_0\end{bmatrix}^{\top}\succeq
\frac{\sigma_\omega^2}{2}I_{d_x+d_u}.
\end{align*}
Since the conditional regressors are Gaussian, the
small-ball estimate in Lemma~\ref{lem:borrowedBycohen}
and the directional concentration argument in
Lemma~\ref{lem:vsdge} hold with the same constants.
Applying the covering-net argument of
Lemma~\ref{eq:lowerbndcov} with the upper bound
$L_t^{(0)}$ yields
\[
\lambda_{\min}(\bar V_t^{(0)})
\geq\frac{\sigma_\omega^2}{80}t
\]
with probability at least $1-\delta$ under
\eqref{eq:initial-policy-minimum-covariance-time}.
Finally, since
$\lambda_{\min}(V_t^{(0)})=
\lambda+\lambda_{\min}(\bar V_t^{(0)})$,
we obtain \eqref{eq:initial-policy-minimum-eigenvalue}.
\end{proof}

\subsection{Proof of Theorem~\ref{thm:BMI-stability}}
\label{app:proof-BMI-stability}

For notational simplicity, we suppress the mode index
in Parts~1 and~2 of this subsection. In particular,
$d_u=d_u^i$, $\alpha_0=\alpha_0^i$, and $\vartheta=\vartheta_i$
for the mode under consideration.
The index $t$ denotes its local observation count at a
policy-design instant. Define $P_t:=P(\mathcal C_t)$, the solution of the
relaxed dual SDP.


\begin{lemma}
\label{lem:bmi-strong-stability}
Suppose that $\Theta^{\star}\in\mathcal C_t$ and that
condition~\eqref{eq:bmi-stability-certificate}, derived below, holds.
Then the feedback gain $K_t=K(\mathcal C_t)$ is
$(\kappa_t,\gamma_t)$-strongly stabilizing, where
\begin{equation}
\kappa_t=\sqrt{\frac{2\|P_t\|_{\mathrm{op}}}{\alpha_0}},
\qquad
\gamma_t=\frac{1}{2\kappa_t^2}.
\label{eq:bmi-local-stability-parameters}
\end{equation}
Furthermore, it is $(\kappa^\star,\gamma^\star)$-strongly
stabilizing, where
\begin{equation}
\kappa^\star=\sqrt{\frac{2\|P(\Theta^\star)\|_{\mathrm{op}}}{\alpha_0}},
\qquad
\gamma^\star=\frac{1}{2(\kappa^\star)^2}.
\label{eq:bmi-uniform-stability-parameters}
\end{equation}
\end{lemma}

\begin{proof}
We first recall the optimism property of the relaxed
dual SDP. On the confidence event, the perturbation
inequality holds for every positive semidefinite
matrix, and in particular gives
\begin{equation}
-\mu_t\|P_t\|_*V_t^{-1}
\preceq
\widehat{\Theta}_tP_t\widehat{\Theta}_t^\top
-\Theta^{\star}P_t{\Theta^{\star}}^\top
\preceq
\mu_t\|P_t\|_*V_t^{-1}.
\label{eq:bmi-dual-perturbation}
\end{equation}
Indeed, writing $D_t=\widehat{\Theta}_t-\Theta^{\star}$ and
using $\|V_t^{1/2}D_t\|_{\mathrm{op}}\leq\sqrt{r_t}$,
$\|\Theta^{\star}\|_{\mathrm{op}}\leq\vartheta$, and
\[
\mu_t=r_t+2\vartheta\sqrt{r_t\|V_t\|_{\mathrm{op}}},
\]
one obtains \eqref{eq:bmi-dual-perturbation} by
expanding the difference of the two quadratic
matrix expressions and applying the operator-norm
bound to the resulting terms.

Combining the relaxed dual constraint
\eqref{eq:RedSDP_DUAL} with
\eqref{eq:bmi-dual-perturbation} yields
\[
\begin{bmatrix}
Q-P_t&0\\
0&R
\end{bmatrix}
+\Theta^{\star}P_t{\Theta^{\star}}^\top
\succeq0.
\]
Pre- and post-multiplying by
$\begin{bmatrix}I_{d_x}\\K(\Theta^\star)\end{bmatrix}^{\top}$ and
$\begin{bmatrix}I_{d_x}\\K(\Theta^\star)\end{bmatrix}$, respectively,
gives
\[
P_t\preceq Q+K(\Theta^\star)^\top RK(\Theta^\star)+F(\Theta^\star)^\top P_t F(\Theta^\star),
\qquad F(\Theta^\star):=A^\star+B^{\star}K(\Theta^\star).
\]
Subtracting the Riccati equation for $P(\Theta^\star)$ yields
\[
P_t-P(\Theta^\star)\preceq F(\Theta^\star)^\top(P_t-P(\Theta^\star))F(\Theta^\star).
\]
Since $F(\Theta^\star)$ is Schur stable, iterating this
inequality and taking the limit gives
\begin{equation}
P_t\preceq P(\Theta^\star).
\label{eq:bmi-optimism}
\end{equation}
Observe that this optimism property does not
require stability certification.

We next establish strong stability of the
SDP-generated feedback gain. Let $\Sigma_t$ be an
optimal solution of the relaxed primal SDP.
On the confidence event, the true optimal stationary
state--input covariance is feasible for the relaxed
primal, by the same perturbation inequality.
Moreover, the relaxed dual has a strictly feasible
point of the form $P=\varepsilon I_{d_x}$ for sufficiently
small $\varepsilon>0$, since $Q,R\succ0$.
Thus strong duality holds, and
\[
\begin{bmatrix}Q&0\\0&R\end{bmatrix}\bullet\Sigma_t
=\sigma_\omega^2\tr(P_t).
\]
In particular, $\tr(\Sigma_t)
\leq\sigma_\omega^2\|P_t\|_*/\alpha_0$.
The primal constraint then implies
\[
\begin{aligned}
(\Sigma_t)_{xx}
&\succeq \sigma_\omega^2 I_{d_x}
-\mu_t(\Sigma_t\bullet V_t^{-1})I_{d_x}\\
&\succeq \sigma_\omega^2
\left(1-\frac{\mu_t\|P_t\|_*}
{\alpha_0\lambda_{\min}(V_t)}\right)I_{d_x}.
\end{aligned}
\]
For the moment, consider the feedback gain obtained
from a primal solution with $(\Sigma_t)_{xx}\succ0$;
we verify this invertibility under the sufficient
stability condition derived below. Define
\[
K_t:=K(\mathcal C_t),\qquad F_t:=A^\star+B^{\star}K_t.
\]

Let
\[
\mathcal L_t:=
\begin{bmatrix}I_{d_x}\\K_t\end{bmatrix},
\qquad
M_t:=Q+K_t^\top RK_t.
\]
The complementary slackness relation between the
relaxed primal and dual SDPs, together with
$K_t=(\Sigma_t)_{ux}(\Sigma_t)_{xx}^{-1}$, gives
\[
\begin{aligned}
P_t
={}&M_t+
\mathcal L_t^\top\widehat{\Theta}_tP_t\widehat{\Theta}_t^\top\mathcal L_t-\mu_t\|P_t\|_*
\mathcal L_t^\top V_t^{-1}\mathcal L_t.
\end{aligned}
\]
Combining this identity with
\eqref{eq:bmi-dual-perturbation} yields the
perturbed Riccati inequality
\begin{equation}
\begin{aligned}
P_t
\succeq{}&
M_t+F_t^\top P_tF_t-2\mu_t\|P_t\|_*
\mathcal L_t^\top V_t^{-1}\mathcal L_t.
\end{aligned}
\label{eq:bmi-perturbed-riccati}
\end{equation}

To obtain a quantitative stability guarantee from
\eqref{eq:bmi-perturbed-riccati}, we must control
the perturbation term relative to the stage-cost
matrix. Since $Q,R\succeq\alpha_0 I$, we have
\[
M_t=Q+K_t^\top RK_t
\succeq \alpha_0(I_{d_x}+K_t^\top K_t)
=\alpha_0\mathcal L_t^\top\mathcal L_t.
\]
Thus, a sufficient condition for obtaining a Lyapunov
decrease of at least $(\alpha_0/2)(I_{d_x}+K_t^\top K_t)$
is
\begin{equation}
\mu_t\|P_t\|_*V_t^{-1}
\preceq \frac{\alpha_0}{4}I_{d_x+d_u}.
\label{eq:bmi-basic-stability}
\end{equation}
Indeed, under \eqref{eq:bmi-basic-stability},
\[
2\mu_t\|P_t\|_*
\mathcal L_t^\top V_t^{-1}\mathcal L_t
\preceq \frac{\alpha_0}{2}(I_{d_x}+K_t^\top K_t).
\]
Moreover, \eqref{eq:bmi-basic-stability} implies
$\mu_t\|P_t\|_*/\lambda_{\min}(V_t)\leq\alpha_0/4$.
Hence, the preceding bound on $(\Sigma_t)_{xx}$
gives $(\Sigma_t)_{xx}\succeq
(3\sigma_\omega^2/4)I_{d_x}$, verifying that the
feedback gain is well defined under this condition.

To allow for different levels of accuracy in the
subsequent mode-value confidence analysis, define
\begin{equation}
\kappa_t:=
\max\left\{1,\sqrt{\frac{2\|P_t\|_{\mathrm{op}}}{\alpha_0}}\right\}
\label{eq:bmi-kappa-t}
\end{equation}
and impose the stronger requirement
\begin{equation}
\mu_t\|P_t\|_*V_t^{-1}
\preceq
\frac{\alpha_0}{4\kappa_t^{\bar\rho}}I_{d_x+d_u},
\qquad \bar\rho\in[0,2].
\label{eq:bmi-stability-certificate}
\end{equation}
Since $\kappa_t\geq1$, condition
\eqref{eq:bmi-stability-certificate} implies
\eqref{eq:bmi-basic-stability}. In particular,
$\bar\rho=0$ recovers the basic sufficient condition,
whereas larger values of $\bar\rho$ impose a more
stringent certification requirement. As will be
shown in the mode-value confidence analysis, this
stronger requirement allows for tighter bounds on
the optimistic Riccati solution.

Since $P_t\succeq0$, we have
\[
\|P_t\|_*
\leq d_x\|P_t\|_{\mathrm{op}}
\leq \frac{d_x\alpha_0\kappa_t^2}{2}.
\]
Consequently, a sufficient condition for
\eqref{eq:bmi-stability-certificate} is
\begin{equation}
\mu_t V_t^{-1}
\preceq
\frac{1}{2d_x\kappa_t^{\bar\rho+2}}I_{d_x+d_u},
\label{eq:bmi-equivalent-certificate}
\end{equation}
which is precisely the condition used in
Algorithm~\ref{alg:SCCS}.

Under the strengthened condition
\eqref{eq:bmi-stability-certificate},
\begin{equation}
\begin{aligned}
&2\mu_t\|P_t\|_*
\mathcal L_t^\top V_t^{-1}\mathcal L_t\\
&\qquad\preceq
\frac{\alpha_0}{2\kappa_t^{\bar\rho}}
(I_{d_x}+K_t^\top K_t).
\end{aligned}
\label{eq:bmi-perturbation-upper-stability}
\end{equation}
Substituting these inequalities into
\eqref{eq:bmi-perturbed-riccati} gives
\begin{equation}
\begin{aligned}
P_t\succeq{}&
\alpha_0\left(1-\frac{1}{2\kappa_t^{\bar\rho}}\right)
(I_{d_x}+K_t^\top K_t)\\
&+F_t^\top P_tF_t.
\end{aligned}
\label{eq:bmi-rho-dependent-lyapunov}
\end{equation}
Since $\kappa_t\geq1$ and $\bar\rho\geq0$,
\begin{equation}
P_t\succeq
\frac{\alpha_0}{2}I_{d_x}+
\frac{\alpha_0}{2}K_t^\top K_t+
F_t^\top P_tF_t.
\label{eq:bmi-strong-lyapunov}
\end{equation}
In particular, $P_t\succeq(\alpha_0/2)I_{d_x}$, so that
$P_t\succ0$ and the maximum in
\eqref{eq:bmi-kappa-t} is redundant for a certified
policy.

Define
\begin{equation}
L_t:=P_t^{1/2}F_tP_t^{-1/2},
\qquad H_t:=P_t^{-1/2}.
\label{eq:bmi-Lt}
\end{equation}
By \eqref{eq:bmi-strong-lyapunov}, we have
\[
F_t^\top P_tF_t\preceq P_t-\frac{\alpha_0}{2}I_{d_x}.
\]
Pre- and post-multiplying by $P_t^{-1/2}$,
\begin{align*}
L_t^\top L_t
&\preceq I_{d_x}-\frac{\alpha_0}{2}P_t^{-1}\\
&\preceq\left(
1-\frac{\alpha_0}{2\|P_t\|_{\mathrm{op}}}
\right)I_{d_x}\\
&=\left(1-\frac{1}{\kappa_t^2}\right)I_{d_x}.
\end{align*}
Consequently,
\[
\|L_t\|_{\mathrm{op}}
\leq\sqrt{1-\frac{1}{\kappa_t^2}}
\leq 1-\frac{1}{2\kappa_t^2}.
\]
Furthermore, \eqref{eq:bmi-strong-lyapunov} implies
\[
\frac{\alpha_0}{2}K_t^\top K_t\preceq P_t,
\]
and hence
\[
\|K_t\|_{\mathrm{op}}
\leq\sqrt{\frac{2\|P_t\|_{\mathrm{op}}}{\alpha_0}}
=\kappa_t.
\]
Finally, $F_t=H_tL_tH_t^{-1}$, and
\[
\begin{aligned}
\|H_t\|_{\mathrm{op}}\|H_t^{-1}\|_{\mathrm{op}}
&=\sqrt{\frac{\lambda_{\max}(P_t)}{\lambda_{\min}(P_t)}}\\
&\leq\sqrt{\frac{2\|P_t\|_{\mathrm{op}}}{\alpha_0}}
=\kappa_t.
\end{aligned}
\]
Thus, $K_t$ is $(\kappa_t,\gamma_t)$-strongly
stabilizing with $\gamma_t=1/(2\kappa_t^2)$.

By \eqref{eq:bmi-optimism}, $\kappa_t\leq\kappa^\star$
and $\gamma_t\geq\gamma^\star$. Therefore, every
certified feedback gain is also
$(\kappa^\star,\gamma^\star)$-strongly stabilizing.
\end{proof}


\begin{proof}[Proof of Theorem~\ref{thm:BMI-stability}]

We work on the simultaneous confidence event covering
the warm-up and post-warm-up confidence sets.

Let
\[
P^w:=P(\mathcal C^w),
\qquad
\kappa^w:=
\max\left\{1,
\sqrt{\frac{2\|P^w\|_{\mathrm{op}}}{\alpha_0}}
\right\},
\qquad
\bar\kappa:=
\sqrt{(\kappa^w)^2+(\kappa^w)^{2-\bar\rho}}.
\]
The warm-up confidence ball is centered at $\Theta_0$
and has radius $\epsilon^w$. Equivalently, it can be
represented by $V^w=I_{d_x+d_u}$ and
$r^w=(\epsilon^w)^2$, so that
\[
\mu^w=(\epsilon^w)^2+2\vartheta\epsilon^w.
\]
Here $P^w$ is computed using this ball representation
in the relaxed dual SDP.
By the warm-up termination condition,
\begin{align*}
\mu^w
&\leq
\underline\epsilon(\bar\kappa,\bar\rho)^2+
2\vartheta\underline\epsilon(\bar\kappa,\bar\rho)\\
&=\frac{1}{2d_x\bar\kappa^{\bar\rho+2}}\\
&\leq\frac{1}{2d_x(\kappa^w)^{\bar\rho+2}},
\end{align*}
where the last inequality follows from
$\bar\kappa\geq\kappa^w$.
Thus the warm-up confidence ball satisfies the
certification condition \eqref{eq:bmi-equivalent-certificate}.

We now show that $\bar\kappa$ is an upper bound on
the instance-dependent stability parameter $\kappa^\star$,
without requiring an a priori upper bound on the
optimal average cost.

Let $K^w$ denote the feedback gain associated with
$\mathcal C^w$, and set
\[
F^w:=A^\star+B^{\star}K^w,
\qquad
M^w:=Q+(K^w)^\top RK^w.
\]
By Lemma~\ref{lem:bmi-strong-stability}, $F^w$ is Schur
stable. Applying the perturbed Riccati inequality
\eqref{eq:bmi-perturbed-riccati} to the warm-up
confidence ball gives
\[
P^w\succeq
(1-q^w)M^w+(F^w)^\top P^w F^w,
\qquad
q^w:=
\frac{2\mu^w\|P^w\|_*}{\alpha_0}.
\]
As the warm-up confidence ball is certified,
\[
0\leq q^w\leq
\frac{1}{2(\kappa^w)^{\bar\rho}}\leq\frac12.
\]
Dividing by $1-q^w$, iterating the Lyapunov
inequality, and using Schur stability yields
\[
P(\Theta^\star)\preceq P_{K^w}
\preceq\frac{P^w}{1-q^w}.
\]
Moreover, by optimism, $P^w\preceq P(\Theta^\star)$. Therefore,
\begin{align*}
0\preceq P(\Theta^\star)-P^w
&\preceq\frac{q^w}{1-q^w}P^w\\
&\preceq(\kappa^w)^{-\bar\rho}P^w\\
&\preceq\frac{\alpha_0}{2}
(\kappa^w)^{2-\bar\rho}I_{d_x}.
\end{align*}
Consequently,
\begin{align*}
(\kappa^\star)^2
&=\frac{2\|P(\Theta^\star)\|_{\mathrm{op}}}{\alpha_0}\\
&\leq(\kappa^w)^2+(\kappa^w)^{2-\bar\rho}
=\bar\kappa^2,
\end{align*}
which establishes the desired upper bound.

The warm-up confidence guarantee and the termination
condition also imply
\[
\|\Theta_0-\Theta^{\star}\|_F
\leq\epsilon^w
\leq\underline\epsilon(\bar\kappa,\bar\rho).
\]
This establishes \eqref{eq:BMI-initial-accuracy}.
In particular, the required radius is
\begin{equation}
\epsilon:=
\sqrt{\vartheta^2+\frac{1}{2d_x\bar\kappa^{\bar\rho+2}}}
-\vartheta.
\label{eq:bmi-initial-accuracy-proof}
\end{equation}

Next, let $\lambda>0$ be arbitrary and initialize the
post-warm-up confidence set using
$V_0=\lambda I_{d_x+d_u}$ and
$r_0=\lambda\epsilon^2$, where
$\epsilon:=\underline\epsilon(\bar\kappa,\bar\rho)$.
Then
\begin{align*}
\mu_0
&=r_0+2\vartheta\sqrt{r_0\|V_0\|_{\mathrm{op}}}\\
&=\lambda(\epsilon^2+2\vartheta\epsilon).
\end{align*}

Since $\Theta^{\star}\in\mathcal C_0$, optimism gives
\[
\kappa(\mathcal C_0)\leq\kappa^\star\leq\bar\kappa,
\]
where $\kappa(\mathcal C_0)$ is defined as in
\eqref{eq:bmi-kappa-t}. Hence
\begin{align}
\mu_0V_0^{-1}
&=(\epsilon^2+2\vartheta\epsilon)I_{d_x+d_u}
\nonumber\\
&=\frac{1}{2d_x\bar\kappa^{\bar\rho+2}}I_{d_x+d_u}
\nonumber\\
&\preceq
\frac{1}{2d_x\kappa(\mathcal C_0)^{\bar\rho+2}}I_{d_x+d_u}.
\label{eq:bmi-initial-certification-proof}
\end{align}
Thus the stability certification condition is
satisfied at initialization for every $\lambda>0$.
By Lemma~\ref{lem:bmi-strong-stability}, the first
certified feedback gain
\[
K_0^{\mathrm{cert}}:=K(\mathcal C_0)
\]
is $(\kappa^\star,\gamma^\star)$-strongly stabilizing.
Its associated perturbation covariance is
\[
\Gamma_0^{\mathrm{cert}}
=
\sigma_\omega^2
\left(
K_0^{\mathrm{cert}}(K_0^{\mathrm{cert}})^\top+
\frac{\|P(\mathcal C_0)\|_{\mathrm{op}}}{\alpha_0}I_{d_u}
\right).
\]
This pair is stored for subsequent epochs.

At any post-warm-up controller-synthesis instant $t$,
if the certification condition
\eqref{eq:bmi-equivalent-certificate} holds,
Algorithm~\ref{alg:SCCS} selects the feedback gain
$K(\mathcal C_t)$ and its associated perturbation
covariance. Otherwise, it selects the retained pair
$(K_0^{\mathrm{cert}},\Gamma_0^{\mathrm{cert}})$.
Both feedback gains are
$(\kappa^\star,\gamma^\star)$-strongly stabilizing.

To obtain a common bound on the perturbation covariance,
let $P$ denote the certified dual solution associated
with the selected feedback gain $K$; thus $P=P_t$ in
the first branch and $P=P(\mathcal C_0)$ in the
fallback branch. In either case,
\[
\Gamma
=
\sigma_\omega^2
\left(KK^\top+
\frac{\|P\|_{\mathrm{op}}}{\alpha_0}I_{d_u}\right).
\]
By \eqref{eq:bmi-strong-lyapunov},
\[
P\succeq\frac{\alpha_0}{2}(I_{d_x}+K^\top K),
\qquad
\|P\|_{\mathrm{op}}\geq\frac{\alpha_0}{2}.
\]
Using $P\preceq P(\Theta^\star)$ from optimism, we obtain
\[
\|K\|_{\mathrm{op}}^2
\leq\frac{2\|P\|_{\mathrm{op}}}{\alpha_0}
\leq\frac{2\|P(\Theta^\star)\|_{\mathrm{op}}}{\alpha_0}.
\]
Consequently,
\begin{equation}
\frac{\sigma_\omega^2}{2}I_{d_u}
\preceq\Gamma
\preceq
\frac{3\sigma_\omega^2\|P(\Theta^\star)\|_{\mathrm{op}}}
{\alpha_0}I_{d_u}.
\end{equation}
In particular, in either post-warm-up branch the
covariance has the prescribed form required for the
conditional regressor lower bound in
\eqref{eq:conditional-regressor-covariance},
under the filtration assumptions of the preceding
covariance lemmas.

Restoring the mode index establishes all the claims
on the simultaneous confidence event, of probability
at least $1-\bar\delta$.
\end{proof}


We next establish a sufficient observation count
for stability certification. The preceding analysis establishes a data-dependent
condition for deploying an SDP-generated feedback
policy. The following lemma characterizes a sufficient
mode-specific observation count for satisfying this
condition.

\begin{lemma}
\label{lem:bmi-warm-up-duration}

Consider mode $i\in\mathcal M$ at a controller-synthesis
instant $t$, and recall that $n_i(t)$ denotes the
number of post-warm-up observations collected in
mode $i$ before time $t$ and incorporated in $V_{i,t}$.

Suppose that the parameter confidence guarantee and
the covariance lower bound hold on a common event.
In particular, suppose that
\begin{equation}
\lambda_{\min}(V_{i,t})
\geq
\lambda+\frac{\sigma_\omega^2}{80}n_i(t).
\label{eq:bmi-linear-covariance-growth}
\end{equation}
Let $\overline\mu_i(n_i(t),t)$ be a deterministic
upper envelope of $\mu_{i,t}$ on the same event.

Then a sufficient condition for stability
certification is
\begin{equation}
\begin{aligned}
\lambda+\frac{\sigma_\omega^2}{80}n_i(t)
\geq
2d_x\overline\mu_i(n_i(t),t)
(\kappa_i^\star)^{\bar\rho+2},
\end{aligned}
\label{eq:bmi-sufficient-warm-up}
\end{equation}
where
\[
\kappa_i^\star
=
\sqrt{
\frac{2\|P(\Theta_i^\star)\|_{\mathrm{op}}}
{\alpha_0^i}
}.
\]

Equivalently,
\begin{equation}
n_i(t)
\geq
\frac{
160d_x\overline\mu_i(n_i(t),t)
(\kappa_i^\star)^{\bar\rho+2}
-80\lambda
}{
\sigma_\omega^2
}.
\label{eq:bmi-warm-up-threshold}
\end{equation}

\end{lemma}

\begin{proof}

By \eqref{eq:bmi-equivalent-certificate}, a
sufficient condition for stability certification
of the SDP-generated policy for mode $i$ is
\[
\mu_{i,t}V_{i,t}^{-1}
\preceq
\frac{1}{2d_x\kappa_{i,t}^{\bar\rho+2}}
I_{d_x+d_u^i}.
\]

Since $V_{i,t}\succ0$, this condition is equivalent to
\begin{equation}
\lambda_{\min}(V_{i,t})
\geq
2d_x\mu_{i,t}\kappa_{i,t}^{\bar\rho+2}.
\label{eq:bmi-data-dependent-certificate}
\end{equation}

By the optimism property \eqref{eq:bmi-optimism},
we have $\kappa_{i,t}\leq\kappa_i^\star$.
Moreover,
$\mu_{i,t}\leq\overline\mu_i(n_i(t),t)$.
It therefore suffices that
\[
\lambda_{\min}(V_{i,t})
\geq
2d_x\overline\mu_i(n_i(t),t)
(\kappa_i^\star)^{\bar\rho+2}.
\]

Applying \eqref{eq:bmi-linear-covariance-growth}
establishes \eqref{eq:bmi-sufficient-warm-up}.
Rearranging yields
\eqref{eq:bmi-warm-up-threshold}.

\end{proof}

The sufficient observation-count condition in
\eqref{eq:bmi-warm-up-threshold} depends on global
time through the upper envelope of $\mu_{i,t}$.
In the identification-time analysis, we resolve
this dependence by considering an arbitrary
deterministic analytical horizon and deriving
a uniform sufficient observation count over
that horizon.
This enables us to account for the observations
required for stability certification alongside
those required for statistical discrimination
among modes.

\subsection{Mode-specific warm-up}
\label{app:bmi-warm-up}

The warm-up procedure adapts the initialization mechanism
of the anytime regret-guaranteed algorithm.
For each mode $i$, the learner employs the initial
$(\kappa_0^i,\gamma_0^i)$-strongly stabilizing
policy $K_{i,0}$ and applies $u_k=K_{i,0}x_k+\eta_k^i$,
where $k$ denotes the local warm-up time and
$\eta_k^i\sim\mathcal N(0,\Gamma_{i,0}^{\mathrm{init}})$, with
\begin{equation}
\Gamma_{i,0}^{\mathrm{init}}
:=
\sigma_\omega^2
\left(K_{i,0}K_{i,0}^\top+\frac12I_{d_u^i}\right).
\label{eq:bmi-initial-perturbation}
\end{equation}

Using the collected data, the learner constructs
a confidence ellipsoid centered at the ridge estimator
\begin{align}
\widehat\Theta_i^w(k)
&=(V_i^w(k))^{-1}\sum_{j=0}^{k-1}z_jx_{j+1}^\top,
\label{eq:bmi-warm-up-estimate}\\
V_i^w(k)
&=\rho_i I_{d_z^i}+\sum_{j=0}^{k-1}z_jz_j^\top,
\label{eq:bmi-warm-up-design}
\end{align}
where $z_j=[x_j^\top,u_j^\top]^\top$,
$d_z^i=d_x+d_u^i$, and the warm-up regularization
parameter is chosen as (for $\vartheta_i>0$)
\[
\rho_i=\sigma_\omega^2\vartheta_i^{-2}.
\]
Using $\|\Theta^{\star}_i\|_F\leq\sqrt{d_x}\,\vartheta_i$,
the squared confidence radius is given by
\begin{equation}
r_i^w(k)
=
\left(
\sigma_\omega
\sqrt{2d_x\log
\frac{2d_x\det(V_i^w(k))}
{\delta_i^w\det(\rho_i I_{d_z^i})}}
+\sqrt{\rho_i d_x}\,\vartheta_i
\right)^2.
\label{eq:bmi-warm-up-radius}
\end{equation}
The corresponding confidence ball is
\begin{equation}
\begin{aligned}
\mathcal C_i^w(k)
&:=\left\{\Theta:
\|\Theta-\widehat\Theta_i^w(k)\|_F
\leq\epsilon_i^w(k)\right\},\\
\epsilon_i^w(k)
&:=\sqrt{\frac{r_i^w(k)}
{\lambda_{\min}(V_i^w(k))}}.
\end{aligned}
\label{eq:bmi-warm-up-ball}
\end{equation}
By the time-uniform confidence guarantee,
$\Theta^{\star}_i\in\mathcal C_i^w(k)$ simultaneously
for all $k$, with failure probability at most
$\delta_i^w/2$.

At each iteration, the learner solves the relaxed dual
SDP using this confidence ball (represented by the
identity design matrix and squared radius
$(\epsilon_i^w(k))^2$) and computes
\begin{equation}
\begin{aligned}
\kappa_i^w(k)
&:=
\max\left\{1,
\sqrt{\frac{2\|P(\mathcal C_i^w(k))\|_{\mathrm{op}}}
{\alpha_0^i}}\right\},\\
\bar\kappa_i^w(k)
&:=\sqrt{(\kappa_i^w(k))^2+
(\kappa_i^w(k))^{2-\bar\rho}}.
\end{aligned}
\label{eq:bmi-warm-up-kappa-iterates}
\end{equation}
The solution is used to determine the required
initial estimation accuracy
$\underline\epsilon_i(\bar\kappa_i^w(k),\bar\rho)$.


\begin{algorithm}[H]
\caption{Mode-Specific Warm-Up}
\label{alg:bmi-warm-up}
\begin{algorithmic}[1]
\State \textbf{Input:} $i$, $\vartheta_i$, $K_{i,0}$,
$\lambda>0$, $\delta_i^w$, $\bar\rho\in[0,2]$,
and the minimum dwell duration $d_i^w$
\State Set $k\gets0$, $\rho_i\gets\sigma_\omega^2\vartheta_i^{-2}$
and initialize the warm-up statistics.
\Repeat
    \State Receive $x_k$ and apply $u_k=K_{i,0}x_k+\eta_k^i$,
    with $\eta_k^i\sim\mathcal N(0,\Gamma_{i,0}^{\mathrm{init}})$.
    \State Observe $x_{k+1}$, update the data,
    and set $k\gets k+1$.
    \State Compute $V_i^w(k)$, $\widehat\Theta_i^w(k)$,
    and $r_i^w(k)$ using
    \eqref{eq:bmi-warm-up-estimate}--\eqref{eq:bmi-warm-up-radius}.
    \State Compute $\epsilon_i^w(k)$ and construct
    $\mathcal C_i^w(k)$ using \eqref{eq:bmi-warm-up-ball}.
    \State Solve the relaxed dual SDP for $P(\mathcal C_i^w(k))$.
    \State Compute $\kappa_i^w(k)$, $\bar\kappa_i^w(k)$, and set
    $\varepsilon_i\gets
    \underline\epsilon_i(\bar\kappa_i^w(k),\bar\rho)$.
\Until{$k\geq d_i^w$ and $\epsilon_i^w(k)\leq\varepsilon_i$}
\State Set $\tau_i^w\gets k$, $\Theta_{i,0}\gets\widehat\Theta_i^w(k)$,
$\bar\kappa_i\gets\bar\kappa_i^w(k)$ and
$\epsilon_i^w\gets\epsilon_i^w(k)$.
\State Construct $\mathcal C_{i,0}$ and obtain the first
certified pair $(K_{i,0}^{\mathrm{cert}},\Gamma_{i,0}^{\mathrm{cert}})$
according to Theorem~\ref{thm:BMI-stability}.
\State \textbf{Output:}
$\tau_i^w$, $\Theta_{i,0}$, $\epsilon_i^w$, $\bar\kappa_i$,
$K_{i,0}^{\mathrm{cert}}$, $\Gamma_{i,0}^{\mathrm{cert}}$.
\end{algorithmic}
\end{algorithm}

Thus the algorithm repeatedly solves the relaxed dual SDP
until the confidence radius is sufficiently small.
At termination on the confidence event,
\[
\|\Theta_{i,0}-\Theta^{\star}_i\|_F
\leq\underline\epsilon_i(\bar\kappa_i,\bar\rho).
\]
Theorem~\ref{thm:BMI-stability} therefore guarantees
the certification of the first SDP-generated policy.
The resulting controller and perturbation covariance
are retained as the fallback pair in
Algorithm~\ref{alg:SCCS}.

We next establish a bound on the warm-up duration. For the analysis, define
\begin{equation}
\bar\kappa_i^{\mathrm{up}}
:=
\sqrt{(\kappa_i^\star)^2+
(\kappa_i^\star)^{2-\bar\rho}},
\qquad
\epsilon_i^{\mathrm{req}}
:=
\underline\epsilon_i(\bar\kappa_i^{\mathrm{up}},\bar\rho).
\label{eq:bmi-warm-up-required-accuracy}
\end{equation}
By optimism, $\bar\kappa_i^w(k)\leq\bar\kappa_i^{\mathrm{up}}$
on the confidence event, and hence
$\underline\epsilon_i(\bar\kappa_i^w(k),\bar\rho)
\geq\epsilon_i^{\mathrm{req}}$.

\begin{lemma}
\label{lem:bmi-warm-up-termination}
Let $s_i^w$ be the warm-up activation time of mode $i$.
With conditional probability at least $1-\delta_i^w$
given the information at activation,
\begin{equation}
\begin{aligned}
\tau_i^w\leq\mathcal O\Bigg(
d_i^w+q_i^w\log\left(
\frac{e q_i^w d_z^i\kappa_0^i(1+\vartheta_i^2)}
{\gamma_0^i\delta_i^w}
\left(1+\frac{\|x_{s_i^w}\|_2^2}{\sigma_\omega^2}\right)
\right)\Bigg),
\end{aligned}
\label{eq:bmi-warm-up-duration-bound}
\end{equation}
where
$q_i^w=d_z^i(1+d_x/(\epsilon_i^{\mathrm{req}})^2)$.
\end{lemma}

\begin{proof}
As in the fixed-policy warm-up analysis of the
anytime regret-guaranteed algorithm, strong stability
of $K_{i,0}$ and Gaussian norm concentration give,
simultaneously for $j\geq0$,
\[
\|z_j\|_2^2
\leq\mathcal O\left(
\frac{\sigma_\omega^2(\kappa_0^i)^6 d_z^i
(1+\vartheta_i^2)}{\gamma_0^i}
\left(1+\frac{\|x_{s_i^w}\|_2^2}{\sigma_\omega^2}\right)
\log\frac{e(j+1)^2}{\delta_i^w}
\right).
\]
Indeed, the state covariance of the fixed-policy
trajectory is bounded by summing the squared
closed-loop power bound, and the perturbation
covariance is given by \eqref{eq:bmi-initial-perturbation}.
For brevity, write
\[
L_i(k):=\log\left(
\frac{e(k+1)d_z^i\kappa_0^i(1+\vartheta_i^2)}
{\gamma_0^i\delta_i^w}
\left(1+\frac{\|x_{s_i^w}\|_2^2}{\sigma_\omega^2}\right)
\right).
\]
The fixed-policy regressor excitation bound gives
\[
\lambda_{\min}(V_i^w(k))
\geq\rho_i+\frac{\sigma_\omega^2}{80}k
\]
for $k\geq C d_z^i L_i(k)$, where $C$ is a universal
constant. This follows from the Gaussian small-ball
bound in each unit direction (conditional variance
at least $\sigma_\omega^2/2$), followed by the
sphere-net argument using the preceding regressor
norm bound, and a union bound over $k$.
Moreover, the determinant bound and the choice
$\rho_i=\sigma_\omega^2\vartheta_i^{-2}$ imply
\[
r_i^w(k)\leq
\mathcal O\left(\sigma_\omega^2 d_xd_z^i L_i(k)\right).
\]
The state-norm and covariance lower-bound events
can each be allocated failure probability
$\delta_i^w/4$.

Consequently, on the common confidence and
excitation event,
\[
\epsilon_i^w(k)^2
\leq\mathcal O\left(\frac{d_x d_z^i L_i(k)}{k}\right).
\]
Thus the stopping condition is satisfied whenever
$k\geq d_i^w$ and $k\geq C' q_i^w L_i(k)$ for a
sufficiently large universal constant $C'$.
Since $k/L_i(k)$ is increasing, a sufficiently large
constant multiple of $q_i^w L_i(q_i^w)$ satisfies this
inequality and so does every larger integer.
Taking the maximum with $d_i^w$ gives
\eqref{eq:bmi-warm-up-duration-bound}.
A union bound over the above events completes the proof.
\end{proof}

\begin{corollary}
\label{cor:bmi-warm-up-system-complexity}
With conditional probability at least $1-\delta_i^w$,
the warm-up duration satisfies
\begin{equation}
\begin{aligned}
\tau_i^w
\leq\mathcal O\Bigg(
d_i^w+S_i^w\log\left(
\frac{e S_i^w\kappa_0^i}{\gamma_0^i\delta_i^w}
\left(1+\frac{\|x_{s_i^w}\|_2^2}{\sigma_\omega^2}\right)
\right)
\Bigg),
\end{aligned}
\label{eq:bmi-warm-up-order}
\end{equation}
where
\begin{equation}
\begin{aligned}
S_i^w
:=d_x^2(d_x+d_u^i)\left[
d_x\vartheta_i^2
\left(\frac{\|P(\Theta_i^\star)\|_{\mathrm{op}}}{\alpha_0^i}\right)^{\bar\rho+2}+
\left(\frac{\|P(\Theta_i^\star)\|_{\mathrm{op}}}{\alpha_0^i}\right)^{(\bar\rho+2)/2}
\right].
\end{aligned}
\label{eq:bmi-warm-up-system-bound}
\end{equation}
\end{corollary}

\begin{proof}
By rationalizing the definition of
$\underline\epsilon_i$ and using
$\bar\kappa_i^{\mathrm{up}}\leq\sqrt2\,\kappa_i^\star$,
we obtain
\[
\frac{1}{(\epsilon_i^{\mathrm{req}})^2}
\leq\mathcal O\left(
d_x^2\vartheta_i^2(\kappa_i^\star)^{2\bar\rho+4}
+d_x(\kappa_i^\star)^{\bar\rho+2}
\right).
\]
Substitution of
$(\kappa_i^\star)^2=2\|P(\Theta_i^\star)\|_{\mathrm{op}}/\alpha_0^i$
into \eqref{eq:bmi-warm-up-duration-bound} yields
the result, noting that $S_i^w\geq
d_z^i(1+\vartheta_i^2)$.
\end{proof}

The above result characterizes the warm-up duration
in terms of the intrinsic system-theoretic parameters
and the initial stabilizing policy. In particular,
the latter enters logarithmically through
$\kappa_0^i/\gamma_0^i$, in addition to any
dependence through the dwell requirement.
Allocating $\delta_i^w=\bar\delta_w/|\mathcal M|$
yields the simultaneous warm-up guarantee with
probability at least $1-\bar\delta_w$.
The total warm-up duration is
\begin{equation}
T_w:=\sum_{i\in\mathcal M}\tau_i^w.
\label{eq:bmi-total-warm-up}
\end{equation}

\section{Supplementary Material for Riccati Confidence Bounds}
\label{app:riccati-confidence}

\begin{proof}[Proof of
Theorem~\ref{lem:bmi-riccati-confidence}]

For notational simplicity, we suppress the mode index
throughout the proof and write
\[
P_t:=P(\mathcal C_t),
\qquad
K_t:=K(\mathcal C_t),
\qquad
F_t:=A^\star+B^{\star}K_t,
\]
and
\[
M_t:=Q+K_t^\top RK_t,
\qquad
\mathcal L_t:=
\begin{bmatrix}
I_{d_x}\\
K_t
\end{bmatrix}.
\]

Recall from the stability analysis in
Appendix~\ref{app:proof-BMI-stability} that
\begin{equation}
P_t\preceq P(\Theta^\star),
\end{equation}
as established in \eqref{eq:bmi-optimism}.

Moreover, by the perturbed Riccati inequality
\eqref{eq:bmi-perturbed-riccati},
\begin{equation}
\begin{aligned}
P_t
\succeq{}&
M_t+F_t^\top P_tF_t\\
&-
2\mu_t\|P_t\|_*
\mathcal L_t^\top V_t^{-1}\mathcal L_t.
\end{aligned}
\end{equation}

Since
\[
V_t^{-1}
\preceq
\frac{1}{\lambda_{\min}(V_t)}I_{d_x+d_u},
\]
and
\[
M_t\succeq\alpha_0\mathcal L_t^\top\mathcal L_t,
\]
we obtain
\begin{equation}
\begin{aligned}
&2\mu_t\|P_t\|_*
\mathcal L_t^\top V_t^{-1}\mathcal L_t\\
&\qquad\preceq
\frac{
2\mu_t\|P_t\|_*
}{
\alpha_0\lambda_{\min}(V_t)
}M_t.
\end{aligned}
\end{equation}

Define
\begin{equation}
q_t:=
\frac{
2\mu_t\|P_t\|_*
}{
\alpha_0\lambda_{\min}(V_t)
}.
\label{eq:bmi-riccati-q}
\end{equation}

Consequently,
\begin{equation}
P_t
\succeq
(1-q_t)M_t+F_t^\top P_tF_t.
\label{eq:bmi-relative-lyapunov}
\end{equation}

By the strengthened stability certification condition
\eqref{eq:bmi-stability-certificate},
\begin{equation}
q_t
\leq
\frac{1}{2\kappa_t^{\bar\rho}}
\leq\frac12.
\label{eq:bmi-rt-bound}
\end{equation}

Since $1-q_t>0$, dividing both sides of
\eqref{eq:bmi-relative-lyapunov} by $1-q_t$ gives
\begin{equation}
\frac{P_t}{1-q_t}
\succeq
M_t+
F_t^\top
\frac{P_t}{1-q_t}
F_t.
\end{equation}

By Lemma~\ref{lem:bmi-strong-stability},
the closed-loop matrix $F_t$ is Schur stable.
Therefore, the cost matrix associated with the
feedback policy $K_t$ is given by
\begin{equation}
P_{K_t}
:=
\sum_{j=0}^{\infty}
(F_t^\top)^jM_tF_t^j.
\end{equation}

Iterating the preceding Lyapunov inequality and
using the Schur stability of $F_t$ yields
\begin{equation}
P_{K_t}
\preceq
\frac{P_t}{1-q_t}.
\end{equation}

By optimality of $P(\Theta^\star)$, we have
$P(\Theta^\star)\preceq P_{K_t}$. Combining this inequality
with the optimism property \eqref{eq:bmi-optimism}
gives
\begin{equation}
P_t
\preceq
P(\Theta^\star)
\preceq
P_{K_t}
\preceq
\frac{P_t}{1-q_t}.
\end{equation}

Consequently,
\begin{equation}
0\preceq
P(\Theta^\star)-P_t
\preceq
\frac{q_t}{1-q_t}P_t.
\label{eq:bmi-relative-riccati-bound}
\end{equation}

Substituting the definition of $q_t$ yields
\begin{equation}
\begin{aligned}
P(\Theta^\star)-P_t
\preceq
\frac{
2\mu_t\|P_t\|_*\|P_t\|_{\mathrm{op}}
}{
\alpha_0\lambda_{\min}(V_t)(1-q_t)
}I_{d_x}.
\end{aligned}
\label{eq:bmi-precise-riccati-bound}
\end{equation}

Since $q_t\leq1/2$, we have
$(1-q_t)^{-1}\leq2$, and hence
\begin{equation}
0\preceq P(\Theta^\star)-P_t
\preceq
\frac{
4\mu_t\|P_t\|_*\|P_t\|_{\mathrm{op}}
}{
\alpha_0\lambda_{\min}(V_t)
}I_{d_x}.
\end{equation}

Restoring the mode index establishes
\eqref{eq:bmi-riccati-confidence-bound}.

Furthermore, using \eqref{eq:bmi-rt-bound},
\begin{equation}
\frac{q_t}{1-q_t}
\leq
2q_t
\leq
\kappa_t^{-\bar\rho}.
\end{equation}

Substituting this inequality into
\eqref{eq:bmi-relative-riccati-bound}, we obtain
\begin{align*}
P(\Theta^\star)-P_t
&\preceq
\kappa_t^{-\bar\rho}P_t\\
&\preceq
\kappa_t^{-\bar\rho}
\|P_t\|_{\mathrm{op}}I_{d_x}\\
&=
\frac{\alpha_0}{2}
\kappa_t^{2-\bar\rho}I_{d_x},
\end{align*}
which establishes \eqref{eq:bmi-rho-riccati-bound}.

Finally, retaining the more precise inequality
\[
\frac{1}{1-q_t}
\leq
\frac{1}{
1-\dfrac{1}{2\kappa_t^{\bar\rho}}
}
\]
in \eqref{eq:bmi-precise-riccati-bound}
establishes the claim.

All the preceding inequalities hold on the simultaneous
confidence event of Theorem~\ref{thm:BMI-stability},
which has probability at least $1-\bar\delta$.

This completes the proof.

\end{proof}

\subsection{Proof of Corollary~\ref{cor:bmi-optimal-cost-confidence}}

\begin{proof}

By the relative Riccati bound
\eqref{eq:bmi-relative-riccati-bound},
\begin{equation}
0\preceq P(\Theta_i^\star)-P(\mathcal C_{i,t})
\preceq
\frac{q_{i,t}}{1-q_{i,t}}P(\mathcal C_{i,t}),
\end{equation}
where
\[
q_{i,t}
=
\frac{
2\mu_{i,t}\|P(\mathcal C_{i,t})\|_*
}{
\alpha_0^i\lambda_{\min}(V_{i,t})
}.
\]

Taking the trace and multiplying by
$\sigma_\omega^2$ yields
\begin{equation}
0\leq
J_i^\star-\widehat J_{i,t}
\leq
\sigma_\omega^2
\frac{q_{i,t}}{1-q_{i,t}}
\tr(P(\mathcal C_{i,t})).
\end{equation}

Since $P(\mathcal C_{i,t})\succeq0$, we have
$\tr(P(\mathcal C_{i,t}))=\|P(\mathcal C_{i,t})\|_*$.
Moreover, by the stability certification condition,
\[
q_{i,t}
\leq
\frac{1}{2\kappa_{i,t}^{\bar\rho}}
\leq\frac12.
\]

Consequently,
\begin{equation}
J_i^\star-\widehat J_{i,t}
\leq
\frac{
2\sigma_\omega^2\mu_{i,t}\|P(\mathcal C_{i,t})\|_*^2
}{
\alpha_0^i\lambda_{\min}(V_{i,t})
\left(
1-\dfrac{1}{2\kappa_{i,t}^{\bar\rho}}
\right)
},
\end{equation}
which establishes
\eqref{eq:bmi-average-cost-confidence}
and \eqref{eq:bmi-rho-confidence-radius}.

Furthermore,
\begin{align*}
\mathcal R_{i,t}(\bar\rho)
&=
\frac{
\sigma_\omega^2q_{i,t}\tr(P(\mathcal C_{i,t}))
}{
1-\dfrac{1}{2\kappa_{i,t}^{\bar\rho}}
}\\
&\leq
\frac{
\sigma_\omega^2\tr(P(\mathcal C_{i,t}))
}{
2\kappa_{i,t}^{\bar\rho}-1
}\\
&\leq
\sigma_\omega^2
\kappa_{i,t}^{-\bar\rho}
\tr(P(\mathcal C_{i,t})),
\end{align*}
where the last inequality follows from
$\kappa_{i,t}^{\bar\rho}\geq1$.

Finally, using
\[
\tr(P(\mathcal C_{i,t}))
\leq
d_x\|P(\mathcal C_{i,t})\|_{\mathrm{op}}
=
\frac{d_x\alpha_0^i}{2}\kappa_{i,t}^2,
\]
establishes the claim.

\end{proof}

\section{Analysis of Gap-Based Mode Selection}
\label{app:ugape-lemmas}

\begin{proof}(of Lemma \ref{lem:app-ugape-one})

Fix $t$ and $i\ne i^*$. Because $i^*\in\mathcal M\setminus\{i\}$,
\begin{align*}
    B_i(t)
    &=\max_{j\ne i}U_j(t)-L_i(t)\\
    &\ge U_{i^*}(t)-L_i(t)\\
    &\ge\mu_{i^*}-\mu_i
     =\mathcal J_i^*-\mathcal J_{i^*}^*,
\end{align*}
where the second inequality holds on $\mathcal E$.
\end{proof}

We now establish the implications of the preceding result
for the stopping rule. Suppose the algorithm recommends $l_\tau$ at a (possibly random)
termination epoch $\tau$ satisfying $B_{l_\tau}(\tau)\le\varepsilon$.
On $\mathcal E$, if $l_\tau\ne i^*$, Lemma~\ref{lem:app-ugape-one}
gives
\begin{align*}
    B_{l_t}(t)\geq \mu_{i^*}-\mu_{l_t}
\end{align*}
and $B_{l_t}(t)=B(t)$ by Lemma \ref{lem:app-ugape-three}. Then
\begin{equation}
    \mu_{i^*}-\mu_{l_t}
    \le B_{l_\tau}(\tau)\le\varepsilon.
    \label{eq:app-ugape-correctness}
\end{equation}
The same cost inequality is trivial if $l_\tau=i^*$.
Thus the recommended mode is $\varepsilon$-optimal on $\mathcal E$.
For $\varepsilon=0$, uniqueness of $i^*$ yields exact identification
whenever the stopping rule is triggered.

\section{Analysis of Gap-Based Mode Selection}
\label{app:ugape-lemmasp}

\begin{proof}(of Lemma \ref{lem:app-ugape-one})

Fix $t$ and $i\ne i^\star$. Because $i^\star\in\mathcal M\setminus\{i\}$,
\begin{align*}
    B_i(t)
    &=\max_{j\ne i}U_j(t)-L_i(t)\\
    &\ge U_{i^\star}(t)-L_i(t)\\
    &\ge\mu_{i^\star}-\mu_i
     =J_i^\star-J_{i^\star}^\star,
\end{align*}
where the second inequality holds on $\mathcal E$.
\end{proof}

We next examine the implications for the stopping rule. Suppose the algorithm recommends $l_\tau$ at a (possibly random)
termination epoch $\tau=T_{\mathrm{ID}}$ satisfying
$B_{l_\tau}(\tau)\le\rho$.
On $\mathcal E$, if $l_\tau\ne i^\star$, Lemma~\ref{lem:app-ugape-one}
gives
\begin{align*}
    B_{l_\tau}(\tau)\geq \mu_{i^\star}-\mu_{l_\tau}
\end{align*}
and $B_{l_\tau}(\tau)=B(\tau)$ by Lemma \ref{lem:app-ugape-three}. Then
\begin{equation}
    \mu_{i^\star}-\mu_{l_\tau}
    \le B_{l_\tau}(\tau)\le\rho.
\end{equation}
The same cost inequality is trivial if $l_\tau=i^\star$.
Thus the recommended mode is $\rho$-optimal on $\mathcal E$.
For $\rho=0$, uniqueness of $i^\star$ yields exact identification
whenever the stopping rule is triggered.

\subsection{Gap-dependent index bound}
\label{app:ugape-gap}

The proof of Lemma~\ref{lem:app-ugape-two} uses the following two deterministic lemmas and their corollary; its proof is completed immediately afterward.

\begin{lemma}
\label{lem:app-ugape-three}
At every decision epoch $t$,
\begin{equation}
    B_{l_t}(t)=B(t).
    \label{eq:app-ugape-lemma-three}
\end{equation}
\end{lemma}

\begin{proof}
By the definition of $h_t$ in~\eqref{eq:app-ugape-challenger},
\begin{align*}
    B_{l_t}(t)
      &=\max_{j\ne l_t}U_j(t)-L_{l_t}(t)\\
      &=U_{h_t}(t)-L_{l_t}(t)\\
      &=B(t).
\end{align*}
\end{proof}

\begin{lemma}
\label{lem:app-ugape-four}
At every decision epoch $t$, suppose $k_t$ is chosen according to
\eqref{eq:app-ugape-sampling}. Then
\begin{align}
    k_t=h_t &\quad\Longrightarrow\quad
        L_{h_t}(t)\le L_{l_t}(t),
        \label{eq:app-ugape-ordering-lower}\\
    k_t=l_t &\quad\Longrightarrow\quad
        U_{h_t}(t)\le U_{l_t}(t).
        \label{eq:app-ugape-ordering-upper}
\end{align}
These implications are deterministic and do not require $\mathcal E$.
\end{lemma}

\begin{proof}
Fix an arbitrary $t$ and suppress the time argument. Since $l_t$
minimizes the index, we have
\begin{equation}
    B_{l_t}\le B_{h_t}.
    \label{eq:app-ugape-minimality}
\end{equation}
We will use the observation that if $U_{h_t}>U_{l_t}$, then
\begin{equation}
    \max_{j\ne l_t}U_j\ \ge\ \max_{j\ne h_t}U_j.
    \label{eq:app-ugape-max-comparison}
\end{equation}
Indeed, $h_t$ maximizes $U_j$ over $j\ne l_t$, and the assumed
strict inequality implies that $U_{h_t}$ also dominates $U_{l_t}$.
Hence the maximum over $j\ne l_t$ is at least the maximum over
$j\ne h_t$.

\emph{Case 1: $k_t=h_t$.}
By the sampling rule, $d_{h_t}\ge d_{l_t}$.
Suppose, by contradiction, that $L_{h_t}>L_{l_t}$. Since
$U_i=L_i+d_i$,
\begin{equation*}
    U_{h_t}=L_{h_t}+d_{h_t}
    > L_{l_t}+d_{l_t}=U_{l_t}.
\end{equation*}
Consequently, by~\eqref{eq:app-ugape-max-comparison},
\begin{align*}
    B_{h_t}
    &=\max_{j\ne h_t}U_j-L_{h_t}\\
    &<\max_{j\ne l_t}U_j-L_{l_t}
     =B_{l_t},
\end{align*}
contradicting~\eqref{eq:app-ugape-minimality}. Thus
$L_{h_t}\le L_{l_t}$.

\emph{Case 2: $k_t=l_t$.}
By the sampling rule, $d_{l_t}\ge d_{h_t}$.
Suppose, by contradiction, that $U_{h_t}>U_{l_t}$. Since
$L_i=U_i-d_i$,
\begin{equation*}
    L_{h_t}=U_{h_t}-d_{h_t}
    >U_{l_t}-d_{l_t}=L_{l_t}.
\end{equation*}
Using~\eqref{eq:app-ugape-max-comparison} again,
\begin{align*}
    B_{h_t}
    &=\max_{j\ne h_t}U_j-L_{h_t}\\
    &<\max_{j\ne l_t}U_j-L_{l_t}
     =B_{l_t},
\end{align*}
which contradicts~\eqref{eq:app-ugape-minimality}. Thus
$U_{h_t}\le U_{l_t}$.
\end{proof}

\begin{corollary}[Candidate-index bound by selected interval width]
\label{cor:app-ugape-one}
For the nominal selection~\eqref{eq:app-ugape-sampling},
\begin{equation}
    B(t)\le d_{k_t}(t)
    \qquad\text{for every nonterminal decision epoch }t.
    \label{eq:app-ugape-width-bound}
\end{equation}
The bound holds independently of the confidence event $\mathcal E$.
\end{corollary}

\begin{proof}
If $k_t=h_t$, Lemma~\ref{lem:app-ugape-four} yields
$L_{h_t}(t)\le L_{l_t}(t)$, so
\begin{align*}
    B(t)&=U_{h_t}(t)-L_{l_t}(t)\\
        &\le U_{h_t}(t)-L_{h_t}(t)
         =d_{h_t}(t).
\end{align*}
If $k_t=l_t$, the same lemma yields
$U_{h_t}(t)\le U_{l_t}(t)$, so
\begin{align*}
    B(t)&=U_{h_t}(t)-L_{l_t}(t)\\
        &\le U_{l_t}(t)-L_{l_t}(t)
         =d_{l_t}(t).
\end{align*}
In either case $B(t)\le d_{k_t}(t)$.
\end{proof}

\begin{proof}[\textbf{Proof of Lemma~\ref{lem:app-ugape-two}}]
Fix a nonterminal decision epoch $t$ and suppress time arguments.
On $\mathcal E$, each
confidence interval satisfies
\begin{equation}
    \mu_i-d_i\le L_i\le\mu_i\le U_i\le\mu_i+d_i,
    \qquad i\in\mathcal M.
    \label{eq:app-ugape-endpoint-inequalities}
\end{equation}
By Lemma~\ref{lem:app-ugape-three}, $B_{l_t}=B=U_{h_t}-L_{l_t}$.
By Corollary~\ref{cor:app-ugape-one},
\begin{equation}
    B\le d_{k_t}.
    \label{eq:app-ugape-gap-first-part}
\end{equation}
It remains to prove
\begin{equation}
    B\le 2d_{k_t}-\Delta_{k_t}.
    \label{eq:app-ugape-gap-second-part}
\end{equation}
We distinguish the selected mode and whether the candidate is optimal.

\emph{Case 1: $k_t=h_t$.}
Then $d_{h_t}\ge d_{l_t}$.

\emph{Case 1(a): $l_t=i^\star$.}
The challenger $h_t$ is suboptimal. Using
\eqref{eq:app-ugape-endpoint-inequalities},
\begin{align*}
    B
    &=U_{h_t}-L_{l_t}\\
    &\le\mu_{h_t}+d_{h_t}-\mu_{i^\star}+d_{l_t}\\
    &=-\Delta_{h_t}+d_{h_t}+d_{l_t}\\
    &\le-\Delta_{h_t}+2d_{h_t}
     =-\Delta_{k_t}+2d_{k_t}.
\end{align*}

\emph{Case 1(b): $l_t\ne i^\star$ and $h_t=i^\star$.}
Lemma~\ref{lem:app-ugape-four} gives $L_{h_t}\le L_{l_t}$.
Therefore,
\begin{align*}
    \mu_{i^\star}-d_{h_t}
    &\le L_{h_t}\le L_{l_t}\le\mu_{l_t}\\
    &\le\max_{j\ne i^\star}\mu_j,
\end{align*}
and hence $d_{h_t}\ge\Delta_{i^\star}=\Delta_{h_t}$.
It follows from~\eqref{eq:app-ugape-gap-first-part} that
\begin{equation*}
    B\le d_{h_t}\le2d_{h_t}-\Delta_{h_t}
     =2d_{k_t}-\Delta_{k_t}.
\end{equation*}

\emph{Case 1(c): $l_t\ne i^\star$ and $h_t\ne i^\star$.}
Since $i^\star\ne l_t$, the definition of $h_t$ gives
\begin{equation*}
    U_{h_t}=\max_{j\ne l_t}U_j\ge U_{i^\star}\ge\mu_{i^\star}.
\end{equation*}
Using $U_{h_t}\le\mu_{h_t}+d_{h_t}$, we obtain
\begin{equation*}
    d_{h_t}\ge\mu_{i^\star}-\mu_{h_t}=\Delta_{h_t}.
\end{equation*}
Consequently,
\begin{equation*}
    B\le d_{h_t}\le 2d_{h_t}-\Delta_{h_t}
     =2d_{k_t}-\Delta_{k_t}.
\end{equation*}
This concludes Case~1.

\emph{Case 2: $k_t=l_t$.}
Then $d_{l_t}\ge d_{h_t}$.

\emph{Case 2(a): $l_t=i^\star$.}
Since the challenger is suboptimal,
$\mu_{h_t}\le\max_{j\ne i^\star}\mu_j$. Hence
\begin{align*}
    B
    &=U_{h_t}-L_{l_t}\\
    &\le\mu_{h_t}+d_{h_t}-\mu_{i^\star}+d_{l_t}\\
    &\le-\Delta_{i^\star}+d_{h_t}+d_{l_t}\\
    &\le-\Delta_{i^\star}+2d_{l_t}
     =-\Delta_{k_t}+2d_{k_t}.
\end{align*}

\emph{Case 2(b): $l_t\ne i^\star$.}
Since $i^\star$ is not the candidate,
\begin{equation*}
    U_{h_t}=\max_{j\ne l_t}U_j\ge U_{i^\star}\ge\mu_{i^\star}.
\end{equation*}
Lemma~\ref{lem:app-ugape-four} gives $U_{h_t}\le U_{l_t}$.
Thus,
\begin{equation*}
    \mu_{l_t}+d_{l_t}\ge U_{l_t}
    \ge U_{h_t}\ge\mu_{i^\star},
\end{equation*}
which implies $d_{l_t}\ge\Delta_{l_t}$. Therefore,
\begin{equation*}
    B\le d_{l_t}\le2d_{l_t}-\Delta_{l_t}
     =2d_{k_t}-\Delta_{k_t}.
\end{equation*}
This concludes Case~2 and proves~\eqref{eq:app-ugape-gap-second-part}.
Combining~\eqref{eq:app-ugape-gap-first-part} and
\eqref{eq:app-ugape-gap-second-part} proves
\eqref{eq:app-ugape-lemma-two}.
\end{proof}




Lemma~\ref{lem:app-ugape-one} relies on simultaneous confidence
coverage; Lemma~\ref{lem:app-ugape-three} and
Lemma~\ref{lem:app-ugape-four}, as well as
Corollary~\ref{cor:app-ugape-one}, are deterministic.
Lemma~\ref{lem:app-ugape-two} additionally invokes confidence coverage
and the nominal larger-width sampling rule. In a switched LQ system,
mandatory dwell times can force a physically active mode different
from $k_t$; therefore, the bounds involving $d_{k_t}$ must not be
applied to the actually sampled mode without further argument.
The effect of the constrained mode schedule belongs in the subsequent
identification-time analysis.

\newpage
\section{{Omitted Proofs}}
\label{partD}
In this appendix, we delve deeper into the proposed algorithm and provide a rigorous analysis, along with proofs of the main results and regret bounds.

\begin{lemma}
\label{lem:betaDef0}

Let
\begin{align*}
\bar{\kappa}_*
&:=\max_{i\in\mathcal M}\bar{\kappa}_i,
&
\kappa_0^*
&:=\max_{i\in\mathcal M}\kappa_0^i,\\
\kappa_*
&:=\max\{\bar{\kappa}_*,\kappa_0^*\}.
\end{align*}

Define
\begin{equation}
\overline{\sigma}^{\,2}
:=
\sigma_\omega^2
\left(
1+\frac{3}{2}\kappa_*^2
\max\left\{
1,\max_{i\in\mathcal M}\vartheta_i^2
\right\}
\right).
\label{eq:bmi-effective-noise}
\end{equation}

Furthermore, define
\begin{equation}
C^{\star}:=
\max\left\{
\bar{\kappa}_*^2,
\max_{i\in\mathcal M}
\frac{
(\kappa_0^i)^2
\|H_{K_{i,0}}\|_{\mathrm{op}}
}{
\gamma_0^i(2-\gamma_0^i)
\lambda_{\min}(H_{K_{i,0}})
}
\right\}.
\end{equation}

Under the stability conditions of
Theorem~\ref{thm:BMI-stability}, the four
controller combinations in
Theorem~\ref{thm:minimum_average_dwell_revised}
satisfy
\begin{equation}
\frac{\rho_{j,t}\rho_{i,r}}{\eta_{i,r}}
\leq {C^{\star}}^3.
\end{equation}

Consequently, for epoch durations determined
before the corresponding disturbances are generated,
the prescribed dwell-time requirement ensures
\begin{equation}
\begin{aligned}
&\E\left[
x_{t_{r+1}}^\top x_{t_{r+1}}
\mid\mathcal F_{t_r}
\right] \leq
\bar{\alpha}x_{t_r}^\top x_{t_r}
+\widetilde{\beta}\sigma_\omega^2
\end{aligned}
\label{eq:bmi-expected-state-bound}
\end{equation}
on histories satisfying the stability conditions,
where
\begin{equation}
\widetilde{\beta}
:=
\frac{d_x\overline{\sigma}^{\,2}}
{\sigma_\omega^2}{C^{\star}}^3.
\label{eq:bmi-tilde-beta}
\end{equation}

If \eqref{eq:bmi-expected-state-bound} holds
almost surely across successive epochs, then
\begin{equation}
\E[x_{t_r}^\top x_{t_r}]
\leq
\bar{\alpha}^{r}\E[\|x_0\|^2]
+
\frac{\widetilde{\beta}}
{1-\bar{\alpha}}\sigma_\omega^2.
\label{eq:bmi-expected-state-global}
\end{equation}

\end{lemma}

The bounds follow from the geometric summation
and recursive propagation arguments developed
in \cite{chekan2026regret}, accounting for the
non-diminishing input perturbations employed
in the present setting.

\begin{lemma}
\label{lem:defCbarz}

Suppose that the conditions of
Theorems~\ref{thm:BMI-stability}
and~\ref{thm:minimum_average_dwell_revised}
hold.

Let
\begin{align*}
d_u^*&:=\max_{i\in\mathcal M}d_u^i,\\
\gamma_0^*&:=\min_{i\in\mathcal M}\gamma_0^i,
\end{align*}
and define
\begin{equation}
\begin{aligned}
\widetilde g
:=
\max\left\{
2\bar{\kappa}_*^4,\,
2\bar{\kappa}_*^3\kappa_0^*,\,
\frac{\bar{\kappa}_*\kappa_0^*}{\gamma_0^*},\,
\frac{(\kappa_0^*)^2}{\gamma_0^*}
\right\}.
\end{aligned}
\label{eq:bmi-four-case-g}
\end{equation}

For notational simplicity, we may replace
\eqref{eq:bmi-four-case-g} by the conservative
choice
\begin{equation}
\widetilde g
:=
\max\left\{
2\kappa_*^4,\,
\frac{\kappa_*^2}{\gamma_0^*}
\right\}.
\label{eq:bmi-tilde-g}
\end{equation}

Define
\begin{equation}
c_x^2
:=
\frac{4\widetilde g^2}
{(1-\bar{\alpha})^2}
\left(
\|x_0\|+
\sqrt{20d_x\overline{\sigma}^{\,2}}
\right)^2,
\label{eq:bmi-regressor-cx}
\end{equation}
and
\begin{equation}
\begin{aligned}
c_z^2
:={}&
\frac{16\widetilde g^2(1+\kappa_*^2)}
{(1-\bar{\alpha})^2}\\
&\times
\left(
\|x_0\|+
\sqrt{
20(d_x+d_u^*)\overline{\sigma}^{\,2}
}
\right)^2.
\end{aligned}
\label{eq:bmi-regressor-cz}
\end{equation}

On the simultaneous confidence and stability
event, with additional failure probability
at most $\delta_z$, the following inequalities
hold uniformly over time:
\begin{align}
\|x_t\|^2
&\leq c_x^2\ell(t),
\label{eq:bmi-state-hp}\\
\|z_t\|^2
&\leq c_z^2\ell(t),
\label{eq:bmi-regressor-hp}
\end{align}
where
\[
\ell(t):=
\log\frac{4(t+1)^2}{\delta_z}.
\]

Consequently, for every $i\in\mathcal M$,
\begin{equation}
\sum_{\substack{0\leq s<t\\\sigma(s)=i}}
\|z_s\|^2
\leq
n_i(t)c_z^2\ell(t).
\label{eq:bmi-accumulated-regressor}
\end{equation}

\end{lemma}

The derivation follows the epoch-wise state norm
analysis for the four controller combinations
and the subsequent backward propagation argument
developed in \cite{chekan2026regret}, with the
effective disturbance covariance adjusted to
account for the non-diminishing input perturbations
used by SBMI.

\section{Proof of the Identification-Time Upper Bound}
\label{app:sbmi-identification-upper}

\begin{proof}[Proof of
Theorem~\ref{thm:sbmi-identification-time-upper}]

For notational convenience, throughout the proof
we write
\[
p_i:=\|P(\Theta_i^\star)\|_{\mathrm{op}},
\qquad
q_i:=\frac{p_i}{\alpha_0^i},
\qquad
d_z^i:=d_x+d_u^i,
\]
and $q_{\max}:=\max_{i\in\mathcal M}q_i$.
In particular, $q_i\geq1$.

Consider an arbitrary deterministic analytical
horizon $T$ and define
\[
\ell(T):=\log\big(b_\delta(T+1)\big),
\]
where $b_\delta\geq e$ is chosen sufficiently large
to absorb the system-dependent factors appearing
inside the logarithmic terms of the confidence
and concentration bounds.

We allocate the total failure probability
$\bar\delta$ among the warm-up, parameter-confidence,
state-norm, and covariance concentration events,
and work throughout on their intersection.


Consider an epoch $r$ associated with mode
$i=s_r$, and define
\[
F_r:=A^\star_i+B^{\star}_iK_r,
\qquad
\mathcal L_r:=
\begin{pmatrix}
I_{d_x}\\ K_r
\end{pmatrix}.
\]

Let $P_r$ denote the certified dual SDP solution
associated with the implemented feedback policy.
When the fallback controller is implemented,
we have $P_r=P(\mathcal C_{i,0})$.

By the stability analysis, both controller
combinations satisfy the Lyapunov inequality
\begin{equation}
P_r
\succeq
\frac{\alpha_0^i}{2}
\mathcal L_r^\top\mathcal L_r
+
F_r^\top P_rF_r.
\label{eq:sbmi-certified-energy}
\end{equation}

Iterating this inequality and exploiting
$P_r\preceq P(\Theta_i^\star)$ yields
\begin{equation}
\sum_{h=0}^{\infty}
(F_r^h)^\top
\mathcal L_r^\top\mathcal L_r
F_r^h
\preceq
2q_iI_{d_x}.
\label{eq:sbmi-energy-series}
\end{equation}

Consequently,
\begin{align}
\|\mathcal L_rF_r^h\|_{\mathrm{op}}^2
&\leq2q_i,
\\
\sum_{h=0}^{\infty}
\|\mathcal L_rF_r^h\|_F^2
&\leq2d_xq_i.
\label{eq:sbmi-regressor-energy-series}
\end{align}

Moreover, by
\eqref{eq:bmi-uniform-perturbation-covariance},
the effective process noise
\[
\zeta_t:=\omega_{t+1}+B^{\star}_i\eta_t^i
\]
satisfies
\begin{equation}
\operatorname{Cov}(\zeta_t)
\preceq
\sigma_\omega^2
(1+3\vartheta_i^2q_i)I_{d_x}.
\end{equation}

For a prefix of duration $h$ within epoch $r$,
write
\[
x_{t_r+h}=F_r^hx_{t_r}+Y_{r,h},
\]
where
\[
Y_{r,h}
:=
\sum_{j=0}^{h-1}
F_r^j\zeta_{t_r+h-1-j}.
\]

Conditional on the information available at the
beginning of the epoch, the fixed-policy noise
response satisfies
\begin{align}
\tr
\left(
\operatorname{Cov}(\mathcal L_rY_{r,h})
\right)
&\leq
2\sigma_\omega^2d_xq_i
(1+3\vartheta_i^2q_i).
\end{align}

Gaussian concentration and a union bound over
epoch starts and prefix lengths therefore give
\begin{equation}
\|\mathcal L_rY_{r,h}\|_2^2
\lesssim
\sigma_\omega^2d_x
(1+\vartheta_i^2)q_i^2
\ell(T)
\label{eq:sbmi-noise-response}
\end{equation}
simultaneously for all relevant prefixes up to
time $T$.

Since the bound holds uniformly over prefix
lengths, it remains valid for adaptively
determined epoch durations.

During warm-up, the initial feedback policy
satisfies
\[
\|(A^\star_i+B^{\star}_iK_{i,0})^h\|_{\mathrm{op}}
\leq
\kappa_0^i(1-\gamma_0^i)^h.
\]

Together with the warm-up perturbation covariance,
this gives the corresponding noise-response bound
\begin{equation}
\|Y_{i,h}^w\|_2^2
\lesssim
\sigma_\omega^2d_x
(1+\vartheta_i^2)
\frac{(\kappa_0^i)^4}{\gamma_0^i}
\ell(T).
\label{eq:sbmi-warm-up-noise-response}
\end{equation}

Choose the minimum warm-up dwell duration as
\begin{equation}
d_i^w
:=
\max\left\{
1,
\left\lceil
\frac{1}{\gamma_0^i}
\log\frac{\kappa_0^i}{\sqrt{\bar\alpha}}
\right\rceil
\right\}.
\label{eq:sbmi-warm-up-dwell-choice}
\end{equation}

Since $1-\gamma_0^i\leq e^{-\gamma_0^i}$,
this choice guarantees
\[
\|(A^\star_i+B^{\star}_iK_{i,0})^h\|_{\mathrm{op}}
\leq\sqrt{\bar\alpha},
\qquad h\geq d_i^w.
\]

For the main identification loop,
Theorem~\ref{thm:minimum_average_dwell_revised}
guarantees the corresponding homogeneous
contraction at switching instants.

Define
\[
S:=
\max_{j\in\mathcal M}
\left\{
(1+\vartheta_j^2)
\left[
q_j^2+
\frac{(\kappa_0^j)^4}{\gamma_0^j}
\right]
\right\},
\]
and
\[
X:=
\left(
1+\frac{\|x_0\|_2^2}{\sigma_\omega^2}
\right)
\frac{S}{(1-\sqrt{\bar\alpha})^2}.
\]

Combining the homogeneous contraction with
\eqref{eq:sbmi-noise-response} and
\eqref{eq:sbmi-warm-up-noise-response},
and iterating over switching instants, yields
\begin{equation}
\|x_{t_r}\|_2^2
\lesssim
\sigma_\omega^2d_xX\ell(T).
\label{eq:sbmi-switching-state-bound}
\end{equation}

During an epoch of the main identification loop,
the regressor can be written as
\[
z_t
=
\mathcal L_rF_r^{t-t_r}x_{t_r}
+
\mathcal L_rY_{r,t-t_r}
+
\begin{pmatrix}
0\\ \eta_t^i
\end{pmatrix}.
\]

Using \eqref{eq:sbmi-regressor-energy-series},
\eqref{eq:sbmi-noise-response}, and
\eqref{eq:sbmi-switching-state-bound},
together with the input perturbation covariance
bound, we obtain
\begin{equation}
\|z_t\|_2^2
\lesssim
\sigma_\omega^2d_z^iq_iX\ell(T).
\label{eq:sbmi-explicit-regressor-bound}
\end{equation}

Consequently, letting $n_i(t)$ denote the number
of observations collected from mode $i$ during
the main identification loop before time $t$,
we have
\begin{equation}
\|V_{i,t}\|_{\mathrm{op}}
\lesssim
\lambda+
\sigma_\omega^2d_z^iq_iXn_i(t)\ell(T).
\label{eq:sbmi-covariance-upper}
\end{equation}


Recall from Appendix~\ref{app:bmi-warm-up} that
the mode-specific warm-up procedure terminates
once the prescribed dwell duration is satisfied
and
\[
\epsilon_i^w(t)
\leq
\underline\epsilon_i
(\bar\kappa_i^w(t),\bar\rho).
\]

By optimism,
\[
1\leq\kappa_i^w(t)\leq\kappa_i^\star,
\qquad
(\kappa_i^\star)^2=2q_i.
\]

Define
\[
\bar\kappa_i^{\mathrm{up}}(\bar\rho)
:=
\sqrt{
(\kappa_i^\star)^2+
(\kappa_i^\star)^{2-\bar\rho}
}.
\]

For every $\bar\rho\geq0$, we have
\[
\bar\kappa_i^w(t)
\leq
\bar\kappa_i^{\mathrm{up}}(\bar\rho).
\]

Indeed, when $\bar\rho\leq2$, the function
\[
f(\kappa)=\kappa^2+\kappa^{2-\bar\rho}
\]
is increasing on $[1,\infty)$.
For $\bar\rho>2$, it is convex and therefore
attains its maximum over $[1,\kappa_i^\star]$
at an endpoint. Since $\kappa_i^\star\geq\sqrt2$,
we have $f(\kappa_i^\star)\geq f(1)=2$.

Furthermore,
\begin{align}
(\bar\kappa_i^{\mathrm{up}}(\bar\rho))^{2\bar\rho+4}
&=
(\kappa_i^\star)^{2\bar\rho+4}
\left(
1+(\kappa_i^\star)^{-\bar\rho}
\right)^{\bar\rho+2}
\nonumber\\
&\lesssim
(\kappa_i^\star)^{2\bar\rho+4},
\label{eq:sbmi-warm-up-uniform-power}
\end{align}
uniformly over $\bar\rho\geq0$, since
\[
\sup_{\bar\rho\geq0}
(\bar\rho+2)2^{-\bar\rho/2}<\infty.
\]

Let
\[
\epsilon_i^{\mathrm{req}}(\bar\rho)
:=
\underline\epsilon_i
(\bar\kappa_i^{\mathrm{up}}(\bar\rho),\bar\rho).
\]

Rationalizing the expression for
$\underline\epsilon_i$ and applying
\eqref{eq:sbmi-warm-up-uniform-power} yields
\begin{align}
\frac{1}{
(\epsilon_i^{\mathrm{req}}(\bar\rho))^2
}
&\lesssim
d_x^2\vartheta_i^2(2q_i)^{\bar\rho+2}
+
d_x(2q_i)^{(\bar\rho+2)/2}
\nonumber\\
&\lesssim
d_x^2(1+\vartheta_i^2)
(2q_i)^{\bar\rho+2}.
\label{eq:sbmi-warm-up-inverse-accuracy}
\end{align}

By the warm-up confidence-radius and covariance
lower bounds established in
Appendix~\ref{app:bmi-warm-up},
\[
(\epsilon_i^w(k))^2
\lesssim
\frac{d_xd_z^i\ell(T)}{k},
\]
once the corresponding excitation threshold
is satisfied.

The inherited state at each warm-up activation
is controlled by the warm-up counterpart of
\eqref{eq:sbmi-switching-state-bound}.
Its contribution, together with the initial
controller's stability parameters, enters
the logarithmic factor of the warm-up
confidence radius.

Define
\[
C_i^w(\bar\rho)
:=
d_x^3d_z^i(1+\vartheta_i^2)
(2q_i)^{\bar\rho+2}.
\]

Combining the preceding inequalities, a sufficient
warm-up observation threshold over horizon $T$
is given by
\begin{equation}
\begin{aligned}
\tau_i^w(\bar\rho;T)
:=
d_i^w+
\left\lceil
C_wC_i^w(\bar\rho)\ell(T)
\right\rceil,
\end{aligned}
\label{eq:sbmi-warm-up-horizon-bound}
\end{equation}
where $C_w>0$ is a sufficiently large universal
constant.

Since the warm-up procedure is independent of
the stopping threshold $\rho$, its analytical
horizon can be resolved separately.

Define
\[
H_w(\bar\rho)
:=
\sum_{i\in\mathcal M}
\left[
1+d_i^w+C_wC_i^w(\bar\rho)
\right].
\]

By the sufficient warm-up observation thresholds,
the total warm-up duration $T_w$ satisfies
\[
T_w\wedge T
\leq
H_w(\bar\rho)\ell(T).
\]

Consequently, choosing
\[
T_w^\star(\bar\rho)
:=
\left\lceil
64H_w(\bar\rho)
\log\big(64b_\delta H_w(\bar\rho)\big)
\right\rceil
\]
guarantees completion of the warm-up procedure
before $T_w^\star(\bar\rho)$.

Set
\begin{equation}
\tau_i^w(\bar\rho)
:=
\tau_i^w
\big(\bar\rho;T_w^\star(\bar\rho)\big).
\label{eq:sbmi-final-warm-up-threshold}
\end{equation}

Then
\[
T_w\leq
\sum_{i\in\mathcal M}\tau_i^w(\bar\rho).
\]

Since $H_w(\bar\rho)$ depends on $\bar\rho$
through factors of the form
$(2q_i)^{\bar\rho+2}$, we obtain
\[
\ell(T_w^\star(\bar\rho))
=
\widetilde{\mathcal O}\left(
(1+\bar\rho)\log\frac{e}{\bar\delta}
\right).
\]

Substituting this logarithmic characterization,
the definition of $C_i^w(\bar\rho)$, and
\eqref{eq:sbmi-warm-up-dwell-choice} into
\eqref{eq:sbmi-final-warm-up-threshold}
establishes \eqref{eq:sbmi-warm-up-order-main}.


By the mode-specific conditional excitation
guarantees, the observations actually collected
from mode $i$ satisfy the conditional small-ball
property used in the covariance concentration
analysis.

In particular, for every unit vector
$v\in\mathbb R^{d_z^i}$, the directional
quadratic form satisfies
\[
\sum_{k=1}^{n}(v^\top z_{i,k})^2
\geq
\frac{\sigma_\omega^2}{32}n
\]
except on an event whose probability decreases
exponentially with $n$.

On the other hand, by
\eqref{eq:sbmi-explicit-regressor-bound},
\[
\left\|
\sum_{k=1}^{n}z_{i,k}z_{i,k}^\top
\right\|_{\mathrm{op}}
\lesssim
\sigma_\omega^2d_z^iq_iXn\ell(T).
\]

Applying a sphere-net argument with covering
radius of order
\[
\frac{1}{d_z^iq_iX\ell(T)}
\]
extends the directional lower bound to the
entire unit sphere.

The logarithm of the corresponding covering
number is of order
\[
d_z^i\log\left(
1+d_z^iq_iX\ell(T)
\right).
\]

Consequently, after a union bound over modes
and observation counts, we obtain
\begin{equation}
\lambda_{\min}(V_{i,t})
\geq
\lambda+\frac{\sigma_\omega^2}{80}n_i(t)
\label{eq:sbmi-covariance-lower}
\end{equation}
whenever
\begin{equation}
n_i(t)\geq C_{\mathrm{PE}}d_z^i\ell(T),
\end{equation}
for a sufficiently large universal constant
$C_{\mathrm{PE}}>0$.

Define the horizon-dependent observation threshold
\begin{equation}
\tau_i^{\mathrm{PE}}(T)
:=
\left\lceil
C_{\mathrm{PE}}d_z^i\ell(T)
\right\rceil.
\label{eq:sbmi-pe-horizon-bound}
\end{equation}

The final persistent-excitation threshold is
obtained by evaluating this expression at the
analytical horizon $T_\star(\rho,\bar\rho)$. 


For this, we next derive the stability certification requirement
$\tau_i^{\mathrm{cert}}(\rho,\bar\rho)$. By the determinant-based confidence-radius
bound, the initialization guarantee, and
\eqref{eq:sbmi-covariance-upper},
\[
r_{i,t}
\lesssim
(\sigma_\omega^2d_xd_z^i+\lambda)\ell(T).
\]

Using $\lambda=\sigma_\omega^2$ gives
\begin{equation}
r_{i,t}
\lesssim
\sigma_\omega^2d_xd_z^i\ell(T).
\label{eq:sbmi-radius-bound}
\end{equation}

Recall that
\[
\mu_{i,t}
=
r_{i,t}
+
2\vartheta_i
\sqrt{r_{i,t}\|V_{i,t}\|_{\mathrm{op}}}.
\]

Combining \eqref{eq:sbmi-radius-bound},
\eqref{eq:sbmi-covariance-upper}, and
\eqref{eq:sbmi-covariance-lower}, whenever
$n_i(t)\geq\tau_i^{\mathrm{PE}}(T)$, yields
\begin{align}
\frac{\mu_{i,t}}{\lambda_{\min}(V_{i,t})}
&\lesssim
\frac{d_xd_z^i\ell(T)}{n_i(t)}
\nonumber\\
&\quad+
\vartheta_i
\sqrt{
d_xd_z^i(1+d_z^iq_iX)
}
\frac{\ell(T)}{\sqrt{n_i(t)}}
\nonumber\\
&\lesssim
d_xd_z^i
\sqrt{(1+\vartheta_i^2)q_iX}
\frac{\ell(T)}{\sqrt{n_i(t)}}.
\label{eq:sbmi-mu-ratio}
\end{align}

The stability certification condition
\eqref{eq:BMI-regularization-condition}
is equivalent to
\[
\frac{\mu_{i,t}}{\lambda_{\min}(V_{i,t})}
\leq
\frac{1}{2d_x\kappa_{i,t}^{\bar\rho+2}}.
\]

By optimism,
\[
\kappa_{i,t}\leq\kappa_i^\star=\sqrt{2q_i}.
\]

Consequently, a sufficient observation count
for stability certification is
\begin{equation}
\begin{aligned}
n_i(t)
\geq
C_{\mathrm{cert}}
d_x^4(d_z^i)^2
(1+\vartheta_i^2)
(2q_i)^{\bar\rho+3}
X\ell(T)^2,
\end{aligned}
\end{equation}
where $C_{\mathrm{cert}}>0$ is a sufficiently
large universal constant.

Define
\[
C_i^{\mathrm{cert}}(\bar\rho)
:=
C_{\mathrm{cert}}
d_x^4(d_z^i)^2
(1+\vartheta_i^2)
(2q_i)^{\bar\rho+3}X,
\]
and the corresponding horizon-dependent threshold
\begin{equation}
\tau_i^{\mathrm{cert}}(\bar\rho;T)
:=
\left\lceil
C_i^{\mathrm{cert}}(\bar\rho)\ell(T)^2
\right\rceil.
\label{eq:sbmi-cert-horizon-bound}
\end{equation}

Whenever
\[
n_i(t)\geq
\max\left\{
\tau_i^{\mathrm{PE}}(T),
\tau_i^{\mathrm{cert}}(\bar\rho;T)
\right\},
\]
the current confidence set necessarily satisfies
the stability certification condition.

Hence, the number of observations collected
from mode $i$ while its current confidence
set fails the stability certification condition
is bounded by
\begin{equation}
\max\left\{
\tau_i^{\mathrm{PE}}(T),
\tau_i^{\mathrm{cert}}(\bar\rho;T)
\right\}.\label{eq:bypart4}
\end{equation}

For fixed system-theoretic parameters and
$\bar\rho$, this contribution is of order
$\log^2 T$.

We emphasize that this argument does not require
stability certification to hold throughout
exploration. Whenever certification fails at
a controller-synthesis instant, the retained
certified controller continues to ensure
stability and persistent excitation.

Furthermore, the preceding observation bound
concerns failure of certification of the
current confidence set, rather than the entire
duration of epochs operated under the retained
controller.


By \eqref{eq:bmi-reward-confidence} and
\eqref{eq:bmi-initial-reward-confidence},
the reward confidence width satisfies
\[
d_i(t)=
\begin{cases}
\mathcal R_{i,t}(\bar\rho),
& \text{if certification holds},\\[1mm]
\widehat J_{i,0}
+\mathcal R_{i,0}(\bar\rho)
-\widehat J_{i,t},
& \text{otherwise}.
\end{cases}
\]

By (\ref{eq:bypart4}), whenever
\[
n_i(t)\geq
\max\left\{
\tau_i^{\mathrm{PE}}(T),
\tau_i^{\mathrm{cert}}(\bar\rho;T)
\right\},
\]
the first case necessarily applies.

By Corollary~\ref{cor:bmi-optimal-cost-confidence},
\begin{equation}
d_i(t)
\leq
\frac{
4\sigma_\omega^2d_x
\|P(\mathcal C_{i,t})\|_*
\|P(\mathcal C_{i,t})\|_{\mathrm{op}}
}{
\alpha_0^i
}
\frac{\mu_{i,t}}{\lambda_{\min}(V_{i,t})}.
\end{equation}

Using optimism,
\[
\|P(\mathcal C_{i,t})\|_*\leq d_xp_i,
\qquad
\|P(\mathcal C_{i,t})\|_{\mathrm{op}}\leq p_i,
\]
we obtain
\begin{equation}
d_i(t)
\leq
\frac{4\sigma_\omega^2d_x^2p_i^2}
{\alpha_0^i}
\frac{\mu_{i,t}}{\lambda_{\min}(V_{i,t})}.
\end{equation}

Substituting \eqref{eq:sbmi-mu-ratio} yields
\begin{equation}
\begin{aligned}
d_i(t)
\lesssim
\frac{
\sigma_\omega^2d_x^3d_z^ip_i^2
}{
\alpha_0^i
}
\sqrt{(1+\vartheta_i^2)q_iX}
\frac{\ell(T)}{\sqrt{n_i(t)}}.
\end{aligned}
\label{eq:sbmi-statistical-width}
\end{equation}

By Lemma~\ref{lem:app-ugape-two}, before
termination, a mode can be nominally selected
for exploration only if its confidence width
exceeds a universal positive constant multiple
of $\max\{\rho,\widetilde\Delta_i\}$.

Consequently, provided persistent excitation
and stability certification hold, mode $i$
can no longer be nominally selected once
\begin{equation}
\begin{aligned}
n_i(t)
\geq
C_{\mathrm{gap}}
\frac{
\sigma_\omega^4d_x^6(d_z^i)^2
(1+\vartheta_i^2)p_i^5X
}{
(\alpha_0^i)^3
\max\{\rho,\widetilde\Delta_i\}^2
}
\ell(T)^2,
\end{aligned}
\end{equation}
for a sufficiently large universal constant
$C_{\mathrm{gap}}>0$.

Define
\[
C_i^{\mathrm{gap}}(\rho)
:=
C_{\mathrm{gap}}
\frac{
\sigma_\omega^4d_x^6(d_z^i)^2
(1+\vartheta_i^2)p_i^5X
}{
(\alpha_0^i)^3
\max\{\rho,\widetilde\Delta_i\}^2
},
\]
and the horizon-dependent threshold
\begin{equation}
\tau_i^{\mathrm{gap}}(\rho;T)
:=
\left\lceil
C_i^{\mathrm{gap}}(\rho)\ell(T)^2
\right\rceil.
\label{eq:sbmi-gap-horizon-bound}
\end{equation}

Notice that $C_i^{\mathrm{gap}}(\rho)$ does not
depend explicitly on $\bar\rho$. The dependence
of the final gap-dependent statistical exploration
threshold on $\bar\rho$ arises through the
analytical horizon $T_\star(\rho,\bar\rho)$.


By the certified Lyapunov inequality and optimism,
every implemented feedback policy, including the
retained fallback policy, satisfies
\[
\frac{\alpha_0^i}{2}I_{d_x}
\preceq P_r\preceq P(\Theta_i^\star).
\]

Furthermore, the matrix $\mathcal H$ appearing
in Theorem~\ref{thm:minimum_average_dwell_revised}
satisfies
\[
\mathcal H\succeq\frac{\alpha_0^i}{2}I_{d_x}.
\]

Consequently, the corresponding dwell-time
coefficients satisfy
\[
\rho_{i,r}\leq2q_i,
\qquad
\eta_{i,r}\geq\frac{1}{2q_i},
\qquad
\rho_{j,t}\leq2q_j.
\]

Using $-\log(1-a)\geq a$ for $a\in(0,1)$,
the dwell-time characterization
\eqref{eq:tau_a_fast} gives
\[
\tau_{i,j}(t)
\leq
\left\lceil
2q_i
\log\left(
\frac{4q_iq_j}{\bar\alpha}
\right)
\right\rceil.
\]

Thus, a uniform upper bound on the dwell-time
thresholds associated with transitions from
mode $i$ is given by
\begin{equation}
\overline\tau_i
:=
\left\lceil
2q_i
\log\left(
\frac{4q_iq_{\max}}{\bar\alpha}
\right)
\right\rceil.
\end{equation}

This bound holds uniformly over $\bar\rho\geq0$
and is independent of the stopping threshold
$\rho$.

Restoring the original system-theoretic
parameters establishes
\eqref{eq:sbmi-lockup-order}.


We finally establish the identification-time upper bound
$\tau^{\mathrm{UB}}(\rho,\bar\rho)$. For a deterministic analytical horizon $T$,
define
\begin{equation}
\begin{aligned}
m_i(\rho,\bar\rho;T)
:=
\max\big\{
&\tau_i^{\mathrm{PE}}(T),\tau_i^{\mathrm{cert}}(\bar\rho;T),\tau_i^{\mathrm{gap}}(\rho;T)
\big\}.
\end{aligned}
\end{equation}

By Parts 3--5, whenever
\[
n_i(t)\geq m_i(\rho,\bar\rho;T),
\qquad t\leq T,
\]
the current confidence set satisfies the
stability certification condition and its
associated confidence interval is sufficiently
narrow that mode $i$ cannot be nominally
selected for exploration before termination.

Nevertheless, if mode $i$ is currently active,
the minimum dwell-time requirement may prevent
an immediate transition.

Since all dwell-time thresholds for transitions
from mode $i$ are bounded by $\overline\tau_i$,
at most $\overline\tau_i$ additional observations
can be collected from that mode after its
observation count reaches
$m_i(\rho,\bar\rho;T)$.

Moreover, after leaving mode $i$, the learner
cannot return to it within the analytical
horizon, because its observation count remains
above $m_i(\rho,\bar\rho;T)$.

Consequently, the number of observations
collected from each mode during the main
identification loop and before the analytical
horizon is bounded by
\begin{equation}
n_i
\leq
m_i(\rho,\bar\rho;T)+\overline\tau_i.
\label{eq:sbmi-mode-observation-bound}
\end{equation}

Adding the warm-up observation thresholds
established before yields
\begin{equation}
\begin{aligned}
\tau\wedge T
\leq
\sum_{i\in\mathcal M}
\Big[
&\tau_i^w(\bar\rho)
+\overline\tau_i\\
&+
m_i(\rho,\bar\rho;T)
\Big].
\end{aligned}
\end{equation}

It remains to remove the dependence of the
observation thresholds on the analytical
horizon.

Define
\[
C_i^{\mathrm{PE}}:=C_{\mathrm{PE}}d_z^i,
\]
and
\begin{equation}
\begin{aligned}
H_\rho(\bar\rho)
:=
\sum_{i\in\mathcal M}
\Big[
&1+\tau_i^w(\bar\rho)
+\overline\tau_i\\
&+
\max\big\{
C_i^{\mathrm{PE}},
C_i^{\mathrm{cert}}(\bar\rho),
C_i^{\mathrm{gap}}(\rho)
\big\}
\Big].
\end{aligned}
\end{equation}

Since $\ell(T)\geq1$, the preceding bounds give
\begin{equation}
\tau\wedge T
\leq
H_\rho(\bar\rho)\ell(T)^2.
\label{eq:sbmi-horizon-inequality}
\end{equation}

Choose the deterministic analytical horizon
\begin{equation}
\begin{aligned}
T_\star(\rho,\bar\rho)
:=
\left\lceil
64H_\rho(\bar\rho)
\log^2\left(
64b_\delta H_\rho(\bar\rho)
\right)
\right\rceil.
\end{aligned}
\label{eq:sbmi-analytical-horizon}
\end{equation}

For $H_\rho(\bar\rho)\geq1$ and $b_\delta\geq e$,
direct substitution gives
\[
H_\rho(\bar\rho)
\ell(T_\star(\rho,\bar\rho))^2
<
T_\star(\rho,\bar\rho).
\]

Therefore, \eqref{eq:sbmi-horizon-inequality}
implies
\[
\tau<T_\star(\rho,\bar\rho).
\]

We now define the final observation thresholds
as
\begin{align}
\tau_i^{\mathrm{PE}}(\rho,\bar\rho)
&:=
\tau_i^{\mathrm{PE}}
\big(T_\star(\rho,\bar\rho)\big),
\\
\tau_i^{\mathrm{cert}}(\rho,\bar\rho)
&:=
\tau_i^{\mathrm{cert}}
\big(\bar\rho;T_\star(\rho,\bar\rho)\big),
\\
\tau_i^{\mathrm{gap}}(\rho,\bar\rho)
&:=
\tau_i^{\mathrm{gap}}
\big(\rho;T_\star(\rho,\bar\rho)\big).
\end{align}

Substituting these definitions into
\eqref{eq:sbmi-mode-observation-bound} establishes
\begin{equation}
\begin{aligned}
\tau
\leq
\tau^{\mathrm{UB}}(\rho,\bar\rho)
:=
\sum_{i\in\mathcal M}
\Big[
&\tau_i^w(\bar\rho)
+\overline\tau_i\\
&+
\max\big\{
\tau_i^{\mathrm{PE}}(\rho,\bar\rho),
\tau_i^{\mathrm{cert}}(\rho,\bar\rho),
\tau_i^{\mathrm{gap}}(\rho,\bar\rho)
\big\}
\Big].
\end{aligned}
\end{equation}

The coefficient $b_\delta$ can be chosen
polynomially in the dimensions, system-theoretic
parameters, initial-state scale, and
$1/\bar\delta$.

Moreover, the polynomial dependence of
$H_\rho(\bar\rho)$ on $\bar\rho$ appears through
factors of the form
$(2q_i)^{\bar\rho+2}$ and
$(2q_i)^{\bar\rho+3}$, together with the
logarithmic contribution of the warm-up duration.

Consequently,
\begin{equation}
\ell(T_\star(\rho,\bar\rho))
=
\widetilde{\mathcal O}\left(
(1+\bar\rho)
\log\frac{e}{\bar\delta}
\right),
\label{eq:sbmi-final-logarithmic-factor}
\end{equation}
where logarithmic dependencies on the dimensions,
system-theoretic parameters, and effective
identification gaps are suppressed.

Substituting
\eqref{eq:sbmi-final-logarithmic-factor}
into \eqref{eq:sbmi-pe-horizon-bound},
\eqref{eq:sbmi-cert-horizon-bound}, and
\eqref{eq:sbmi-gap-horizon-bound}, and restoring
the original system-theoretic parameters,
establishes the remaining characterizations in
\eqref{eq:sbmi-pe-coefficient}--
\eqref{eq:sbmi-stat-coefficient}.

Finally, by Lemma~\ref{lem:app-ugape-one},
validity of the reward confidence intervals
guarantees that the mode returned at termination
satisfies
\[
J_{\widehat i}^\star-J_{i^\star}^\star\leq\rho.
\]

In particular, when $\rho=0$, uniqueness of
the optimal mode implies $\widehat i=i^\star$.

Taking the union bound over the preceding
confidence and concentration events completes
the proof.

\end{proof}

\end{document}